\documentclass[11pt,a4paper]{article}
\usepackage{jheppub}
\usepackage{amsmath,amssymb,booktabs,array,slashed,tikz}
\normalsize
\usepackage[T1]{fontenc}
\usepackage{lmodern}
\makeatletter
\def\@fpheader{}
\makeatother
\newcommand{\dd}{\mathrm d}
\newcommand{\Ric}{\operatorname{Ric}}
\newcommand{\tr}{\operatorname{tr}}
\newcommand{\vol}{\operatorname{vol}}
\newcommand{\AdS}{\mathrm{AdS}}
\newcommand{\arxiv}[1]{\href{https://arxiv.org/abs/#1}{\mbox{arXiv:#1}}}
\allowdisplaybreaks[2]
\hypersetup{bookmarksdepth=2}
\renewcommand{\beforetochook}{\pagestyle{myplain}\pagenumbering{roman}\begingroup\small}
\renewcommand{\afterTocRuleSpace}{\endgroup\clearpage}

\newcommand{\Op}{\mathcal O}
\newcommand{\D}{\mathcal D}
\newcommand{\av}[1]{\left\langle #1\right\rangle}
\newcommand{\norm}[1]{\left\|#1\right\|_2}
\title{\boldmath Why Can We Not Decouple? Obstructions to Parametric Scale Separation in Supersymmetric $\AdS_5$ Vacua}
\author[a]{Mishaal Hai}
\author[b]{and Ahmed Rakin Kamal}
\affiliation[a]{Department of Computer Science and Engineering,
BRAC University, Kha 224, Bir Uttam Rafiqul Islam Ave, Dhaka 1212, Bangladesh}
\affiliation[b]{Department of Theoretical Physics and Astrophysics, Faculty of Science, Masaryk University, Kotl\'a\v{r}sk\'a 2, 611~37 Brno, Czech Republic}
\emailAdd{mishaalhai97@gmail.com}
\emailAdd{ahmedrakinkamaltunok@gmail.com}
\abstract{Is parametric scale separation achievable in supersymmetric $\AdS_5$? We show that minimal $\AdS_5$ supersymmetry (eight real supercharges) rules out parametric scale separation for smooth, source-free solutions of type II and eleven-dimensional supergravity with a compact internal space and globally defined Killing spinors. In both warped and unwarped compactifications, supersymmetry gives a uniform upper bound on the mass of the lightest massive Kaluza--Klein graviton in AdS units. In M-theory we obtain a massive graviton with $m^2L_{AdS}^2=12$ directly from a Killing spinor bilinear. In source-free type IIA, the Killing spinor equations at R-symmetry fixed points force the Romans mass $F_0$ to vanish, and the same graviton survives any supersymmetry-preserving circle reduction. A weaker obstruction persists even for a class of solutions with localised O6- or O8-planes, where $F_0$ must either vanish in some region or change sign across a D8-brane. When a nonzero Romans mass is allowed, we still obtain flux-independent upper bounds on the spin-two gap for several classes of solutions with localised D-branes. In smooth type IIB compactifications with a nonconstant warp factor, we construct an infinite tower of KK gravitons from a complex Killing spinor bilinear, with $m^2L_{AdS}^2=3n(3n+4)$ for $n=1,2,\ldots$. These are the lightest gravitons at fixed R-charge $|R|=2n$. When the warp factor is constant, the internal space is Sasaki--Einstein and we obtain a uniform upper bound on the spin-two gap.}
\hypersetup{pdftitle={Can We Not Decouple? Obstructions to Parametric Scale Separation in Supersymmetric AdS5 Vacua},pdfauthor={Mishaal Hai and Ahmed Rakin Kamal}}
\begin{document}
\lefthyphenmin=3\righthyphenmin=3
\maketitle
\setlength{\parskip}{.2em plus 1pt minus 1pt}
\setlength{\abovedisplayskip}{6.5pt plus 2pt minus 2pt}
\setlength{\belowdisplayskip}{6.5pt plus 2pt minus 2pt}
\setlength{\belowdisplayshortskip}{4pt plus 2pt minus 1pt}

\section{Introduction}
\label{intro}

Two central issues in compactifying a ten-dimensional string theory to four dimensions are moduli stabilisation and scale separation. The moduli are scalar fields whose vacuum expectation values determine, among other things, the size and shape of the internal manifold (see e.g. Refs.~\cite{McAllisterQuevedo,CicoliReview,TomasielloBook}). Even if we manage to stabilise all the moduli, up to what energy scale can we trust a four-dimensional description? For a massless ten-dimensional field compactified on a circle of radius $R$, one unit of momentum along the circle gives a mass $1/R$ in nine dimensions. In an AdS vacuum of radius $L_{\rm AdS}$, the relevant energy scale is $m_{\rm AdS}=1/L_{\rm AdS}$. If the lightest nonzero Kaluza--Klein (KK) mass satisfies $m_{\rm KK}\gg m_{\rm AdS}$, or equivalently $m_{\rm KK}L_{\rm AdS}\gg1$, we can use the lower-dimensional effective theory to describe physics at energies of order $1/L$ without exciting the KK tower.\footnote{In time-dependent compactifications (see e.g. Refs.~\cite{MarconnetTsimpis,UniversalCosmologies,KamalMahanta}), one can compare the KK scale with the Einstein-frame Hubble scale $|H_E|$ as the moduli roll~\cite{Rolling}. Ref.~\cite{BigCrunch} studied recollapsing cosmologies in doubly warped type II flux compactifications. In these solutions $H_E$ vanishes at maximum expansion, yet $|\dd H_E/\dd T_E|/m_{\rm KK}^2\geq 2/3$. Here $T_E$ is Einstein-frame proper time and $m_{\rm KK}$ is the first nonzero KK mass of a minimally coupled probe scalar.} We call this separation parametric if we can make $m_{\rm KK}L$ arbitrarily large along a family of vacua while keeping the supergravity approximation under control (see Refs.~\cite{VanRietLectures,Coudarchet}).

Why should it be difficult to achieve scale separation? After all, in many examples we can make the extra dimensions arbitrarily large in string units by increasing the fluxes. For the circle, however, $m_{\rm KK}L=L/R$, so we need $L$ to grow faster than $R$. In type IIB on $\AdS_5\times S^5$, the same five-form flux fixes both radii, so $R_{S^5}=L$. The spin-two masses are
\begin{equation}
 m^2L^2=k(k+4),\qquad k=0,1,2,\ldots ,
 \label{intro:sphereSpectrum}
\end{equation}
so that the first massive graviton has $m_1^2L^2=5$ irrespective of the five-form flux. In the symmetric space classifications of type II and eleven-dimensional supergravity~\cite{WulffII,Wulff11}, $\AdS_5\times S^5$ is the only supersymmetric $\AdS_5$ geometry. The advantage of working with spin-two modes is that, at linear order, transverse traceless fluctuations of the external metric governed by the two-derivative Einstein action decouple from other fields. A necessary condition for parametric scale separation is
\begin{equation}
 m_1L\longrightarrow\infty .
 \label{intro:spinTwoGap}
\end{equation}
Since $m_1L\leq mL$ for any massive KK graviton, a single mode with bounded $mL$ suffices to rule out this limit. \footnote{In the dual four-dimensional conformal field theory (CFT), scale separation requires a parametrically large gap between the stress tensor and the first nonconserved single-trace spin-two operator~\cite{PolchinskiSilverstein,AldayPerlmutter}. The latter has dimension $\Delta_1=2+\sqrt{4+m_1^2L^2}$, which is just $5$ for $\AdS_5\times S^5$. Multi-trace operators built from light fields can still have finite dimensions. For constraints from the operator spectrum see Refs.~\cite{Collins,Perlmutter} and for decoupling limits of the branes sourcing the fluxes see Refs.~\cite{Backtracking,BedroyaOne,BedroyaTwo,ApersBrane,ApersDecoupling}.}

More generally, the KK scale depends on the internal geometry (see Refs.~\cite{Gautason,DeLucaT}). The strong version of the AdS distance conjecture ~\cite{LustPaltiVafa} predicts that as the cosmological constant of a supersymmetric AdS vacuum approaches zero, an infinite tower of states becomes light with masses of order $1/L$. If this is the KK tower, the conjecture obstructs parametric scale separation. Massive type IIA provides an interesting test of this expectation \cite{ApersComments,ShiuDistance}.

The authors in \cite{DGKT} constructed supersymmetric $\AdS_4$ vacua by compactifying massive type IIA on a Calabi--Yau orientifold with fluxes. The combination $F_0H_3$ cancels the O6 charge in the integrated Bianchi identity for $F_2$, leaving the four-form fluxes unconstrained. Scaling the latter with $N$ gives $m_{\rm KK}L\sim N^{1/2}$ at large volume and weak coupling in the smeared approximation. For O6 backreaction see Refs.~\cite{Junghans,MarchesanoO6,BainesVanRiet}. For related constructions and duality frames see Refs.~\cite{TringasWrase,Petrini,CribioriIIA,NewFamilies,Anisotropic}. In the putative CFT dual~\cite{Aharony}, the untwisted moduli give operators of integer dimension at leading order~\cite{ConlonNingRevello,ApersInteger,ApersAspects}. A further test of scale separation comes from their three-point functions~\cite{Bobev,RevelloOrbifolds,RevelloVerbeure,RevelloRigid}. For extremal couplings one must allow for mixing between degenerate one- and two-particle states~\cite{Mouland,RevelloRevisit}.

Ref.~\cite{FTVR} obtained scale-separated $\AdS_3$ vacua by compactifying massive type IIA on spaces of $G_2$ holonomy with smeared O2- and O6-planes. In this setting Ref.~\cite{Flows} found supersymmetric renormalisation group flows between two distinct scale-separated vacua with the same quantised fluxes. In M-theory on $T^7$, flux and Casimir energy support a non-supersymmetric scale-separated $\AdS_4$ vacuum~\cite{Transport}. The toroidal vacuum is unstable~\cite{Casimir}, while the freely acting quotient $T^7/(\mathbb{Z}_2)^3$ admits a perturbatively stable vacuum~\cite{RiemannFlat}. More recently, the authors in \cite{CollapseEinstein} discovered a family of smooth supersymmetric $\AdS_4$ solutions of M-theory with an unbounded spin-two gap.

A crucial difference between $\AdS_4$ and $\AdS_5$ is the R-symmetry (see also Ref.~\cite{CollapseEinstein}). While $\mathcal N=1$ supersymmetry in three dimensions does not require a continuous R-symmetry, even minimal supersymmetry in $\AdS_5$ requires a $\mathrm{U}(1)_R$ generated by an internal Killing vector. Identifying the five-dimensional cutoff with the KK scale, Ref.~\cite{CribioriMontella} applied the magnetic weak gravity conjecture to this gauged R-symmetry to argue against scale separation.

In this paper we derive an upper bound on the mass $m_1$ of the first massive KK graviton directly in ten- and eleven-dimensional supergravity, without invoking the weak gravity conjecture. We first consider smooth supersymmetric $\AdS_5$ solutions with a compact internal manifold $X$ without boundary or sources. We allow for arbitrary warping and assume at least eight real supercharges with globally defined Killing spinors on the physical compactification. In particular, the bilinears we use survive the projections. Supersymmetry thus allows us to construct a massive graviton even when we do not know the internal metric explicitly. In several cases the first-order Killing spinor equations imply that a scalar bilinear satisfies precisely the second-order wave equation of a KK graviton. More generally, we can use any nonconstant bilinear allowed in the graviton action as a trial function after subtracting its overlap with the massless graviton.

In eleven dimensions let $\chi_\pm$ denote the chiral components of the normalised internal Killing spinor and $A$ the warp factor. We find that the scalar $y$ used as an internal coordinate in Ref.~\cite{Mclass} is itself a spin-two eigenmode,
\begin{equation}
 y=\tfrac12 e^{3A}\big(|\chi_+|^2-|\chi_-|^2\big),\qquad m^2L^2=12 .
 \label{intro:mode}
\end{equation}
In the classical supergravity limit the dual four-dimensional SCFT thus contains a spin-two operator of dimension six irrespective of the fluxes. The same graviton survives any reduction to type IIA preserving supersymmetry. In type IIA the Romans mass $F_0$ contributes an extra term to the wave equation for $y$. Evaluating the supersymmetry conditions on the fixed locus of the R-symmetry, we show that $F_0$ must vanish on a smooth compact space without sources. We further show that $X$ must fibre over a circle. In type IIB we define $\Psi=e^{4A}S$, where the complex scalar $S=B(\chi_2,\chi_1)$ is the antisymmetric pairing of the two internal Killing spinors. For $S\not\equiv0$, the powers $\Psi^n$ give the internal modes of a tower of KK gravitons. The masses, conformal dimensions and R-charges are
\begin{equation}
 m^2L^2=3n(3n+4),\qquad \Delta=4+3n,\qquad |R|=2n,\qquad n=1,2,\ldots .
 \label{intro:iibTower}
\end{equation}
These gravitons saturate the bound $\Delta\geq4+\tfrac32|R|$ in \eqref{iib:lower} and are thus the lightest spin-two modes at fixed R-charge. For smooth compact solutions, $S\equiv0$ if and only if $A$ is constant. In this case the axio-dilaton is constant, $X$ is Sasaki--Einstein and $m_1^2L^2<4491$, hence $\Delta_1<69.1$ (Section~\ref{five:se} and Appendix~\ref{app:cone}). For nonconstant $A$ we find precisely eight real supercharges, with one independent internal spinor pair for a fixed $\AdS_5$ Killing spinor equation (Appendix~\ref{app:mix}).

Even if we retain finitely many massive gravitons, we cannot decouple the next one. For the smooth compactifications above, $m_jL\leq C(j+1)$ for all $j\geq1$, counting multiplicities, with a universal constant $C$ (Appendix~\ref{sec:levels}). Appendix~\ref{app:quotmodes} treats quotients that project out the bilinears.

For $N$ M5-branes wrapped on a disc~\cite{BBMN}, the graviton in \eqref{intro:mode} survives. With a smooth centre ($\ell=1$), a lighter graviton sets the gap. Denoting the second flux integer by $K$, we find
\begin{equation}
 \Delta_1=4+\frac{\min(N,K)}{N+K}.
 \label{intro:discGap}
\end{equation}
The gap is largest at $N=K$, where the two lightest pairs are degenerate and $m_1^2L^2=9/4$. At fixed $\ell$, an entire KK tower becomes light in AdS units for either $K\gg N$ or $N\gg K$. We also bound the gap for a class of massive type IIA solutions with localised D-branes ($F_0\ne0$). For the hyperbolic fibrations of Ref.~\cite{AFPT}, the allowed scalar harmonics on $\Sigma_g$ determine the full spin-two spectrum below $m^2L^2=12$. At fixed complex structure, moving the D8-branes leaves these masses unchanged. Table~\ref{tab:summary} collects our results.

\begin{table}[t]
\centering
\small
\renewcommand{\arraystretch}{1.18}
\begin{tabular*}{\linewidth}{@{\extracolsep{\fill}}lll@{}}
\toprule
\textbf{Theory} & \textbf{Background} & \textbf{Spin-two gap} $m_1^2L^2$\\
\midrule
M-theory & Smooth and source-free & $\leq 12$\\
 & M5-branes on a disc ($\ell=1$) & $\leq 9/4$, maximal at $N=K$\\
\midrule
Type IIA & Smooth and source-free ($F_0$ must vanish) & $\leq 12$\\
 & Ordinary D6 poles at constant $F_0$ & $<18.925$\\
 & Positive-tension D8 stacks with or without D6 poles & $<1227$\\
 & Hyperbolic fibrations of Ref.~\cite{AFPT} & $=\lambda_1(\Sigma_g)<11.517$\\
 & O8--D8 solutions of Ref.~\cite{BPT} & $\leq 24$ ($\leq 9$ in class 2)\\
\midrule
Type IIB & Smooth with nonconstant warp factor & $\leq 21$\\
 & Smooth Sasaki--Einstein spaces & $<4491$\\
\bottomrule
\end{tabular*}
\caption{Bounds on the lightest massive KK graviton in supersymmetric $\AdS_5$ vacua that we find in this paper. }
\label{tab:summary}
\end{table}

We present our conventions in Appendix~\ref{app:conventions} and the paper is organised as follows.
\begin{itemize}
 \setlength{\itemsep}{2pt}
 \setlength{\parskip}{0pt}
 \item In Section~\ref{sec:spin} we bound the spin-two gap in warped compactifications using the Rayleigh quotient of a single trial profile.
 \item In Section~\ref{sec:M} we construct the universal M-theory graviton with $m^2L^2=12$. For M5-branes wrapped on a disc ($\ell=1$), the exact gap closes as $K/N\to0$ or $\infty$.
 \item In Section~\ref{sec:IIA} we show why smooth, compact, source-free type IIA vacua require $F_0=0$. In the hyperbolic fibrations, scalar harmonics on $\Sigma_g$ account for all gravitons below $m^2L^2=12$.
 \item In Section~\ref{sec:IIB} we show that for nonconstant warping each graviton in the type IIB tower is the lightest at its R-charge. For smooth Sasaki--Einstein compactifications we derive the uniform bound $m_1^2L^2<4491$.
 \item In Section~\ref{sec:discussion} we explain why $m_jL$ remains bounded for fixed $j$ in smooth vacua and discuss open questions for localised sources.
\end{itemize}

\section{Gravitons in warped AdS compactifications}\label{sec:spin}

We write the $D$-dimensional Einstein-frame metric ($D=10,11$) as
\begin{equation}
 \dd s_D^2=e^{2A}\big(\dd s^2_{\AdS_5,L}+\dd\bar s^2\big),
 \qquad \Ric_{\AdS_5}=-4L^{-2}g_{\AdS_5}.
 \label{eq:warpedMetric}
\end{equation}

Here $\dd\bar s^2=\bar g_{ab}\dd y^a\dd y^b$ defines the rescaled metric $\bar g$ on the internal manifold $X$. The internal Einstein-frame metric is $e^{2A}\bar g$. We perturb the external metric as
\begin{equation}
 \delta g_{\mu\nu}=e^{2A}h_{\mu\nu}(x)\psi(y),\qquad
 \nabla^\mu h_{\mu\nu}=0,\qquad h^\mu{}_\mu=0 .
 \label{eq:spinTwoAnsatz}
\end{equation}
Both indices of $h_{\mu\nu}$ lie along $\AdS_5$, so the internal graviton mode $\psi(y)$ is a scalar on $X$. We define the graviton mass by $(\Box_{\AdS_5}+2/L^2-m^2)h_{\mu\nu}=0$. The remaining terms without derivatives of $\psi$ cancel by virtue of the background equations of motion. $\psi$ then satisfies the equation of Refs.~\cite{BachasEstes,DeLucaT,Cheeger,Transport} \footnote{Throughout the paper $A$ is the warp factor in the Einstein-frame metric. In ten dimensions $\dd s^2_{10,s}=e^{\phi/2}\dd s^2_{10,E}$, so that the coefficient of $\dd s^2_{\AdS_5,L}$ in the string-frame metric is $e^{2A+\phi/2}$.}
\begin{equation}
 -\D\psi=m^2\psi,\qquad
 \D\psi=e^{-(D-2)A}\bar\nabla_a\!\left(e^{(D-2)A}\bar\nabla^a\psi\right).
 \label{eq:wave}
\end{equation}
For a real $\psi$, the quadratic action reduces to the following expression up to an overall normalisation,
\begin{equation}
 \begin{aligned}
  S^{(2)}\propto\int_{\AdS_5}\!\!\vol_{\AdS_5}\,
 h^{\mu\nu}\!\Bigg[&
 \left(\Box_{\AdS_5}+\frac{2}{L^2}\right)h_{\mu\nu}
 \int_X e^{(D-2)A}\psi^2\,\vol_{\bar g}\\
  &{}-h_{\mu\nu}\int_X e^{(D-2)A}|\dd\psi|_{\bar g}^2\,\vol_{\bar g}\Bigg].
 \end{aligned}
 \label{eq:quadraticAction}
\end{equation}
The two integrals have the same warp factor. The determinant gives $e^{DA}$ and contracting the two derivatives gives $e^{-2A}$, irrespective of whether the derivatives are along $\AdS_5$ or $X$. Upon canonically normalising the five-dimensional graviton, the ratio of the second integral to the first gives its mass squared for an eigenmode. For the massless graviton, $\psi$ is constant on $X$. Adding a large constant to $\psi$ increases its norm without changing $\dd\psi$. The ratio can thus be arbitrarily small even if all massive KK gravitons are heavy. To bound $m_1^2$ from above we project out the massless mode by subtracting the average of $\psi$ with respect to $e^{(D-2)A}\vol_{\bar g}$. Denoting this average by brackets, we have
\begin{equation}
 \psi_\perp=\psi-\av{\psi},\qquad \av{\psi_\perp}=0,\qquad
 \dd\psi_\perp=\dd\psi,\qquad
 \av{|\psi_\perp|^2}=\av{|\psi|^2}-|\av{\psi}|^2 .
 \label{eq:zeroModeProjection}
\end{equation}
For a discrete spectrum we write $\psi_\perp=\sum_{j\geq1}c_j\psi_j$, where $\psi_j$ are the orthonormal massive KK modes. The ratio of the two terms in the action is then
\begin{equation}
 \frac{\av{|\dd\psi_\perp|^2}}{\av{|\psi_\perp|^2}}
 =\frac{\sum_{j\geq1}m_j^2|c_j|^2}{\sum_{j\geq1}|c_j|^2}\geq m_1^2 .
 \label{eq:spectralAverage}
\end{equation}
The Rayleigh quotient in \eqref{eq:spectralAverage} is a weighted average of the squared KK masses and is minimised by the lightest massive graviton.\footnote{Originally used to bound vibration frequencies~\cite{Rayleigh}, this method gives an upper bound on $m_1^2$ from a single trial function $\psi$~\cite{Cheeger}.} Since $\dd\psi_\perp=\dd\psi$, we can write the bound directly in terms of any nonconstant trial function allowed in the graviton action,
\begin{equation}
 \dd\mu=\frac{e^{(D-2)A}\vol_{\bar g}}{\int_X e^{(D-2)A}\vol_{\bar g}},\qquad
 m_1^2L^2\leq
 \frac{L^2\av{|\dd\psi|_{\bar g}^2}}{\av{|\psi|^2}-|\av{\psi}|^2}.
 \label{eq:gap}
\end{equation}
Here $\av{f}=\int_X f\,\dd\mu$ and $\norm{f}^2=\av{|f|^2}$. We assume that the warped volume is finite and nonzero and that the regular part of $X$ is connected. Even when a Killing spinor bilinear does not solve \eqref{eq:wave}, it can give a bound through \eqref{eq:gap}.

The equations of motion can also constrain higher powers of the KK masses, as happens for D6-branes in Appendix~\ref{app:D6}. To bound $m_1$, it suffices to find a nonconstant $\psi$ whose KK coefficients satisfy
\begin{equation}
 \sum_{j\geq1}P(m_j^2L^2)|c_j|^2\leq0 ,
 \label{eq:spectraltest}
\end{equation}
where $P$ is a polynomial. Since $\psi$ is nonconstant, it excites at least one massive graviton. At least one of the excited modes must satisfy $P(m_j^2L^2)\leq0$, since otherwise the sum would be positive. If $P$ is positive above its largest real root $\lambda_*$, this gives $m_1^2L^2\leq m_j^2L^2\leq\lambda_*$. For a continuum we integrate over the KK masses and obtain the same upper bound on the threshold $m_1^2L^2$. Localised sources can affect the spin-two gap in three ways.
\begin{itemize}
 \setlength{\itemsep}{2pt}
 \setlength{\parskip}{0pt}
 \item The backreaction of a brane changes $A$ and $\bar g$, affecting both the energy and the norm of $\psi$ in \eqref{eq:gap}.
 \item The boundary and matching conditions derived from the bulk and source actions can exclude a mode that solves the bulk graviton equation.
 \item A graviton kinetic term localised on a brane would change the normalisation of the five-dimensional graviton and hence the Rayleigh quotient.
\end{itemize}
Varying the bulk action \eqref{eq:quadraticAction} gives surface terms proportional to the normal flux of $\psi$ times $\delta\psi$. In the absence of additional source terms, these must vanish at a boundary or cancel between the two sides of a brane. In particular, an even mode has vanishing normal flux at a reflection plane. A trial function in \eqref{eq:gap} must respect the projection and have finite norm and kinetic energy, but its normal flux need not vanish (see Section~\ref{sec:BPT}). The Romans mass jumps across a regular D8 stack at $r=r_0$. A jump in $\psi$ would give infinite kinetic energy. With no localised kinetic or mass term for the graviton, the normal flux must also be continuous (see \eqref{eq:wave}). Denoting jumps along the normal coordinate $r$ by brackets, we have
\begin{equation}
 [\psi]_{r_0}=0,\qquad
 \left[e^{8A}\sqrt{\bar g}\,\bar g^{rr}\partial_r\psi\right]_{r_0}=0 .
 \label{eq:jump}
\end{equation}

Near a singular source we can test whether excising a small tube changes the graviton action~\cite{IIBDPL}. To recover the constant mode $\psi=1$ in both norm and kinetic energy, it suffices to find cutoffs $\vartheta_j$ that vanish near the source and tend to one elsewhere, with
\begin{equation}
 0\leq\vartheta_j\leq1,\qquad \int_X|\dd\vartheta_j|^2\dd\mu\longrightarrow0 .
 \label{eq:cap}
\end{equation}
The massless graviton can also survive when \eqref{eq:cap} fails. For instance, on an interval with Neumann boundary conditions the constant mode is allowed, although cutting it off near an endpoint costs a divergent kinetic energy. In such cases we must specify the boundary conditions separately.

When \eqref{eq:cap} holds, integrating \eqref{eq:wave} against $\vartheta_j^2\psi^*$ and using Cauchy--Schwarz gives finite kinetic energy for any bounded, single-valued mode obeying the projections and \eqref{eq:jump}. The boundary term then vanishes in the limit. For a radial kinetic term $\int r^\alpha|\partial_r\vartheta|^2\dd r$, a linear cutoff on $(\varepsilon,2\varepsilon)$ gives $O(\varepsilon^{\alpha-1})$. For $\alpha=1$ a cutoff linear in $\log r$ on $(\varepsilon^2,\varepsilon)$ gives $O(1/|\log\varepsilon|)$.

\section{M-theory and wrapped M5-branes}\label{sec:M}

\subsection{A universal KK graviton and its circle reduction}\label{sec:Mmode}

To rule out parametric scale separation we need only one massive graviton with $mL$ fixed. Since the internal graviton mode $\psi$ in \eqref{eq:spinTwoAnsatz} is a scalar, we can look for it among the bilinears of the internal Killing spinor $\chi$. In M-theory $X$ is six-dimensional and $\chi$ has two chiral components, $\gamma_*\chi_\pm=\pm\chi_\pm$. The gravitino variation \eqref{conv:eleven} determines how the two norms vary over $X$. Since the $\AdS_5$ isometries require $G_4$ to be internal, factoring out $e^{A/2}\epsilon_{\rm AdS}$ gives the following Killing spinor equations in AdS units~\cite{Mclass}
\begin{equation}
 \bar\nabla_a\chi=\left(\tfrac12\gamma_a\gamma_*+
 \tfrac1{24}e^{-3A}G_{abcd}\gamma^{bcd}\right)\chi ,
 \label{m:internal}
\end{equation}
\begin{equation}
 0=\left(\gamma^a\partial_a A+
 \tfrac1{144}e^{-3A}G_{abcd}\gamma^{abcd}+\gamma_*\right)\chi .
 \label{m:algebraic}
\end{equation}
We used \eqref{m:algebraic} to eliminate the term proportional to $\gamma_a\gamma^b\partial_b A$ in \eqref{m:internal}. The matrix acting on $\chi$ in \eqref{m:internal} is anti-Hermitian, so we can normalise $|\chi_+|^2+|\chi_-|^2=\chi^\dagger\chi=1$. The sum thus gives the zero mode $\psi=1$. For a massive mode we consider the difference $\sin\zeta$ of the two squared norms. Using \eqref{m:internal} to differentiate $\sin\zeta$ and \eqref{m:algebraic} to eliminate $G_4$, we find $\partial_a\sin\zeta+3\sin\zeta\,\partial_a A=2\chi^\dagger\gamma_a\chi$. Multiplying by $e^{3A}$ turns the left hand side into a total derivative. Our candidate for the massive graviton mode is therefore $\psi=y$, where
\begin{equation}
 2y=e^{3A}\sin\zeta,\qquad
 \sin\zeta=\chi^\dagger\gamma_*\chi=|\chi_+|^2-|\chi_-|^2 .
 \label{m:scalarBilinear}
\end{equation}
The gradient of $y$ is then fixed by the vector bilinear (see Appendix~\ref{app:conventions} for details),
\begin{equation}
 \partial_a y=e^{3A}\chi^\dagger\gamma_a\chi,\qquad
 |\dd y|^2=e^{6A}\cos^2\zeta=e^{6A}-4y^2 .
 \label{m:bil}
\end{equation}
To determine the mass we need the divergence of $e^{9A}\dd y$ (see \eqref{eq:wave}). For the vector bilinear the Killing spinor equations \eqref{m:internal} and \eqref{m:algebraic} give
\begin{equation}
 \begin{aligned}
  \bar\nabla^a(\chi^\dagger\gamma_a\chi)
 &=6\sin\zeta+\tfrac1{12}e^{-3A}G_{abcd}\chi^\dagger\gamma^{abcd}\chi\\
  &=-6\sin\zeta-12\,\partial^a A\,\chi^\dagger\gamma_a\chi .
 \end{aligned}
 \label{m:local}
\end{equation}
The factor $e^{9A}$ in the graviton measure combines with $e^{3A}$ in \eqref{m:bil}. Differentiating $e^{12A}$ then cancels the last term in \eqref{m:local}, giving
\begin{equation}
 \D y=e^{-9A}\bar\nabla^a\!\left(e^{12A}\chi^\dagger\gamma_a\chi\right)
 =-6e^{3A}\sin\zeta=-12y .
 \label{m:eigen}
\end{equation}
This holds even where either chiral component vanishes and does not require $A$ to be a function of $y$ alone.\footnote{Higher powers of $y$ need not be eigenfunctions. For instance, $\D(y^2)=2e^{6A}-32y^2$ in AdS units.} If $y$ were constant on an open set, we would have both $y=0$ and $|\dd y|^2=e^{6A}>0$ there, a contradiction (see \eqref{m:eigen} and \eqref{m:bil}). On a smooth compact $X$ without boundary, integrating \eqref{m:eigen} gives $\av y=0$, so that $y$ is orthogonal to the massless graviton. Restoring $L$, we find
\begin{equation}
 m_1^2L^2\leq12,\qquad m_y^2L^2=12,\qquad \Delta_y=6 .
 \label{m:massBound}
\end{equation}
The AdS curvature thus fixes the mass of this graviton, dual to a spin-two operator of dimension six.\footnote{The same function $y$ appeared in the null deformation of Ref.~\cite{OP}. Refs.~\cite{BKVMN,BKVclassS} studied the KK spectrum of M5-branes wrapped on a Riemann surface with a topological twist. For all twists considered there, the $\Delta=6$ spin-two operator belongs to a neutral long $\mathcal N=1$ multiplet with a dimension-five primary.} If the circle action preserves $\chi$, the bilinear $y$ carries no momentum along the M-theory circle. The graviton therefore survives the reduction to massless type IIA. In the eleven-dimensional lift
\begin{equation}
 \dd s_{11}^2=e^{-2\phi/3}\dd s_{10,s}^2+e^{4\phi/3}(\dd z+C_1)^2,\qquad
 A_{11}=A_{10}-\phi/12 ,
 \label{m:circleReduction}
\end{equation}
the RR one-form $C_1$ is the KK gauge field and $A_{10},A_{11}$ are the Einstein-frame warp factors. For $z$ of period $2\pi$ the M-theory circle has proper radius $e^{2\phi/3}$ and radius $e^{3\phi/4-A_{10}}$ in $\bar g$. Since $e^{9A_{11}}e^{3\phi/4-A_{10}}=e^{8A_{10}}$, the Rayleigh quotient \eqref{eq:gap} for circle-independent modes is unchanged. The mode survives even at ordinary D6 poles where the circle shrinks (see Ref.~\cite{WittenD6}).\footnote{For an isolated $\mathrm{O6}^-$-plane, the eleven-dimensional bound applies if the local M-theory lift of Ref.~\cite{SenO6} extends to a smooth compact supersymmetric solution, even without an exact circle action.}

We finally check the boundary condition on $y$ for an M5-brane filling $\AdS_5$ and wrapping one internal direction. We take it to be localised in $d\geq3$ transverse directions and smeared over the remaining $5-d$. With $r$ the radial coordinate in the localised directions, we assume the flat M5-brane behaviour $H\sim r^{2-d}$ whenever compatible with supersymmetry. Since $e^{9A}\sim H^{-3/2}$, we have $|y|\leq e^{3A}/2\to0$ at the source. The transverse part of $\bar g$ scales as $H$, so the radial measure is proportional to $H r^{d-1}\dd r\sim r\,\dd r$. Thus $y$ is normalisable near the brane. In the kinetic term, $\bar g^{rr}\sim H^{-1}$ cancels the factor of $H$ in the measure. The cutoff therefore contributes
\begin{equation}
     \int_\varepsilon^{2\varepsilon}r^{d-1}|\vartheta'|^2\dd r
 =O(\varepsilon^{d-2})\longrightarrow0 .
\end{equation}
This verifies \eqref{eq:cap} provided the estimates hold uniformly. The graviton therefore survives if the projection allows $y$.

\subsection{The exact KK gap for M5-branes wrapped on a disc}\label{sec:disc}

Supersymmetric M-theory compactifications admit a massive KK graviton with $m_y^2L^2=12$ and $\Delta_y=6$ (see Section~\ref{sec:Mmode} for the derivation). This gives us the upper bound $m_1^2L^2\leq12$ but leaves the mass of the lightest massive KK graviton undetermined. Ref.~\cite{BBMN} constructed $\AdS_5$ solutions describing $N$ M5-branes wrapped on a disc with nontrivial gauge holonomy along its boundary. The mode $y$ satisfies the boundary condition at the M5 source, so the bound~\eqref{m:massBound} still holds. When the centre of the disc is smooth, we can go further and determine $m_1$ exactly.

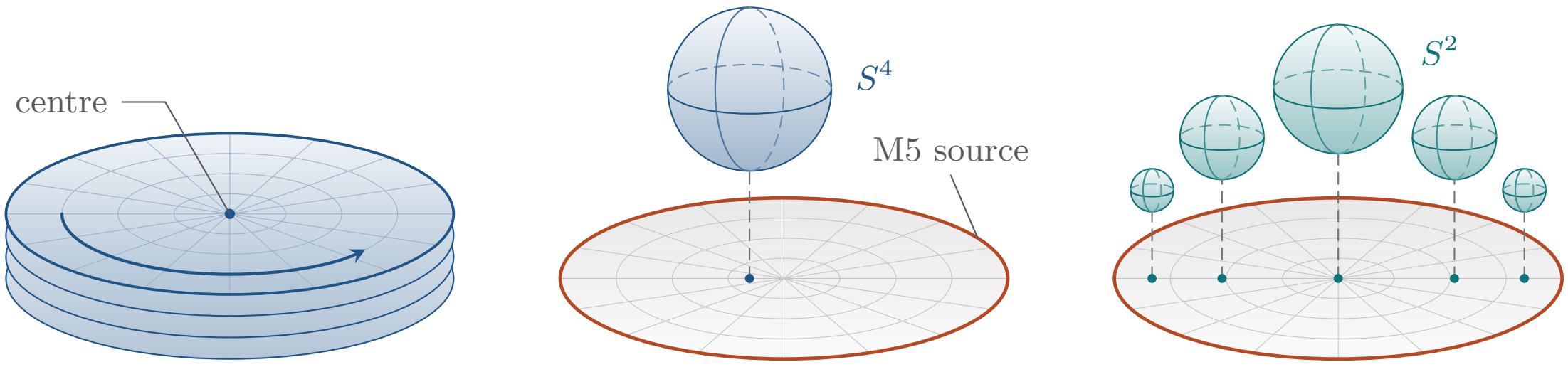
\begin{figure}[!htbp]
 \centering
 \begin{tikzpicture}[font=\footnotesize,line cap=round,line join=round,
   guide/.style={black!65,thin}, projection/.style={black!55,densely dashed,thin}]
  \definecolor{discblue}{RGB}{31,84,137}
  \definecolor{discteal}{RGB}{11,115,119}
  \definecolor{discrim}{RGB}{181,74,34}
  \newcommand{\discgrid}[1]{%
   \begin{scope}[yscale=.36]
    \foreach \radius in {.52,1.04,1.56}
     \draw[#1,very thin] (0,0) circle (\radius);
    \foreach \az in {0,22.5,...,157.5}
     \draw[#1,very thin] (\az:2.08)--({\az+180}:2.08);
   \end{scope}}
  \newcommand{\discbase}{%
   \shade[top color=black!9,bottom color=black!2] (0,0) ellipse (2.08 and .7488);
   \discgrid{black!23}
   \draw[discrim,line width=.9pt] (0,0) ellipse (2.08 and .7488);}
  \newcommand{\discfibre}[4]{%
   \draw[projection] (#1,0)--(#1,#2);
   \fill[#4] (#1,0) circle (1.2pt);
   \begin{scope}[shift={(#1,#2)},scale=#3]
    \shade[draw=#4,top color=#4!4,bottom color=#4!42] (0,0) circle (1);
    \draw[#4!65,thin,densely dashed] (1,0) arc (0:180:1 and .30);
    \draw[#4,thin] (-1,0) arc (180:360:1 and .30);
    \draw[#4!80,thin] (0,1) arc (90:270:.42 and 1);
    \draw[#4!65,thin,densely dashed] (0,-1) arc (-90:90:.42 and 1);
   \end{scope}}
  \begin{scope}[yshift=6mm]
   \foreach \offset in {-.60,-.40,-.20,0}
    \shade[draw=discblue,top color=discblue!7,bottom color=discblue!34]
      (0,\offset) ellipse (2.08 and .7488);
   \discgrid{discblue!45}
   \draw[discblue,line width=.7pt] (0,0) ellipse (2.08 and .7488);
   \draw[discblue,thick,->,>=stealth] (-1.56,0) arc (180:324:1.56 and .5616);
   \fill[discblue] (0,0) circle (1.35pt);
   \draw[guide] (0,0)--(-.60,1.04)--(-1,1.04) node[left]{centre};
  \end{scope}
  \node at (0,-1.19) {(a) $N$ wrapped M5-branes};
  \begin{scope}[xshift=5.15cm]
   \discbase
   \discfibre{-.32}{1.76}{.76}{discblue}
   \node[discblue,right] at (.53,1.89) {$S^4$};
   \draw[guide] (1.80,.374)--(1.55,.96) node[above]{M5 source};
   \node at (0,-1.19) {(b) $N$ units of $G_4$ flux};
  \end{scope}
  \begin{scope}[xshift=10.30cm]
   \discbase
   \foreach \side in {-1,1}{
    \discfibre{\side*1.73}{.82}{.20}{discteal}
    \discfibre{\side*1.08}{1.31}{.39}{discteal}}
   \discfibre{0}{1.76}{.60}{discteal}
   \node[discteal,right] at (.63,2.12) {$S^2$};
   \node at (0,-1.19) {(c) $K$ units of $G_4$ flux};
  \end{scope}
 \end{tikzpicture}
 \caption{M5-branes wrapped on a smooth disc, drawn apart in (a) for clarity. The rim in (b) and (c) marks the M5 source in the near-horizon geometry. The $S^4$ over a point carries $N$ units of flux. The $S^2$ fibres, shown along a diameter, sweep out the four-cycle carrying $K$ units over the full disc.}
 \label{fig:wrappeddisc}
\end{figure}

As shown in Figure~\ref{fig:wrappeddisc}, the internal space is an $S^4$ fibred over the disc with $N$ units of $G_4$ flux through the $S^4$. Where the azimuthal circle of the $S^4$ shrinks, the remaining $S^2$ fibres over the disc to form a second four-cycle carrying $K>0$ units of $G_4$ flux. The centre can have a $\mathbb Z_\ell$ singularity, with $\ell$ dividing $N$ by flux quantisation. At the boundary we keep the M5-branes localised in three transverse directions and smeared in two.\footnote{For more general irregular punctures see Ref.~\cite{Irregular}.}

\begin{figure}[tbp]
 \centering
 \begin{tikzpicture}[x=1.27cm,y=1.14cm,font=\scriptsize,line cap=round]
  \colorlet{first}{blue!62!black}
  \colorlet{second}{red!75!black}
  \colorlet{third}{teal!85!black}
  \colorlet{fourth}{violet!85!black}
  \foreach \a/\lab in {0/{m_1^2L^2},6.5/{m^2L^2}}{
   \begin{scope}[xshift=\a cm]
    \draw[black!60] (0,2.6)--(0,0)--(3.85,0);
    \node[above] at (1.9,2.63) {$\lab$};
    \node[left] at (0,0) {$0$};
   \end{scope}}
  \foreach \x in {-4,-2,0,2,4}
   \draw ({1.9+.47*\x},0)--++(0,-.06) node[below] {$\x$};
  \foreach \y in {1,2}
   \draw (0,\y)--++(-.06,0) node[left] {$\y$};
  \draw[black!45,dashed] (0,2.25)-|(1.9,0);
  \foreach \s/\col in {-1/second,1/first}
   \draw[\col,thick] plot[domain=0:4,samples=32]
      ({1.9+\s*.47*\x},{(4+1/(1+exp(\x)))/(1+exp(\x))});
  \fill[first] (1.9,2.25) circle (1.4pt);
  \node[right] at (2.02,2.25) {$9/4$};
  \node at (1.9,-.64) {$\log(K/N)$};
  \begin{scope}[xshift=6.5cm]
   \foreach \x in {10,20,30,40}
    \draw ({.115*(\x-8)},0)--++(0,-.06) node[below] {$\x$};
   \foreach \y in {.25,.5,.75}
    \draw (0,{3.2*\y})--++(-.06,0) node[left] {$\y$};
   \draw[black!60,dashed] (0,1.6)--(3.8,1.6);
   \foreach \n/\col in {1/first,2/second,3/third,4/fourth}{
    \pgfmathsetmacro{\startx}{max(8,5.24*\n-1)}
    \draw[\col,thick] plot[domain=\startx:40,samples=30]
     ({.115*(\x-8)},{3.2*\n/(1+\x)*(4+\n/(1+\x))}) node[right] {$\n$};}
   \node at (1.9,-.64) {$K/N$};
  \end{scope}
 \end{tikzpicture}
 \caption{For $\ell=1$, the gap is largest at $K=N$ (left). As $K/N$ increases, the four lowest levels of the first tower in \eqref{disc:towers} become lighter (right). The labels give $p$ and the dashed line marks $m^2L^2=1/2$.}
 \label{fig:disc}
\end{figure}
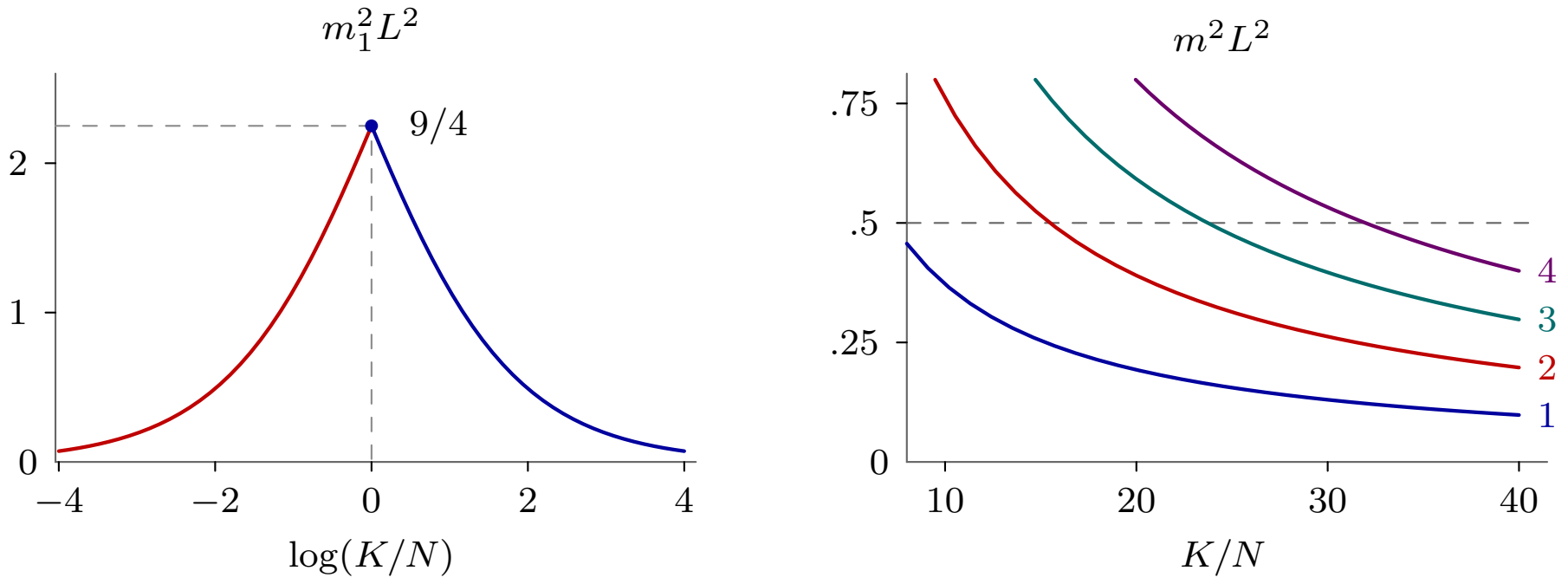

For a smooth centre, $\ell=1$, the angular momenta around the two shrinking circles are independent. Exciting $p$ units of angular momentum around one circle at a time gives two towers of KK gravitons. The dimensions of the dual spin-two operators are
\begin{equation}
 \Delta=4+\frac{pN}{N+K}
 \qquad\text{and}\qquad
 \Delta=4+\frac{pK}{N+K},\qquad p=1,2,\ldots .
 \label{disc:towers}
\end{equation}
The first massive graviton is the lighter of the two $p=1$ modes (see Appendix~\ref{app:discfirst} for the proof). For all $N,K>0$ we therefore find
\begin{equation}
 \Delta_1=4+\frac{\min(N,K)}{N+K},\qquad
 m_1^2L^2=\frac{\min(N,K)}{N+K}
 \left(4+\frac{\min(N,K)}{N+K}\right) .
 \label{disc:ellone}
\end{equation}
Exchanging $N$ and $K$ interchanges the two towers and leaves the gap invariant. At $N=K$ the two $p=1$ modes are degenerate and the gap reaches its maximum, $m_1^2L^2=9/4$, as shown in Figure~\ref{fig:disc}.

For $K\gg N$ the first tower in \eqref{disc:towers} has $\Delta\to4$ at fixed $p$, while for $N\gg K$ the same holds for the second tower. Interestingly, increasing the hierarchy between the two fluxes makes an entire KK tower lighter in AdS units, precisely the opposite of what is required for scale separation. This behaviour persists for any fixed orbifold order $\ell$ (see Appendix~\ref{app:discorder} for details).

\section{Type IIA with and without the Romans mass}\label{sec:IIA}

Reducing on the M-theory circle gives a graviton with $m^2L^2=12$ in massless type IIA (see Section~\ref{sec:Mmode} for details). This argument leaves open the possibility of scale separation for $F_0\ne0$. For instance, in the $\AdS_4$ vacua of Ref.~\cite{DGKT} the Romans mass enters the O6 tadpole through $F_0H_3$, allowing the four-form fluxes to be scaled independently. In supersymmetric $\AdS_5$ compactifications of type IIA the Killing spinor equations constrain $F_0$ itself. If the Killing spinors are globally defined and $X$ is smooth and compact without boundary or sources, we find
\begin{equation}
    F_0=0,\qquad m_1^2L^2\leq12
\end{equation}
Moreover, internal manifold $X$ must fibre over $S^1$. For a class of solutions with localised D-branes we can bound the KK scale even when $F_0\ne0$ (see Section~\ref{sec:D8} for details).

\subsection{The Romans mass in supersymmetric \texorpdfstring{$\AdS_5$}{AdS5} compactifications}\label{five:susyA}\label{five:O6max}

To see how $F_0$ affects the graviton of Section~\ref{sec:Mmode}, we construct the corresponding scalar $y$ directly in ten dimensions. In \eqref{m:scalarBilinear} we used the difference of the squared norms of the two chiral components of $\chi$. In type IIA the two internal Killing spinors have equal norm, $|\chi_1|^2=|\chi_2|^2=e^{A+\phi/4}$. Their overlap can still vary over $X$. In the string-frame metric $g^{(s)}_{mn}=e^{2A+\phi/2}\bar g_{mn}$ of Section~\ref{sec:spin}, we work in AdS units and decompose the normalised second spinor into components parallel and orthogonal to the first~\cite{AFPT}. The overlap $a$ and the norm $|b|$ of the orthogonal component satisfy
\begin{equation}
 a=a_1+i a_2=\frac{\chi_1^\dagger\chi_2}{|\chi_1|\,|\chi_2|},\qquad
 a_1^2+a_2^2+b^2=1 .
 \label{five:overlap}
\end{equation}
Here $a_1,a_2$ and $b$ are real. The overlap is globally defined since it is invariant under frame rotations and a common phase. The order in \eqref{five:overlap} fixes the sign of $a_2$. From the real part we construct the candidate graviton mode $y$ and from the imaginary part a second scalar $\widetilde y$ which will constrain $F_0$,
\begin{equation}
 y=-\tfrac12 e^{3A-\phi/4}a_1,\qquad \widetilde y=e^{A-3\phi/4}a_2 .
 \label{five:IIAscalars}
\end{equation}
The factor $e^{3A-\phi/4}$ is just $e^{3A_{11}}$ in the lift \eqref{m:circleReduction} for $F_0=0$. For general $F_0$ the ten-dimensional Killing spinor equations give (see Appendix~\ref{app:scalarIIA} for the derivation)
\begin{equation}
 \D y=-12y+F_0 e^{4A+\phi},\qquad
 e^{2A+\phi/2}|\dd y|_s^2=e^{6A-\phi/2}-4y^2 .
 \label{five:Ay}
\end{equation}
The Romans mass thus sources $y$. For $F_0=0$ we recover precisely the graviton equation \eqref{m:eigen}. In the absence of sources the Bianchi identity gives $\dd F_0=0$. It therefore suffices to find one point on $X$ where $F_0$ vanishes. To isolate $F_0$ in the equation for $\widetilde y$ we use the R-symmetry. For minimal $\AdS_5$ supersymmetry the R-symmetry is $\mathrm U(1)_R$, generated by a Killing vector $\xi$ on $X$. In the string frame we have
\begin{equation}
 \xi_m=\tfrac12(\chi_1^\dagger\gamma_m\chi_1-\chi_2^\dagger\gamma_m\chi_2),\qquad
 \widetilde\xi_m=\tfrac12(\chi_1^\dagger\gamma_m\chi_1+\chi_2^\dagger\gamma_m\chi_2).
 \label{five:Rbilinears}
\end{equation}
We raise indices with $g^{mn}_{(s)}$ (see Appendix~\ref{app:conventions} for conventions). The R-symmetry Killing vector has norm $|\xi|_s=e^{A+\phi/4}|b|$ and
\begin{equation}
 \partial_m \widetilde y=-\xi^n(F_2)_{nm}-F_0\widetilde\xi_m,\qquad
 |\widetilde\xi|_s^2=e^{2A+\phi/2}(1-b^2),\qquad
 \xi^m\widetilde\xi_m=0 .
 \label{five:qone}
\end{equation}
At a regular fixed point of the R-symmetry, $\xi_m=0$ and the RR two-form $F_2$ drops out. Since $\partial_m\widetilde y=-F_0\widetilde\xi_m$ there and $\widetilde\xi_m\ne0$, we need a fixed point at which $\dd\widetilde y$ also vanishes. At a maximum of $y$ on $X$, \eqref{five:Ay} gives $4y^2=e^{6A-\phi/2}$, so $a_1^2=1$ and $a_2=b=0$. Thus $\xi_m=0$ and $\widetilde y=0$ there, but $\dd\widetilde y$ need not vanish. Since the fixed locus $Z_\xi$ is nonempty and compact, $\widetilde y$ attains a maximum on it. Contracting \eqref{five:qone} with $\xi^m$ gives $\xi^m\partial_m \widetilde y=0$. The R-symmetry thus preserves both $\widetilde y$ and the metric. At a fixed point it also fixes the gradient of $\widetilde y$ and hence the geodesic starting along this gradient. The gradient is therefore tangent to $Z_\xi$ and vanishes at the maximum of $\widetilde y$ on $Z_\xi$. At this point $F_0\widetilde\xi_m=0$ (see \eqref{five:qone}). Since $\widetilde\xi_m\ne0$ there, the Bianchi identity forces $F_0$ to vanish everywhere. The equation for $y$ in \eqref{five:Ay} then reduces to
\begin{equation}
 F_0=0,\qquad -\D y=12y,\qquad m^2L^2=12 .
 \label{five:noRomans}
\end{equation}
The Killing spinor equations exclude a constant $y$ (see Appendix~\ref{app:scalarIIA} for details).

There is also a topological restriction. For $F_0=0$, $\widetilde y$ is constant on each connected component of $Z_\xi$ (see \eqref{five:qone}). Maximising the invariant function $y$ on each component gives $\dd y=0$ by the same argument. Thus $\widetilde y=0$ and $a_1^2=1$ everywhere on $Z_\xi$. Supersymmetry then gives the following relations for the complex one-form bilinear $k_1$ (see Appendix~\ref{app:scalarIIA} for its definition and the derivation),
\begin{equation}
 \omega=e^{4A}\mathrm{Re}\,k_1,\qquad
 \dd\omega=0,\qquad |\omega|_s^2=e^{8A}(a_1^2+b^2) .
 \label{five:etafibration}
\end{equation}
Since $b\ne0$ away from $Z_\xi$, $\omega$ is closed and nowhere vanishing. Thus $b_1(X)>0$ and $X$ fibres over a circle~\cite{Tischler}.\footnote{On compact $X$ we can shift the periods of $\omega$ to nearby rational values without introducing zeros. After rescaling them to relatively prime integers, integrating the resulting one-form modulo one defines a periodic coordinate with nowhere vanishing gradient.} The metric can still depend on this coordinate, so there need not be a circle isometry. The periods of $\omega$ also constrain the RR flux. With $*_s$ the string-frame Hodge star,
\begin{equation}
 e^{5A+5\phi/4}*_s F_4=\dd(e^{5A+\phi/4}a_2)+4\omega .
 \label{five:dualFfour}
\end{equation}
Integrating around a closed curve removes the total derivative. The weighted dual of $F_4$ thus has four times the periods of $\omega$. At least one period must be nonzero, since otherwise $\omega$ would be the gradient of a globally defined scalar and vanish at its maximum. This restriction holds even before imposing flux quantisation.

Both non-supersymmetric $\AdS_5$ solutions of type IIA in the symmetric space classification of Ref.~\cite{WulffII} also have $F_0=0$ and an $S^1$ factor. For $X=S^2\times S^2\times S^1$ we recover the same bound $m_1^2L^2\leq12$.\footnote{The curvatures given below Eq.~(2.8) of Ref.~\cite{WulffII} imply $R_1^{-2}+R_2^{-2}=12/L^2$ for the two sphere radii. The first spherical harmonics then give $m_1^2L^2\leq2L^2\min(R_1^{-2},R_2^{-2})\leq12$.}

\subsubsection*{O6- and O8-planes}
D8-branes source the Bianchi identity for $F_0$, so the Romans mass can jump even for smooth poles~\cite{AFPT}. At an O6- or O8-plane we must also check whether the maximum of $y$ can occur at the singularity. We ask whether $F_0$ can keep the same nonzero sign in every interior region, even if it jumps across D8 stacks. At every end we assume the asymptotics of disjoint O6- or O8-planes with divergent string coupling (see Appendix~\ref{app:Oends} for the endpoint behaviour). We work on the connected regular cover with global bilinears, continuous $\widetilde y$ and continuously differentiable $y$ with matching normal flux \eqref{eq:jump}. For $F_0>0$, the source $F_0e^{4A+\phi}$ diverges near either orientifold while $y$ remains bounded. Hence $\D y>0$ near the ends by \eqref{five:Ay}. After excising these regions, $y$ attains a maximum $h$ on the remaining compact space. We multiply the equation for $y$ by $y-h$ and integrate with the graviton measure over the region where $y>h$. If this region is nonempty, the integral of $(y-h)\D y$ is strictly positive. The boundary term vanishes at $y=h$, the normal flux vanishes at the orientifolds and the D8 contributions cancel. Integrating by parts thus gives minus the kinetic term of $y$ in the same region, a contradiction (see \eqref{five:O6trunc} for details). For $F_0<0$ we maximise $-y$ instead. In either case $\dd y=0$ at an interior point, possibly on a stack, so again $\xi=0$ there. On the R-symmetry fixed locus $Z_\xi$, $\widetilde\xi^m$ is tangent and nowhere vanishing. Along this direction \eqref{five:qone} gives
\begin{equation}
 \widetilde\xi^m\partial_m \widetilde y=-F_0|\widetilde\xi|_s^2 .
 \label{five:fixedLocusDerivative}
\end{equation}
Thus $\widetilde y$ decreases for $F_0>0$ and increases for $F_0<0$. A D8 stack can change the magnitude of this derivative, but its one-sided values have the same nonzero sign. Hence $\widetilde y$ has no extremum on $Z_\xi$, excluding any compact component. On a component reaching the orientifolds, $\widetilde y\to0$ at every end. Any nonzero value would then imply an interior extremum, and the nonzero derivative excludes $\widetilde y\equiv0$ (see \eqref{five:fixedLocusDerivative}). Under these assumptions a solution thus requires a region with $F_0=0$ or a change of sign across a D8 stack. The argument leaves both possibilities open and does not cover intersecting cores or resolutions cutting off the exterior. With additional D4 or D6 sources the endpoint conditions \eqref{five:O6end} need not hold (see Section~\ref{sec:BPT} for examples).

\subsection{Bounds on the KK scale with localised D-branes}\label{five:d6ends}\label{sec:D8}\label{sec:sources}\label{sec:flux}

The argument of Section~\ref{five:susyA} can fail since $e^{4A+\phi}$ vanishes at a D6 pole and $F_0$ can change sign across a D8 stack. We can still bound $m_1L$ by relating the gradients of the spinor bilinears to the fluxes supporting the AdS curvature. We take space-filling D-branes of positive tension and internal fluxes $H_3$ and $F_k$, $k=0,2,4$. In the external Einstein equation $F_0$ enters with the opposite sign to $F_2$ and $F_4$. We therefore combine the external Einstein and dilaton equations in two ways. The first combination eliminates $H_3$ and gives all RR flux energies the same sign. The second eliminates $F_0$, allowing us to bound the energy stored in $H_3$ as well (see \eqref{eq:warptraces} for both combinations). In both cases the brane contributions are nonnegative, even with magnetic worldvolume flux (see Appendix~\ref{app:IIAflux} for details). We include the delta-function sources at the stacks and assume that the total derivatives give no boundary contribution. Integrating and dropping the brane terms gives
\begin{equation}
 \begin{aligned}
  \av{e^{2A+5\phi/2}\sum_{k=0,2,4}|F_k|_s^2}&\leq16,\\
  \av{\tfrac12 e^{2A+\phi/2}|H_3|_s^2+
 e^{2A+5\phi/2}\big(\tfrac12|F_2|_s^2+|F_4|_s^2\big)}&\leq20 .
 \end{aligned}
 \label{eq:budget}
\end{equation}
Thus the AdS curvature bounds the averaged flux energies independently of the flux integers. For constant $F_0$ and disjoint ordinary D6 stacks, we assume that $y$ is single-valued and survives the projections. The surface terms vanish at the poles, so for $F_0=0$ we recover the graviton with $m^2L^2=12$ (see Appendix~\ref{app:D6} for the behaviour at the poles). For $F_0\ne0$ we compare the KK expansions of $y$ and its source. Projecting \eqref{five:Ay} onto $\psi_j$ gives
\begin{equation}
 \av{\psi_j^* F_0 e^{4A+\phi}}=(12-m_j^2L^2)\av{\psi_j^* y}.
 \label{d6:modeProjection}
\end{equation}
For $m_jL\gg1$ the amplitude in the source is enhanced by a factor of order $m_j^2L^2$. Thus the kinetic term of the source weights $|\av{\psi_j^*y}|^2$ by $m_j^2L^2(12-m_j^2L^2)^2$. For constant $F_0$ the source is proportional to the fourth power of the string-frame warp factor $e^{A+\phi/4}$. Multiplying the first equation in \eqref{eq:warptraces} by the square of the source and integrating by parts bounds its kinetic term by a multiple of $\av{e^{6A-\phi/2}}=\av{|\dd y|^2+4y^2}$. Here the weight is only $m_j^2L^2+4$. This would immediately rule out a large gap if $y$ were orthogonal to the massless graviton. For nonzero Romans mass, however, $12\av y=F_0\av{e^{4A+\phi}}\ne0$. Completing the square cancels the contribution of the massless graviton (see Appendix~\ref{app:D6} for details). Applying \eqref{eq:spectraltest} then gives
\begin{equation}
 m_1^2L^2<6\sqrt5-2+\sqrt{1720-744\sqrt5}<18.925 .
 \label{d6:bound}
\end{equation}

For $F_0=0$ the bound $m_1^2L^2\leq12$ also holds at O6 ends with the assumed asymptotics, provided the projection and boundary conditions allow $y$ in the action (see \eqref{five:O6end} for the precise conditions at the ends). We now include finitely many D8 stacks of positive tension, with or without D6 poles. Across each stack $F_0e^{4A+\phi}$ jumps and its kinetic term diverges. To avoid differentiating $F_0$ we use the real part $a_1$ of the normalised spinor overlap. We assume continuity of the metric, dilaton and Killing spinors in a common frame. Then $\dd y=e^{2A-\phi/2}\mathrm{Im}\,k_1$ is continuous and the normal flux matches as in \eqref{eq:jump}. It follows that $a_1=-2e^{-3A+\phi/4}y$ is continuous, with $|a_1|\leq1$. If it is globally defined and survives the projections, the Rayleigh quotient \eqref{eq:gap} gives
\begin{equation}
 m_1^2L^2\leq\frac{\av{|\dd a_1|^2}}{\av{a_1^2}-\av{a_1}^2} .
 \label{d8:trial}
\end{equation}
Subtracting the dilatino equation from three times the external gravitino equation eliminates $F_2$. The remaining fluxes are bounded by \eqref{eq:budget}, giving $\av{|\dd a_1|^2}\leq13$. A large gap would then require $a_1$ to be nearly constant. To see why this is impossible, we integrate \eqref{five:Ay} against $e^{-3A+\phi/4}$ and $a_1e^{-3A+\phi/4}$. If $a_1$ were constant, the Romans mass would have to supply $2+4a_1^2$, whereas \eqref{eq:budget} allows at most $4|a_1|$. Keeping the terms involving $\dd a_1$ gives $\av{|\dd a_1|^2}\leq1227(\av{a_1^2}-\av{a_1}^2)-1/117$ (see Appendix~\ref{app:d8var}). Hence
\begin{equation}
 m_1^2L^2<1227 .
 \label{d8:bound}
\end{equation}
This bound is independent of the number and positions of the D8 stacks and of the values of $F_0$ between them. See Appendix~\ref{app:odd} for the cases of finite negative tension and projections removing $a_1$.

\subsection{KK gravitons on fibrations over Riemann surfaces}\label{sec:BPT}\label{five:AFPTbase}

The negative tension of orientifold planes can invalidate \eqref{eq:budget}. For a fibration over a Riemann surface $\Sigma_g$ of genus $g$, we can instead excite a graviton along $\Sigma_g$ alone. This bounds the KK scale in the first family below and can give the exact gap in the second.

\subsubsection*{O8--D8 solutions with punctures}
Ref.~\cite{BPT} constructed three classes of supersymmetric $\AdS_5$ solutions of massive type IIA supergravity in which D4-branes give rise to punctures on $\Sigma_g$. Each class contains an O8--D8 system with divergent string coupling. Classes 1 and 3 generically also contain a D6 stack. We keep the D4 charge distribution of Ref.~\cite{BPT}, with some punctures smeared over $\Sigma_g$. On the fibre, $k$ runs from the O8 at $k=0$ to a shrinking circle at $k=1$. The range of the other coordinate $z$ distinguishes the three classes. The orientifold keeps the even graviton. We allow arbitrary finite-energy variations of the bulk action of Section~\ref{sec:spin} at the boundary sources, including the smeared D4-branes. Thus a KK mode must have vanishing normal flux there. For the Rayleigh quotient, finite norm and kinetic energy suffice. We first look for modes insensitive to the geometry of $\Sigma_g$. For modes independent of the base and the circle, the equation in $k$ reduces to the Jacobi equation in $1-2k^3$. For a polynomial of degree $n$, the radial kinetic term acting on $z^{3n}$ cancels the $z$-dependent potential in \eqref{bpt:op}. Thus in the bulk
\begin{equation}
 \psi_n=z^{3n}P_n^{(-1/3,0)}(1-2k^3),\qquad m^2L^2=3n(3n+5),\qquad n=0,1,\ldots .
 \label{bpt:profiles}
\end{equation}
Here $P_n^{(\alpha,\beta)}$ is a Jacobi polynomial. The normal flux vanishes at both ends of the $k$ interval. Along $z$ it is proportional to $n z^{3n+2}p(z)$ times the same polynomial (see Appendix~\ref{app:BPTmodes} for details). At $z_0$ we have $p(z_0)=0$, whereas at $z_1$ in classes 2 and 3 it is $p'(z_1)$ that vanishes (see \eqref{bpt:metric}).

\begin{itemize}
    \item Class 1: $0\leq z\leq z_0$, both ends give zero flux and \eqref{bpt:profiles} is an exact tower. The mode $z^3(k^3-2/5)$ gives $m_1^2L^2\leq24$ even for a flat base of arbitrary moduli. Allowed first surface harmonics improve this to $m_1^2L^2\leq9$ for the sphere and $m_1^2L^2<11.517$ for a hyperbolic surface.

    \item Class 2: $0\leq z\leq z_1$, the nonzero flux at $z_1$ excludes all $n>0$ in \eqref{bpt:profiles}. We can still excite the graviton along the unit two-sphere forming the base. A first spherical harmonic has Rayleigh quotient $9$ upon pullback, giving $m_1^2L^2\leq9$.

    \item Class 3: $z_1\leq z\leq z_0$, $z_1$ is the lower endpoint. The boundary term now lowers the Rayleigh quotient or vanishes. Since the functions $\psi_n$ are orthogonal in both terms of the action, we can take a linear combination of the first $n+1$, including the constant, orthogonal to the first $n$ KK modes. Thus
    \begin{align}
         m_n^2L^2\leq3n(3n+5),\qquad n\geq1 .
    \label{bpt:levelBound}
    \end{align}
    In particular $m_1^2L^2\leq24$. When $z_1=0$ the boundary term vanishes and the $\psi_n$ again give an exact tower of KK gravitons.

\end{itemize}

\subsubsection*{Fibrations over a hyperbolic surface}
\begin{figure}[htb]
 \centering
 \begin{tikzpicture}[font=\small,line cap=round]
  \colorlet{fibre}{blue!62!black}
  \colorlet{stack}{red!75!black}
  \colorlet{base}{teal!78!black}
  \draw[fibre!65,densely dashed] (0,0)--(6.6,0);
  \foreach \x/\rad/\col in {.85/.30/fibre,1.95/.47/fibre,3.3/.56/stack,4.65/.47/fibre,5.75/.30/fibre}{
   \begin{scope}[shift={(\x,0)},scale=\rad]
    \draw[draw=\col,fill=\col!7,thick] (0,0) circle (1);
    \draw[\col,densely dashed] (-1,0) arc (180:0:1 and .32);
    \draw[\col] (-1,0) arc (180:360:1 and .32);
   \end{scope}
  }
  \fill[fibre] (0,0) circle (1.6pt) node[above=10pt] {D6 pole};
  \fill[fibre] (6.6,0) circle (1.6pt) node[above=10pt] {regular pole};
  \node[fibre] at (1.95,.78) {$S^2$};
  \node[stack] at (3.3,.82) {D8};
  \draw[->] (0,-.82)--(6.6,-.82) node[right] {$y$};
  \draw[->,thick] (7.55,0)--(9.05,0) node[midway,above] {$\pi$};
  \begin{scope}[shift={(11.15,0)}]
   \draw[draw=base,fill=base!6,thick]
    (-1.8,-.48) .. controls (-.8,-1.1) and (.8,-1.1) .. (1.8,-.48)
    .. controls (1.48,-.12) and (1.48,.3) .. (1.8,.86)
    .. controls (.8,.24) and (-.8,.24) .. (-1.8,.86)
    .. controls (-1.48,.3) and (-1.48,-.12) .. cycle;
   \draw[base!55] (-1.56,.19) .. controls (-.7,-.063) and (.7,-.063) .. (1.56,.19);
   \draw[base!55] (0,-.945)--(0,.395);
   \fill[base] (0,0) circle (2pt);
   \node[base] at (.87,-.42) {$\Sigma_g$};
  \end{scope}
 \end{tikzpicture}
 \caption{The projection $\pi$ onto $\Sigma_g$. A surface harmonic $f$ lifts to a graviton $f\circ\pi$ constant along the fibre shown on the left. A D8 stack wraps $\Sigma_g$ and the $S^2$ at a fixed value of the interval coordinate $y$.}
 \label{fig:surface}
\end{figure}
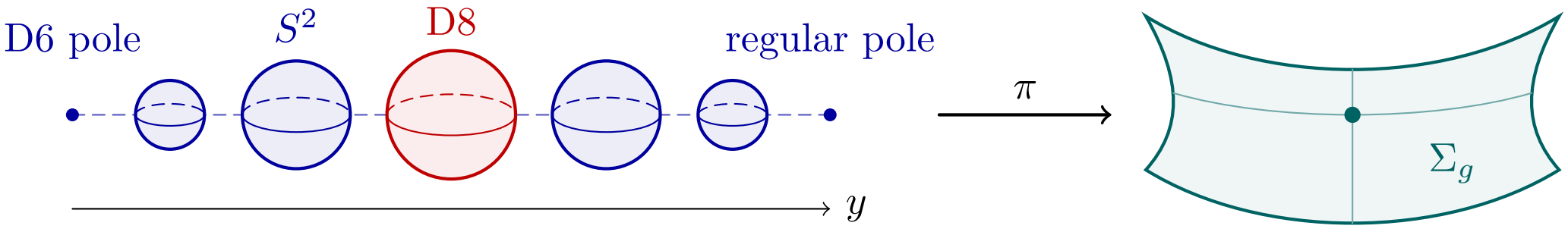

Ref.~\cite{AFPT} constructed a family of supersymmetric $\AdS_5$ solutions of type IIA related to $\AdS_7$ solutions by a universal map. The proposed dual description is a compactification of a six-dimensional $\mathcal N=(1,0)$ SCFT on a Riemann surface $\Sigma_g$ with a topological twist. In the bulk this twist fibres the azimuthal circle of the two-sphere over $\Sigma_g$. The fluxes determine how the size of the $S^2$ varies along the interval in Figure~\ref{fig:surface}. Whenever a first surface harmonic survives the projections and boundary conditions, we find that the surface metric alone fixes the gap,
\begin{equation}
                 m_1^2L^2=\lambda_1(\Sigma_g).
 \label{afpt:gap}
\end{equation}
Here $\Sigma_g$ has Gaussian curvature $-3$ in AdS units. In fact, the entire spin-two spectrum below $m^2L^2=12$ coincides with the allowed scalar spectrum of $\Sigma_g$, including multiplicities. This holds also for a D6 stack at one end and an O6-plane at the other. At fixed surface metric, adding or moving D8-branes leaves these masses unchanged.

A graviton mode that depends only on the coordinates of $\Sigma_g$ carries no angular momentum on the $S^2$ and hence does not feel the twist. Moreover, the same warp factor multiplies $\AdS_5$ and $\Sigma_g$, so it drops out of the ratio of the surface and AdS kinetic terms. Thus every allowed surface harmonic with $-\Delta_{\Sigma_g}f=\lambda f$ gives a graviton with $m^2L^2=\lambda$. Its normal flux vanishes identically at each D8 stack. Similar modes occur for M5-branes wrapped on a Riemann surface (see Section~6.1 of Ref.~\cite{Cheeger}).

To establish \eqref{afpt:gap} we must exclude lighter excitations along the fibre. For a mode carrying angular momentum on the $S^2$, the angular kinetic term alone contributes at least $18$ to $m^2L^2$. One might still expect a light radial mode if the interval is long. However, supersymmetry relates the radial kinetic term to the measure that fixes the norm of the radial mode. This gives a lower bound of $12$ on the first radial excitation, with a nonnegative contribution from each D8 stack owing to its positive tension. These bounds follow from the bulk action with the matching conditions \eqref{eq:jump} and the even boundary condition at O6 ends (see Appendix~\ref{app:surface} for the derivation).

Since $\lambda_1(\Sigma_g)<11.517$ for all $g\geq2$ by Refs.~\cite{YangYau,ElSoufiIlias,Gonality,KMP}, the first surface harmonic gives the gap \eqref{afpt:gap}.\footnote{At curvature $-1$ the large genus bound $1/4$ of Ref.~\cite{Huber} is approached along a sequence of closed surfaces~\cite{HideMagee}. Rescaling to curvature $-3$ triples the eigenvalues. Thus, if a first harmonic survives, $\limsup_{g\to\infty}m_1^2L^2\leq3/4$ and $\limsup_{g\to\infty}\Delta_1\leq2+\sqrt{19}/2\simeq4.18$.} The gap can change if the projection removes all the lightest surface harmonics.

For a single D6 stack and a smooth pole we can determine the full spectrum, including the charged surface harmonics (see \eqref{afpt:whole} for the modes and their masses). The purely radial modes have $m^2L^2=2n(2n+5)$, with the first excitation at $14$.

\section{Type IIB and the R-charge of KK gravitons}\label{sec:IIB}

For an internal graviton mode $\psi$, substituting $\psi^n$ in \eqref{eq:wave} produces a term proportional to $\dd\psi\cdot\dd\psi$. In M-theory $|\dd y|^2=e^{6A}-4y^2$ in AdS units, so powers of $y$ need not be eigenfunctions (see Section~\ref{sec:Mmode} for details). In type IIB this term is fixed by the complex bilinear alone.

\subsection{A universal tower of gravitons and the R-charge bound}\label{five:susywarped}\label{iib:charge}

We use the conventions of Ref.~\cite{IIBGMSW}, with $G$ an internal complex three-form and $F_5=c(\vol_{\AdS_5}+\vol_{\bar g})$ self-dual. Since $G\wedge G^*=0$, the Bianchi identity sets the real coefficient $c$ to a constant in the bulk. A graviton is neutral under the composite $\mathrm U(1)$ of type IIB. The opposite charges of $\chi_1$ and $\chi_2$ cancel in the invariant pairing $B$ of Appendix~\ref{app:conventions}. With $|\chi_1|^2+|\chi_2|^2=2$ and Hermitian $\gamma_a$ in a $\bar g$-orthonormal frame, the two neutral bilinears are
\begin{equation}
 S=B(\chi_2,\chi_1),\qquad K_a=B(\chi_1,\gamma_a\chi_2),\qquad \Psi=e^{4A}S .
 \label{eq:Sdef}
\end{equation}
Thus $S$ and $K$ are neutral even in the presence of axio-dilaton monodromy. They can still carry R-charge, which measures momentum along an isometry of $X$. When $\Psi$ is globally defined and $S\not\equiv0$, its powers give a tower of charged KK gravitons.\footnote{The same scalar appears in the cone construction of Ref.~\cite{Gabella}. In our conventions the degree-one part of the odd pure spinor is $-\dd(r^3\Psi)/24$, with $r$ the cone radius in AdS units.} The factor $e^{4A}$ absorbs the warp derivatives in the equation for $S$. The Killing spinor equations of Refs.~\cite{IIBGMSW,IIBCouzens} then give $\dd\Psi=3i e^{4A}K/L$. Taking the divergence with the graviton measure $e^{8A}\vol_{\bar g}$ requires $\bar\nabla^a(e^{12A}K_a)$. The five-form terms cancel between the two spinors, leaving $7i e^{12A}S/L$. Using also $K_aK^a=S^2$, we find (see Appendix~\ref{app:traces} for details)
\begin{equation}
 -L^2\D\Psi=21\Psi,\qquad L^2\dd\Psi\cdot\dd\Psi=-9\Psi^2 .
 \label{five:susymode}
\end{equation}
The product rule involves $\dd\Psi\cdot\dd\Psi$ without complex conjugation. Thus both terms in $\D\Psi^n$ are proportional to $\Psi^n$ and for $n\geq2$ we find
\begin{equation}
 \begin{aligned}
  -L^2\D\Psi^n
 &=-nL^2\Psi^{n-1}\D\Psi-n(n-1)L^2\Psi^{n-2}\dd\Psi\cdot\dd\Psi\\
  &=\big[21n+9n(n-1)\big]\Psi^n=3n(3n+4)\Psi^n .
 \end{aligned}
 \label{iib:powers}
\end{equation}
Including $n=1$ and using $m^2L^2=\Delta(\Delta-4)$ we obtain
\begin{equation}
 m^2L^2=3n(3n+4),\qquad \Delta=4+3n,\qquad n=1,2,\ldots .
 \label{five:susytower}
\end{equation}
In particular $m_1^2L^2\leq21$. On a smooth compact space without boundary this construction applies precisely for nonconstant $A$. If $S\equiv0$, one spinor vanishes and the five-form flux fixes $A$. Conversely, if $A$ is constant, $|\Psi|^2$ cannot have a positive maximum and hence vanishes everywhere (see Appendix~\ref{app:traces}). At fixed R-charge $R$, completing the square in the graviton kinetic term gives $m^2L^2\geq |q|(|q|+4)$ with $|q|=3|R|/2$ in the absence of boundary terms. Each allowed $\Psi^n$ saturates the bound at $q=3n$ and is, up to normalisation, the unique lightest graviton at this charge (see Appendix~\ref{app:charge} for the derivation and proof of uniqueness). The lightest graviton at $q=3$ need not be the lightest massive graviton. A regular, single-valued root of $\Psi$ would give a lighter mode with smaller charge. For $c=0$ on a smooth compact space, $\Psi$ has zeros and its phase winds by $2\pi$ around each of them. A fractional power is then multivalued. In the warped $\AdS_5$ solution studied in Ref.~\cite{IIBBMR}, dual to a four-dimensional $\mathcal N=1$ SCFT, $\Psi$ has a double zero. Its square root is single-valued and gives a graviton with $q=3/2$ and $m^2L^2=33/4$ (see Appendix~\ref{app:iibchecks} for details). At defects satisfying \eqref{eq:cap} with bounded $e^{8A}$, every single-valued $\Psi^n$ obeying the projections and matching conditions of Section~\ref{sec:spin} remains a KK mode. See Appendix~\ref{app:iibchecks} for the boundary conditions at defects and the restriction on five-brane throats. A phase projection of order $p$ keeps $\Psi^p$ and its powers. The neutral function $|\Psi|^2$ gives a bound independent of $p$ (see Appendix~\ref{app:phase} for the derivation).

\subsection{Sasaki--Einstein spaces}\label{sec:sasaki}\label{five:se}

When $S\equiv0$, the tower generated by $\Psi$ disappears. Can we still find a light KK graviton? The warp factor is now constant and $|c|=4e^{4A}/L$ by \eqref{five:spinbil} and \eqref{five:fierz}. The five-form alone accounts for the AdS curvature, so the external Einstein equation sets $G=0$. On a smooth compact $X$ the axio-dilaton is then constant and supersymmetry requires $X$ to be Sasaki--Einstein~\cite{IIBGMSW,Sparks} (see Appendix~\ref{app:sasaki}).

The Reeb vector dual to the contact one-form $\eta$ generates the R-symmetry. On the round $S^5\subset\mathbb C^3$, whose radius is one in AdS units, this symmetry rotates all three $z_i$ by the same phase. The charged mode $z_1$ has $m^2L^2=5$. Taking its absolute square and subtracting the massless mode gives the neutral graviton $|z_1|^2-1/3$ with $m^2L^2=12$. Here $|z_1|^2=\eta(V)$, where $V$ rotates $z_1$ alone. More generally, whenever $X$ admits a Killing vector $V$ preserving $\eta$ and independent of the R-symmetry, the same construction gives~\cite{HMP} (see Appendix~\ref{app:sasaki})
\begin{equation}
 -\bar\Delta\big(\eta(V)-\av{\eta(V)}\big)
 =12\big(\eta(V)-\av{\eta(V)}\big),\qquad m_1^2L^2\leq12 .
 \label{se:potential}
\end{equation}
Even without an additional isometry, we can use the same idea. A locally defined homogeneous holomorphic function $P=r^k\psi$ of degree $k>0$ on the cone $\dd r^2+r^2\dd\bar s^2$ is harmonic, so
\begin{equation}
 0=\Delta_C(r^k\psi)=r^{k-2}\big[\bar\Delta\psi+k(k+4)\psi\big],
 \label{iib:coneLaplacian}
\end{equation}
where $\Delta_C$ is the cone Laplacian. A single-valued $\psi$ gives a charged graviton with $m^2L^2=k(k+4)$ (see eq.~(2.14) of Ref.~\cite{GMSY}). Even if $\psi$ picks up a phase around a closed curve, $|\psi|^2$ is single-valued and neutral. In general, subtracting its average leaves a superposition of massive gravitons. In Appendix~\ref{app:cone} we construct such a profile and bound the mass of the lightest graviton it excites. For every smooth compact Sasaki--Einstein five-manifold we find
\begin{equation}
 m_1^2L^2<4491,\qquad \Delta_1<69.1 .
 \label{se:gap}
\end{equation}

Together with \eqref{five:susytower}, this rules out parametric scale separation in smooth, compact, source-free type IIB solutions with a global Killing spinor pair. In the presence of seven-branes, the axio-dilaton can vary even when $S\equiv0$. For a class of such solutions with $G=0$ and five-form flux~\cite{Ftheory}, we obtain a tower of massive gravitons with $m_1^2L^2\leq21$ (see Appendix~\ref{app:sevenIIB} for details).

\section{Conclusions and outlook}\label{sec:discussion}

Parametric scale separation requires the lightest massive KK graviton to become arbitrarily heavy in AdS units. We have ruled out this limit for smooth, compact, source-free supersymmetric $\AdS_5$ vacua of type II and eleven-dimensional supergravity with globally defined Killing spinors. The Killing spinor equations~\cite{Mclass,AFPT,CMP,IIBGMSW,IIBCouzens} can fix a KK mass exactly. To bound the gap, however, we need only a superposition of massive KK gravitons. We obtain one by subtracting the weighted mean of a nonconstant spinor bilinear. The Rayleigh quotient then averages their squared masses and hence bounds $m_1^2$ from above (Section~\ref{sec:spin}).

In M-theory the two chiral components of the internal Killing spinor give the massless mode $|\chi_+|^2+|\chi_-|^2=1$. Their difference $y=\tfrac12 e^{3A}\big(|\chi_+|^2-|\chi_-|^2\big)$ gives a massive graviton with $m^2L^2=12$ (Section~\ref{sec:Mmode}).\footnote{The same scalar $y$ appears in the null deformations of Ref.~\cite{OP}. For spin-two spectra in M-theory and its type IIA reductions, see Refs.~\cite{GM1,GM2,Lima}.} For M5-branes wrapped on a disc with $\ell=1$, a lighter graviton sets the exact gap $\Delta_1=4+\min(N,K)/(N+K)$ (Section~\ref{sec:disc}). The gap is symmetric under $N\leftrightarrow K$ and an entire tower becomes light for either $K\gg N$ or $N\gg K$. The $\AdS_4$ solutions with an unbounded gap in Ref.~\cite{CollapseEinstein} evades the argument for the universal mode since seven-dimensional spinors admit no such chiral decomposition.

In type IIA the Romans mass sources the equation for $y$. At a maximum of $y$ the R-symmetry Killing vector vanishes. Extremising $\widetilde y$ on this fixed locus forces $F_0=0$ in the smooth source-free case. Thus $y$ again gives $m^2L^2=12$ and the internal space fibres over $S^1$ (see Section~\ref{five:susyA}).

In type IIB we construct the complex scalar $\Psi=e^{4A}S$, where $S=B(\chi_2,\chi_1)$ is the antisymmetric pairing of the two internal Killing spinors (see also Ref.~\cite{Gabella} for the role of $\Psi$ on the cone). For nonconstant $A$, the powers $\Psi^n$ give an infinite tower of KK gravitons with $m^2L^2=3n(3n+4)$ and $\Delta=4+3n$. They saturate the R-charge bound and are thus the lightest gravitons at $|R|=2n$ for each $n\geq1$. For constant warping $\Psi$ vanishes and the internal space is Sasaki--Einstein, giving $m_1^2L^2<4491$. An additional continuous isometry preserving $\eta$ improves this to $m_1^2L^2\leq12$ (see Sections~\ref{five:susywarped} and \ref{five:se}).

\subsection*{What is ruled out and what remains open}

Even finding one light graviton renders a doomsday scenario for parametric scale separation. However, it leaves open whether the rest of the modes of the KK tower can decouple. For the smooth vacua and the D6 and D8 configurations of Section~\ref{sec:D8}, we find
\begin{equation}
 m_jL\leq C(j+1),\qquad j=1,2,\ldots ,
 \label{levels:bound}
\end{equation}
counting multiplicities, with $C$ independent of $j$ and of the solution (see Appendix~\ref{sec:levels}). Thus, the remaining KK tower cannot become parametrically heavy in AdS units. 

In type IIA, localised sources can allow $F_0\ne0$, opening up the possibility of a mechanism similar to that responsible for scale separation in the $\AdS_4$ vacua of Ref.~\cite{DGKT}. We rule out this possibility for a class of solutions with localised D-branes. For constant $F_0$ and ordinary D6 poles, the integrated Einstein and dilaton equations bound the kinetic term of $F_0e^{4A+\phi}$, which sources the equation for $y$. In the presence of D8-branes this quantity is discontinuous across the stacks. The spinor overlap $a_1$, however, remains continuous and gives the upper bound in Table~\ref{tab:summary}. For the fibrations of Ref.~\cite{AFPT} we obtain a stronger result. The geometry of $\Sigma_g$ alone determines the entire spin-two spectrum below $m^2L^2=12$, irrespective of the D8 positions, provided the corresponding surface harmonics survive the projections (see Section~\ref{five:AFPTbase}).

It remains to be seen whether more general configurations of localised sources can evade such bounds. In particular, for intersecting sources one must derive the matching conditions from the source action and determine how any localised kinetic terms modify the Rayleigh quotient.
\begin{center}
\small
\renewcommand{\arraystretch}{1.15}
\begin{tabular}{@{}>{\raggedright\arraybackslash}p{.225\linewidth}@{\hspace{.03\linewidth}}>{\raggedright\arraybackslash}p{.375\linewidth}@{\hspace{.03\linewidth}}>{\raggedright\arraybackslash}p{.34\linewidth}@{}}
\toprule
\textbf{Localised sources} & \textbf{Constraint} & \textbf{What remains open}\\
\midrule
O6- or O8-planes at divergent string coupling & With the boundary and matching conditions of Section~\ref{five:O6max}, $F_0$ cannot have the same nonzero sign throughout $X$. & Can $m_1L$ grow without bound if $F_0$ vanishes in a region or changes sign across a D8 stack?\\
\addlinespace
Unmagnetised O8-planes of finite tension & With all other tensions positive, $m_1L$ remains bounded if $L^2\av{e^{2A}\sum_{\rm O8}|\tau_i|}$ stays a fixed amount below $16$ (Appendix~\ref{app:odd}). & Can the weighted O8 tension approach or exceed $16$ while supergravity remains under control?\\
\addlinespace
Seven-branes in type IIB & Under the assumptions of Appendix~\ref{app:sevenIIB}, the tower in \eqref{seven:tower} gives $m_1^2L^2\leq21$. & Can more general bundles, projections or boundary conditions remove all light KK gravitons?\\
\bottomrule
\end{tabular}
\end{center}

A concrete starting point would be to localise the D4 charge smeared over $\Sigma_g$ in the O8--D8 solutions of Section~\ref{sec:BPT}. In class~3 the $n=1$ mode in \eqref{bpt:profiles} gives $m_1^2L^2\leq24$ even when its normal flux at $z_1$ is nonzero. After localisation one could first check whether this mode, or a deformation of it, is still allowed in the quadratic action. If its Rayleigh quotient in the backreacted geometry remains bounded in AdS units, this alone rules out parametric scale separation (see \eqref{eq:gap}).

\subsection*{Acknowledgements}
ARK thanks Steven Hsia Weilong for various conversations on scale separation. MH would like to thank Abu Mohammad Khan for various conversations and unwavering support. ARK acknowledges support from the Czech Science Foundation (GA\v{C}R) through the grant ``One loop in ten and eleven dimensions'' (GA26-22343S). We used OpenAI's ChatGPT 6.3 Astra and Anthropic's Claude Opus 5.6 to help prepare the manuscript and cross-check the calculations. Interestingly, GPT-6.3 Astra located the relevant reference on hyperbolic surfaces and obtained the bound on the KK gap at large genus in Section~\ref{five:AFPTbase}. We have verified the results and also take full responsibility for the manuscript.

\appendix
\addtocontents{toc}{\protect\setcounter{tocdepth}{1}}
\section{Conventions and supersymmetry variations}\label{app:conventions}

\subsection*{Metrics, masses and KK modes}

We use signature $(-,+,\ldots,+)$. Indices $M,N$ run over the full spacetime, $\mu,\nu$ over $\AdS_5$ and $a,b$ or $m,n$ over the internal space $X$. The AdS metric has $\Ric_{\AdS_5}=-4g_{\AdS_5}/L^2$. We factor out the same warp factor from both parts of the Einstein-frame metric. Thus
\begin{equation}
 g^{(E)}_{ab}=e^{2A}\bar g_{ab},\qquad
 g^{(s)}_{ab}=e^{2A+\phi/2}\bar g_{ab},\qquad
 |\dd f|_{\bar g}^2=e^{2A+\phi/2}|\dd f|_s^2 ,
 \label{conv:frames}
\end{equation}
where $f$ is a scalar on $X$ and $s$ denotes the string frame. In Sections~\ref{sec:M} and \ref{sec:IIA} we set $L=1$ in the Killing spinor equations and restore $L$ in the masses. In Section~\ref{sec:IIB} we keep $L$ explicit until the discussion of Sasaki--Einstein spaces in Section~\ref{sec:sasaki}.

Both indices of $\delta g_{\mu\nu}=e^{2A}h_{\mu\nu}\psi$ lie along $\AdS_5$, so $\psi$ is a scalar on $X$. We reserve $\psi_M$ for the gravitino. For the kinetic term and products of scalar functions on $X$ we use, with $\dd\mu$ as in \eqref{eq:gap},
\begin{equation}
 \av{f^*(-\D g)}=\av{\dd f^*\cdot\dd g},\qquad
 \D(fg)=f\D g+g\D f+2\,\dd f\cdot\dd g .
 \label{conv:products}
\end{equation}

The first identity assumes vanishing surface terms. The dot denotes contraction with $\bar g$ without complex conjugation, so $|\dd\Psi|^2=\dd\Psi^*\cdot\dd\Psi$. For $-\D\psi=m^2\psi$ the dual spin-two dimension is $\Delta=2+\sqrt{4+m^2L^2}$. We denote the first positive mass by $m_1$.

\subsection*{Spinors and forms}

We take the Killing spinors to commute. We denote the higher-dimensional, AdS and internal spinors by $\epsilon$, $\epsilon_{\rm AdS}$ and $\chi_I$, respectively. In an orthonormal frame $\{\Gamma_M,\Gamma_N\}=2\eta_{MN}$ and the internal $\gamma_a$ are Hermitian with $\{\gamma_a,\gamma_b\}=2\delta_{ab}$. Antisymmetrisation includes $1/p!$. For a $p$-form we use
\begin{equation}
 \Gamma^{M_1\ldots M_p}=\Gamma^{[M_1}\cdots\Gamma^{M_p]},\qquad
 \slashed F_p=\frac1{p!}F_{M_1\ldots M_p}\Gamma^{M_1\ldots M_p},\qquad
 |F_p|^2=\frac1{p!}F_{M_1\ldots M_p}F^{*M_1\ldots M_p}.
 \label{conv:forms}
\end{equation}
For forms defined on $X$, the slash uses $\gamma_a$ in the indicated metric. On the unwarped AdS metric the external spinor satisfies $\nabla_\mu\epsilon_{\rm AdS}=\rho_\mu\epsilon_{\rm AdS}/(2L)$, with $\{\rho_\mu,\rho_\nu\}=2\eta_{\mu\nu}$.

\subsection*{Eleven dimensions}

We take $\Gamma_\mu=\rho_\mu\otimes\gamma_*$, $\Gamma_a=1\otimes\gamma_a$ and $\gamma_*=-i\gamma_1\cdots\gamma_6$. The Majorana spinor is the sum of $e^{A/2}\epsilon_{\rm AdS}\otimes\chi$ and its charge conjugate. The eleven-dimensional gravitino variation can be written in two equivalent forms,
\begin{equation}
 0=\delta\psi_M=\nabla_M\epsilon+\tfrac1{288}
 \left(\Gamma_M{}^{NPQR}-8\delta_M^N\Gamma^{PQR}\right)G_{NPQR}\epsilon ,
 \label{conv:eleven}
\end{equation}
\begin{equation}
 0=\delta\psi_M=\nabla_M\epsilon+\tfrac1{288}
 \left(\Gamma_M\Gamma^{NPQR}G_{NPQR}-12G_{MPQR}\Gamma^{PQR}\right)\epsilon .
 \label{conv:elevenexpanded}
\end{equation}
Expanding the antisymmetric product $\Gamma_M{}^{NPQR}$ gives four additional contractions. To find $\dd y$ we differentiate the difference of the chiral norms using \eqref{m:internal}. The expectation value of the commutator of $\gamma_*\gamma_a$ with the Hermitian matrix in \eqref{m:algebraic} then eliminates $G_4$,
\begin{equation}
 \partial_a\sin\zeta+\chi^\dagger\gamma_a\chi
 =\tfrac1{12}e^{-3A}G_{abcd}\chi^\dagger\gamma_*\gamma^{bcd}\chi
 =3(\chi^\dagger\gamma_a\chi-\sin\zeta\,\partial_a A).
 \label{conv:chiralityDerivative}
\end{equation}
For imaginary antisymmetric $\gamma_a$, contracting \eqref{m:algebraic} with $\chi^T\gamma_*$ gives $\chi^T\chi=0$ due to antisymmetry. Thus the real and imaginary parts of $\chi$ are orthogonal with equal norm. Acting on the real part with $i\gamma_a$ and $i\gamma_*$ gives an orthogonal basis of its complement in $\mathbb R^8$. Expanding the imaginary part in this basis, we find $\sum_a(\chi^\dagger\gamma_a\chi)^2+\sin^2\zeta=1$.

\newpage
\subsection*{Type IIA}

We take $\gamma_{12345}=1$ in an oriented orthonormal frame on $X$. We follow Ref.~\cite{CMP} for the type IIA supersymmetry variations, except that we reverse the sign of all RR field strengths at fixed spinors, as in Ref.~\cite{AFPT}. The Majorana--Weyl spinors $\epsilon_1,\epsilon_2$ have opposite chirality. We include the RR field strength $F=\sum_{p=0,2,\ldots,10}F_p$, and its dual $F_{10-p}=(-1)^{p/2}*_{10}F_p$ for $p=0,2,4$, where $*_{10}$ is the string-frame Hodge star. With $\slashed F=\sum_p\slashed F_p$ and $\slashed H_M=\tfrac12(H_3)_{MNP}\Gamma^{NP}$ the first gravitino and dilatino equations read
\begin{equation}
 \begin{aligned}
  0=\delta\psi^1_M&=\left(\nabla_M-\tfrac14\slashed H_M\right)\epsilon_1
                   -\tfrac{e^\phi}{16}\slashed F\Gamma_M\epsilon_2,\\
  0=\delta\lambda^1&=\left(\slashed d\phi-\tfrac12\slashed H_3\right)\epsilon_1
                   -\tfrac{e^\phi}{16}\Gamma^M\slashed F\Gamma_M\epsilon_2 .
 \end{aligned}
 \label{conv:IIA}
\end{equation}
For the second pair exchange $\epsilon_1,\epsilon_2$, reverse the sign of $H_3$ and replace each $F_p$ by $(-1)^{p/2}F_p$ in the RR terms. In the reduction to \eqref{d8:KSE} the electric and magnetic terms contribute equally. The relative dilatino coefficients follow from $\Gamma^M\slashed F_p\Gamma_M=(10-2p)\slashed F_p$ for even $p$.

We normalise the internal spinors such that $|\chi_1|^2=|\chi_2|^2=e^{A+\phi/4}$. Following \eqref{five:overlap}, we write $a=a_1+i a_2$. The trace in Appendix~\ref{app:scalarIIA} reverses the order of the spinors,
\begin{equation}
 e^{-A-\phi/4}\chi_1^\dagger\chi_2=a,\qquad
 e^{-A-\phi/4}\tr(\chi_1\chi_2^\dagger)=\bar a .
 \label{conv:IIAoverlap}
\end{equation}
Conjugation flips the sign of $\operatorname{Im}(a)$, fixing the relative sign in $y=-e^{3A-\phi/4}a_1/2$ and $\widetilde y=e^{A-3\phi/4}a_2$.

\subsection*{Type IIB}

The type IIB supersymmetry parameters have the same chirality and combine into a complex Weyl spinor $\epsilon$. In the Einstein frame we use the composite $\mathrm U(1)$ charges of Ref.~\cite{IIBGMSW}. In terms of $\tau=C_0+i e^{-\phi}$, the NS--NS two-form $B_2$ and the RR two-form $C_2$,
\begin{equation}
 G=i e^{\phi/2}(\tau\,\dd B_2-\dd C_2),\qquad
 Q=-\frac{\dd\,\mathrm{Re}\,\tau}{2\,\mathrm{Im}\,\tau},\qquad
 D_M\epsilon=(\nabla_M-iQ_M/2)\epsilon .
 \label{conv:IIBfields}
\end{equation}
For the self-dual $F_5$ of Section~\ref{five:susywarped}, the gravitino and dilatino equations are
\begin{equation}
 \begin{aligned}
  0&=D_M\epsilon+\frac{i}{192}(F_5)_{MNPQR}\Gamma^{NPQR}\epsilon
 -\frac1{96}\left(\Gamma_M{}^{NPQ}G_{NPQ}-9\Gamma^{NP}G_{MNP}\right)\epsilon^c ,\\
  0&=-\frac{\Gamma^M\partial_M\tau}{2\,\mathrm{Im}\,\tau}\epsilon^c
       +\frac i{24}\Gamma^{MNP}G_{MNP}\epsilon ,
 \end{aligned}
 \label{conv:IIB}
\end{equation}
where $\Gamma_M{}^{NPQ}$ is fully antisymmetric. In \eqref{iib:kse} we use the frame of $\bar g$ and $\mathcal G_I=3!\,e^{-2A}\slashed G_I$, where $G_1=G$ and $G_2=G^*$. Hence $\mathcal G_1^\dagger=-\mathcal G_2$.

We normalise the internal spinors such that $|\chi_1|^2+|\chi_2|^2=2$. The invariant pairing on the four-component internal spinors is $B(\chi_2,\chi_1)=\chi_2^T B\chi_1$, with $B^T=-B$, $B^\dagger B=1$ and $\gamma_a^T B=B\gamma_a$. Thus $\chi_2^\dagger\chi_1=0$ does not force $S=B(\chi_2,\chi_1)$ to vanish. Here $\gamma_5$ denotes the fifth internal gamma matrix.

Since $(B\gamma_a)^T=-B\gamma_a$, interchanging the spinors changes the sign of $K_a=B(\chi_1,\gamma_a\chi_2)$. As shown in Appendix~\ref{app:traces},
\begin{equation}
 K_aK^a=S^2,\qquad K_aK^{*a}=2|\chi_1|^2|\chi_2|^2-|S|^2,\qquad K_5^a K_a=-S .
 \label{conv:IIBcontractions}
\end{equation}
The real Killing vector $K_5$ generates the R-symmetry. Although the opposite composite $\mathrm U(1)$ charges of $\chi_1,\chi_2$ cancel in $S$ and $K$, the internal graviton mode $\psi$ can carry momentum along $K_5$. In the normalisation of Appendix~\ref{app:charge},
\begin{equation}
 \mathcal L_{K_5}\psi=-iq\psi/L,\qquad |q|=3|R|/2,\qquad q(\Psi^n)=3n .
 \label{conv:Rcharge}
\end{equation}
On the disc (Appendix~\ref{app:disc}), $q$ is the momentum along $\chi_{\rm T}$, $\phi$ an angle and $K$ a flux integer. In type IIB $\phi$ is the dilaton, and $K$ a complex one-form.

\clearpage

\section{Supersymmetry and KK gravitons in type IIA}\label{app:IIA}

\subsection{Spinor bilinears and the Romans mass}\label{app:scalarIIA}

The Romans mass sources the graviton equation for $y$. Where the R-symmetry circle shrinks, we can also determine $F_0$ from $\dd\widetilde y$. With $L=1$ and $g^{(s)}_{mn}=e^{2A+\phi/2}\bar g_{mn}$, Section~\ref{sec:spin} gives
\begin{equation}
 \dd\mu=\frac{e^{3A-5\phi/4}\vol_s}{\int_X e^{3A-5\phi/4}\vol_s},\qquad
 \D f=e^{-3A+5\phi/4}\operatorname{div}_s
             (e^{5A-3\phi/4}\nabla_s f) .
 \label{five:Adrift}
\end{equation}
Here $\vol_s=e^{5A+5\phi/4}\vol_{\bar g}$.

In the orthonormal string-frame coframe $v,\mathrm{Re}\,w,\mathrm{Im}\,w,\mathrm{Re}\,u,\mathrm{Im}\,u$ of Ref.~\cite{AFPT}, the normalised bispinor $\psi^1=e^{-A-\phi/4}\chi_1\chi_2^\dagger$ gives
\begin{equation}
 4[\psi^1_+]_0=\bar a,\qquad 4[\psi^1_-]_1=k_1=\bar a v+bw,\qquad k_2=-bv+aw .
 \label{five:bispinor}
\end{equation}
With $y$ as in \eqref{five:IIAscalars}, local supersymmetry gives
\begin{equation}
 \dd x=\omega=e^{4A}\mathrm{Re}\,k_1,\qquad
 \dd y=e^{2A-\phi/2}\mathrm{Im}\,k_1,\qquad
 \dd(e^{4A}bu)=3i e^{3A-\phi/4}u\wedge k_2 .
 \label{five:structureEquations}
\end{equation}
The second equation gives $|\dd y|_s^2=e^{4A-\phi}(a_2^2+b^2)$ as in \eqref{five:Ay}. If $b$ vanished on an open set, the last equation would require $a\,u\wedge w=0$ with $|a|=1$. Since $u$ and $w$ are independent, every open patch contains points with $b\ne0$, where $y$ is a good local coordinate.

To compute $\D y$ we need the volume form and the $xy$ and $yy$ components of the inverse metric. From \eqref{five:bispinor}, $|\mathrm{Re}\,k_1\wedge\mathrm{Im}\,k_1|_s^2=b^2$. Both one-forms are orthogonal to the unit one-form $\mathrm{Re}\,k_2=-e^{A+\phi/4}b(\dd\varphi+\rho)/3$ along the circle. The connection $\rho$ drops out of the determinant, giving $3e^{5A-3\phi/4}\sqrt{\det g^{(s)}}=h$, where $h$ is the area density of the two-dimensional base. Differentiating $\tfrac i2u\wedge\bar u$ using \eqref{five:structureEquations} and $b\,\mathrm{Im}\,k_2=a_2\,\mathrm{Re}\,k_1+a_1\,\mathrm{Im}\,k_1$ gives
\begin{equation}
 (\partial_x,\partial_y)(h e^{8A}b^2)=6h e^{2A+\phi/2}(\widetilde y,-2y)
 \label{five:volumeDerivatives}
\end{equation}
and hence
\begin{equation}
 h g^{xy}_{(s)}=-\tfrac{\widetilde y}{6}\partial_y(h e^{8A}b^2),\qquad
 h g^{yy}_{(s)}=h e^{8A}b^2 e^{-4A-\phi}+\tfrac{\widetilde y}{6}\partial_x(h e^{8A}b^2).
 \label{five:inverseMetric}
\end{equation}
The mixed derivatives of $h e^{8A}b^2$ cancel in \eqref{five:Adrift}, leaving
\begin{equation}
 \begin{aligned}
  \D y&=\frac{e^{2A+\phi/2}}h\left[\partial_x(hg^{xy}_{(s)})+\partial_y(hg^{yy}_{(s)})\right]\\
  &=-12y+e^{4A+\phi}\left[e^{6A-\phi/2}b^2\partial_y e^{-4A-\phi}
                   +2y\partial_x \widetilde y+\widetilde y\partial_y \widetilde y\right].
 \end{aligned}
 \label{five:scalarLaplacian}
\end{equation}
The derivative along $e^{-A-\phi/4}\mathrm{Re}(a k_1)$ is $-2y\partial_x-\widetilde y\partial_y$. By supersymmetry the expression in brackets is $F_0$~\cite{AFPT}. Hence $\D y+12y=F_0e^{4A+\phi}$ as in \eqref{five:Ay}.

The coordinate $y$ can fail where the circle shrinks. To take this limit we use $|\partial_y|_s\leq e^{-2A+\phi/2}/|b|$ and $|\mathrm{Re}(a k_1)|_s^2=1-b^2$, obtaining
\begin{equation}
 |F_0|\leq4e^{-\phi}|b|\,|\dd(A+\phi/4)|_s+e^{-A-\phi/4}|\dd \widetilde y|_s .
 \label{five:masslimit}
\end{equation}
At the maximum of $\widetilde y$ on $Z_\xi$, both $b$ and $\dd\widetilde y$ vanish (Section~\ref{five:susyA}). Smoothness then forces $F_0=0$ there.

The half-difference and half-sum of the spinor one-forms in Section~\ref{five:susyA} are~\cite{AFPT,CMP}
\begin{equation}
 \xi_m=-e^{A+\phi/4}b\,\mathrm{Re}(k_2)_m,\qquad
 \widetilde\xi_m=e^{A+\phi/4}\mathrm{Re}(a k_1)_m .
 \label{five:KillingForms}
\end{equation}
Thus $|\xi|_s^2=e^{2A+\phi/2}b^2$ and $\xi^m\partial_m y=0$. The component of $F_2$ along the circle is $\tfrac13(\dd\widetilde y+F_0\widetilde\xi)\wedge(\dd\varphi+\rho)$~\cite{AFPT}. Contracting with $\xi=3\partial_\varphi$ gives $3(F_2)_{\varphi m}=-\partial_m\widetilde y-F_0\widetilde\xi_m$ since $\partial_\varphi\widetilde y=0$. This fixes the sign in \eqref{five:qone}, which holds at regular fixed points by continuity.

In Ref.~\cite{CMP} with $c=1$ the bispinors carry an extra factor $e^{A+\phi/4}$ and $f_+=-(F_0+F_2+F_4)$. Thus $4[e^{-\phi}\mathrm{Im}\,\psi^1_+]_0=-\widetilde y$ in those conventions. In ours the one-form equation for $F_4$ reads
\begin{equation}
 e^{5A+5\phi/4}*_sF_4=-4\dd\big(e^{5A+\phi/4}[\mathrm{Im}\,\psi^1_+]_0\big)
 +16e^{4A}[\mathrm{Re}\,\psi^1_-]_1=\dd(e^{5A+\phi/4}a_2)+4\omega .
 \label{five:fourFormIdentity}
\end{equation}

\subsubsection*{O6- and O8-planes}\label{app:Oends}

To apply the maximum principle we need the behaviour of $y$ near the orientifold planes. The source for $\mathrm{sign}(F_0)y$ diverges there, but the integrated normal flux vanishes.

We consider disjoint O6- or O8-planes with divergent string coupling. In terms of the O$p$-plane function $H_p$,
\begin{equation}
 e^A\sim H_p^{(p-7)/16},\qquad e^\phi\sim H_p^{(3-p)/4},\qquad
 H_p\longrightarrow0^+,\qquad p=6,8 .
 \label{five:orientifoldAsymptotics}
\end{equation}
Excising shrinking neighbourhoods of the ends leaves a region $X_i$ of the cover. Under the assumptions of Section~\ref{five:O6max} we have
\begin{equation}
 |y|\leq C,\qquad \widetilde y\to0,\qquad e^{4A+\phi}\to\infty,\qquad
 \int_{\partial X_i}e^{5A-3\phi/4}|\partial_{\nu_s}y|\,\dd S_s\to0 ,
 \label{five:O6end}
\end{equation}
where $\nu_s$ and $\dd S_s$ are the outward unit normal and area element in string frame.

We assume that the internal string-frame metric is bounded above and below by positive multiples of $H_p^{-1/2}g_\parallel+H_p^{1/2}g_\perp$, with smooth reference metrics parallel and transverse to the source. A cut of bounded reference area spans $p-4$ parallel and $8-p$ transverse directions. Hence
\begin{equation}
 \dd S_s\leq C H_p^{(6-p)/2}\dd S_{\rm ref},\qquad
 e^{5A-3\phi/4}|\partial_{\nu_s}y|\leq e^{7A-5\phi/4}\sim H_p^{(3p-16)/4},
 \label{five:cutEstimates}
\end{equation}
where the second estimate follows from \eqref{five:Ay}. Using \eqref{five:IIAscalars} we find
\begin{equation}
 \begin{gathered}
  |y|=O(H_p^{(p-6)/4}),\qquad |\widetilde y|=O(H_p^{(p-4)/4}),\\
  \int_{\rm cut}e^{5A-3\phi/4}|\partial_{\nu_s}y|\,\dd S_s
 =O\big((\sup_{\rm cut}H_p)^{(p-4)/4}\big) .
 \end{gathered}
 \label{five:O6powers}
\end{equation}
Since $e^{4A+\phi}\sim H_p^{-1}$, this proves \eqref{five:O6end} for $p=6,8$ without differentiating the asymptotic metric.

Set $Y=\mathrm{sign}(F_0)y$. Since the source diverges while $Y$ stays bounded, $\D Y>0$ near the ends. Excise these neighbourhoods and let $h$ be the maximum of $Y$ on the remaining compact space. If $Y$ exceeds $h$, then $\D Y>0$ there. Integrating by parts against $\max(Y-h,0)$ cancels the D8 terms by \eqref{eq:jump}. For large $i$,
\begin{equation}
 \begin{aligned}
  0<&\int_{X_i\cap\{Y>h\}}(Y-h)\D Y\,e^{3A-5\phi/4}\vol_s\\
  ={}&-\int_{X_i\cap\{Y>h\}}e^{5A-3\phi/4}|\dd Y|_s^2\vol_s
 +\int_{\partial X_i\cap\{Y>h\}}(Y-h)e^{5A-3\phi/4}\partial_{\nu_s}Y\,\dd S_s .
 \end{aligned}
 \label{five:O6trunc}
\end{equation}
If $Y>h$ anywhere, a fixed open set contributes a strictly positive amount to the left-hand side. Yet the bulk term is nonpositive and the surface term vanishes by \eqref{five:O6end}. Thus $Y\leq h$ everywhere, with equality in the interior, possibly on a D8 stack.

At a D8 stack we assume a smooth R-symmetry action, continuous invariant $\widetilde\xi$ and $\widetilde y$ smooth up to the stack on each side. Invariance makes $\widetilde\xi^m$ tangent to $Z_\xi$. Take a curve in $Z_\xi$ whose tangent pairs positively with $\widetilde\xi$. By \eqref{five:qone} the one-sided derivatives of $\widetilde y$ have the same nonzero sign if $F_0$ does. At tangency they agree since $\widetilde y$ restricts to a smooth function on the stack. Hence $\widetilde y$ has no extremum there. We allow a sign reversal upon reflection at an endpoint.

\subsection{The KK gap with localised D6- and D8-branes}\label{app:IIAflux}

The dilaton equation removes cancellations between fluxes in the external Einstein equation, giving \eqref{eq:budget} even for D8-branes with induced D6 charge. The relevant Einstein-frame terms are
\begin{equation}
 R-\tfrac12|\dd\phi|^2-\tfrac12 e^{-\phi}|H_3|^2
 -\tfrac12\sum_{k=0,2,4}e^{(5-k)\phi/2}|F_k|^2 ,
 \qquad |F_k|^2=\tfrac1{k!}F_{M_1\ldots M_k}F^{M_1\ldots M_k}.
 \label{eq:IIAbulk}
\end{equation}
After trace reversal the external Einstein equation contains an internal $k$-form with coefficient $-1/4-(k-5)/16=(1-k)/16$ and a space-filling D$p$-brane without worldvolume flux with coefficient $-1/2+(p+1)/16=(p-7)/16$. We absorb $2\kappa_{10}^2$ into the signed Einstein-frame DBI tension density $\tau_i$.

A magnetic worldvolume flux with dimensionless skew eigenvalues $f_\alpha$ multiplies the symmetric inverse of the DBI matrix in each orthonormal two-plane by $1/(1+f_\alpha^2)$. The trace thus replaces $p$ by $p_i=p-2\sum_\alpha f_\alpha^2/(1+f_\alpha^2)$, with the determinant absorbed into $\tau_i$. At fixed Einstein-frame metric and worldvolume two-form, $f_\alpha\propto e^{-\phi/2}$. The logarithmic dilaton derivative of $e^{(p-3)\phi/4}\prod_\alpha(1+f_\alpha^2)^{1/2}$ is therefore also $(p_i-3)/4$.

Using $R^{(10)}_{\mu\nu}=-(4+\D A)e^{-2A}g^{(10)}_{\mu\nu}$ and $\nabla_{10}^2\phi=e^{-2A}\D\phi$ gives
\begin{equation}
 \begin{aligned}
  \D A&=-4+e^{2A}\left(\frac{e^{-\phi}|H_3|^2}{8}
 +\sum_k\frac{k-1}{16}e^{(5-k)\phi/2}|F_k|^2
 +\sum_i\frac{7-p_i}{16}\tau_i\right),\\
  \D\phi&=e^{2A}\left(-\frac{e^{-\phi}|H_3|^2}{2}
 +\sum_k\frac{5-k}{4}e^{(5-k)\phi/2}|F_k|^2
 +\sum_i\frac{p_i-3}{4}\tau_i\right).
 \end{aligned}
 \label{eq:traces}
\end{equation}
The equation for $A+\phi/4$ removes $H_3$ and gives all RR terms the same sign. To bound $H_3$ we use $5A+\phi/4$, which removes $F_0$. With $|F_k|^2=e^{k\phi/2}|F_k|_s^2$, \eqref{eq:traces} gives
\begin{equation}
 \begin{aligned}
  \D(A+\phi/4)&=-4+\tfrac14 e^{2A+5\phi/2}\sum_k|F_k|_s^2
                  +\tfrac14 e^{2A}\sum_i\tau_i ,\\
  \D(5A+\phi/4)&=-20+\tfrac12 e^{2A+\phi/2}|H_3|_s^2
 +\tfrac14 e^{2A+5\phi/2}\sum_k k|F_k|_s^2
 +\tfrac14 e^{2A}\sum_i(8-p_i)\tau_i .
 \end{aligned}
 \label{eq:warptraces}
\end{equation}
For positive-tension D-branes, $p_i\leq p\leq8$ makes both source terms nonnegative. Integrating as in Section~\ref{five:d6ends} gives \eqref{eq:budget}.

At ends obeying \eqref{eq:cap} the cutoffs of Section~\ref{sec:spin} remove the surface terms if $A+\phi/4$ and $5A+\phi/4$ have finite kinetic energy. For constant $F_0$ we need only the first equation in \eqref{eq:warptraces}. At D8 stacks we need both.

\subsubsection*{D6 poles at constant Romans mass}\label{app:D6}

For constant $F_0$ we compare the KK expansions of $y$ and $F_0e^{4A+\phi}$. Let $r$ and $\dd s_\parallel^2$ be the transverse distance and the metric along the two internal D6 directions in the reference geometry. Near a pole $e^{A+\phi/4}\sim H_6^{-1/4}$, $e^\phi\sim H_6^{-3/4}$ and
\begin{equation}
 \dd s^2_{5,s}\sim H_6^{-1/2}\dd s^2_\parallel+
 H_6^{1/2}(\dd r^2+r^2\dd s^2_{S^2}),\qquad H_6\sim r^{-1}.
 \label{d6:asymptotics}
\end{equation}
Thus $e^{4A+\phi}=O(r)$ and $e^{6A-\phi/2}$ stays bounded. The radial measure scales as $H_6r^2\dd r$ and the kinetic term as $r^2|\partial_r\psi|^2\dd r$. For bounded $\psi$ the cutoff of Section~\ref{sec:spin} contributes $O(\varepsilon)$ to the kinetic energy. The factor $r^2$ also makes the kinetic energies of $A$ and $\phi$ finite for the usual $O(1/r)$ radial derivatives.

Provided $y$ survives the projections, we integrate \eqref{five:Ay} against $1$ and $y$ on $X$ to isolate the massless component and the kinetic energy of $y$,
\begin{equation}
 \begin{aligned}
  12\av{y}&=F_0\av{e^{4A+\phi}},\\
  \av{e^{6A-\phi/2}}&=16\av{y^2}-F_0\av{ye^{4A+\phi}} .
 \end{aligned}
 \label{d6:integratedIdentities}
\end{equation}
At $F_0=0$ the overlap vanishes and $y$ is a bounded KK mode with $m^2L^2=12$.
At an O6 end with the asymptotics of Appendix~\ref{app:Oends} the surface terms also vanish. Thus \eqref{eq:gap} gives $m_1^2L^2\leq12$ whenever the projection and the action allow $y$ and its boundary values.

For constant $F_0\ne0$ we have $\av{y}\ne0$. To isolate the heavy modes, we compare the kinetic energies of the source and $y$. Using $\dd e^{4A+\phi}=4e^{4A+\phi}\dd(A+\phi/4)$, we multiply the first equation in \eqref{eq:warptraces} by $-2F_0^2e^{8A+2\phi}$ and integrate by parts,
\begin{equation}
 F_0^2\av{|\dd e^{4A+\phi}|^2}
 \leq 8F_0^2\av{e^{8A+2\phi}}-\tfrac12 F_0^4\av{e^{10A+9\phi/2}} .
 \label{d6:sourceGradient}
\end{equation}
We have dropped the nonpositive $F_2$, $F_4$ and source terms. To subtract the massless graviton we complete the square with a real coefficient $c$,
\begin{equation}
 \begin{aligned}
  F_0^2\av{|\dd e^{4A+\phi}|^2+(c-8)e^{8A+2\phi}}
 &\leq \tfrac12 c^2\av{e^{6A-\phi/2}}\\
  &\quad-\tfrac12\av{e^{6A-\phi/2}(F_0^2e^{2A+5\phi/2}-c)^2}.
 \end{aligned}
 \label{five:energyE}
\end{equation}
At each D6 pole the surface term is proportional to $r^2 e^{8A+2\phi}\partial_r(A+\phi/4)=O(r^3)$. For $c\ne0$ the last average is strictly positive since $F_0^2e^{2A+5\phi/2}$ vanishes there.

By \eqref{five:Ay} the KK coefficients of the source are $(12-m_j^2L^2)\av{\psi_j^*y}$. Its kinetic energy weights the squared amplitudes of $y$ by $m_j^2L^2(12-m_j^2L^2)^2$, whereas $e^{6A-\phi/2}=|\dd y|^2+4y^2$ weights them by $m_j^2L^2+4$. Dropping the square in \eqref{five:energyE} gives, for $c\ne0$,
\begin{equation}
 \sum_{j\geq0}P(m_j^2L^2)|\av{\psi_j^*y}|^2<0,\qquad
 P(\lambda)=(\lambda+c-8)(12-\lambda)^2-\tfrac12 c^2(\lambda+4).
 \label{d6:spectralInequality}
\end{equation}
We choose $c=36-12\sqrt5$ so that $P(0)=144(c-8)-2c^2=0$. This removes the massless graviton and leaves
\begin{equation}
 P(\lambda)=\lambda\big[\lambda^2-(12\sqrt5-4)\lambda+720\sqrt5-1536\big].
 \label{d6:polynomial}
\end{equation}
A negative sum requires spectral weight between the two roots of the quadratic. The larger root gives \eqref{d6:bound} even for a continuum.

\subsubsection*{D8-branes}\label{app:d8var}

At a D8 stack the jump in $F_0$ gives a delta function in $\dd F_0$. We therefore use the continuous spinor overlap $a_1$ in \eqref{d8:trial}.

Differentiating \eqref{five:IIAscalars} and using \eqref{five:Ay} gives
\begin{equation}
 \begin{aligned}
  \dd a_1&=-2e^{-3A+\phi/4}\dd y-a_1\dd(3A-\phi/4),\\
  |\dd a_1|^2&\leq 4+|\dd(3A-\phi/4)|^2 ,
 \end{aligned}
 \label{d8:overlapDerivative}
\end{equation}
where we used Cauchy--Schwarz and $e^{-6A+\phi/2}|\dd y|^2+a_1^2=1$.

The combination $\dd(3A-\phi/4)$ follows from the external gravitino and dilatino equations \eqref{conv:IIA} reduced on $\AdS_5$,
\begin{equation}
 \begin{aligned}
  0&=(e^{-A-\phi/4}+i\slashed d(A+\phi/4))\chi_1-
       \frac{e^\phi}{4}\sum_k\slashed F_k\chi_2 ,\\
  0&=i(\slashed d\phi-\tfrac12\slashed H_3)\chi_1-
       \frac{e^\phi}{4}\sum_k(5-k)\slashed F_k\chi_2 .
 \end{aligned}
 \label{d8:KSE}
\end{equation}
Here $k=0,2,4$. The coefficient $1/4$ accounts for the equal electric and magnetic contributions and the factor $1/2$ in the $\AdS_5$ Killing spinor equation.

Three times the gravitino equation minus the dilatino equation in \eqref{d8:KSE} eliminates $F_2$. The anti-Hermitian derivative term has no cross term with the AdS contribution,
\begin{equation}
 |(3+i e^{A+\phi/4}\slashed d(3A-\phi/4))\chi_1|^2=(9+|\dd(3A-\phi/4)|^2)|\chi_1|^2.
 \label{d8:spinorNorm}
\end{equation}
By duality, Clifford multiplication by $F_4$ has norm $|F_4|_s$. In a frame with $*_sH_3=h_1 e^1\wedge e^2+h_2 e^3\wedge e^4$, the norm for $H_3$ is bounded by $|h_1|+|h_2|\leq\sqrt2|H_3|_s$. Since the spinors have equal norm,
\begin{equation}
 \sqrt{9+|\dd(3A-\phi/4)|^2}\leq
 \frac{e^{A+\phi/4}|H_3|_s}{\sqrt2}+
 \frac{e^{A+5\phi/4}}2\big(|F_0|+|F_4|_s\big).
 \label{d8:fluxEstimate}
\end{equation}
Both flux bounds in \eqref{eq:budget} contain $F_4$. Adding the first to twice the second bounds the average of
$e^{2A+\phi/2}|H_3|_s^2+e^{2A+5\phi/2}(F_0^2+3|F_4|_s^2)$ by $56$, after dropping the $F_2$ contribution. Cauchy--Schwarz in \eqref{d8:fluxEstimate} then gives
\begin{equation}
 9+\av{|\dd(3A-\phi/4)|^2}\leq
 \left(\tfrac12+\tfrac14+\tfrac1{12}\right)56=\tfrac{140}{3},
 \qquad \av{|\dd(3A-\phi/4)|^2}\leq\tfrac{113}{3}.
 \label{d8:grad}
\end{equation}
With only the second bound in \eqref{eq:budget}, the $H_3$ and $F_4$ terms in \eqref{d8:fluxEstimate} together have norm at most $\sqrt{(1+1/4)20}=5$. This suffices for the estimate used in Appendix~\ref{app:odd}.

Retaining the cross term in $|\dd a_1|^2$ strengthens the bound on the kinetic energy. Integrating \eqref{five:Ay} against $e^{-3A+\phi/4}$ and $a_1e^{-3A+\phi/4}$ gives
\begin{equation}
 \begin{aligned}
  6\av{a_1}+\av{F_0e^{A+5\phi/4}}
 &=\av{e^{-3A+\phi/4}\dd y\cdot\dd(3A-\phi/4)},\\
  2-8\av{a_1^2}&=\av{a_1F_0e^{A+5\phi/4}}
 -2\av{a_1e^{-3A+\phi/4}\dd y\cdot\dd(3A-\phi/4)} .
 \end{aligned}
 \label{d8:direct}
\end{equation}
We used $e^{-6A+\phi/2}|\dd y|^2=1-a_1^2$. The D8 surface terms cancel by \eqref{eq:jump}. At D6 poles \eqref{eq:cap} suffices since both $|a_1|$ and $e^{-3A+\phi/4}|\dd y|$ are bounded by one.

Squaring $\dd a_1$ and using \eqref{d8:direct} gives the first line below. For the second, we square $\dd a_1+a_1\dd(3A-\phi/4)$ and integrate the term in $\dd(a_1^2)$ by parts,
\begin{equation}
 \begin{aligned}
  \av{|\dd a_1|^2}
 &=12\av{a_1^2}+2\av{a_1F_0e^{A+5\phi/4}}
   +\av{a_1^2|\dd(3A-\phi/4)|^2}\\
  &=4(1-\av{a_1^2})+\av{a_1^2\D(3A-\phi/4)}
   -\av{a_1^2|\dd(3A-\phi/4)|^2}.
 \end{aligned}
 \label{d8:integratedGradient}
\end{equation}
The divergence includes the D8 jumps since $a_1^2$ is continuous across each stack. The D6 cutoff error vanishes by \eqref{d8:grad}. Adding the two expressions removes $|\dd(3A-\phi/4)|^2$, leaving the combination
\begin{equation}
 \D(3A-\phi/4)
 =-12+\big[\D(5A+\phi/4)+20\big]-2\big[\D(A+\phi/4)+4\big].
 \label{d8:traceCombination}
\end{equation}
By \eqref{eq:warptraces} the first bracket is nonnegative and integrates to $20$. The second is at least $F_0^2e^{2A+5\phi/2}/4$. Using $0\leq a_1^2\leq1$ gives
\begin{equation}
 2\av{|\dd a_1|^2}\leq26-4\av{a_1^2}-\tfrac12\av{(a_1F_0e^{A+5\phi/4}-2)^2},
 \label{d8:gradientEstimate}
\end{equation}
independently of the jumps in $F_0$. In particular,
\begin{equation}
 \av{|\dd a_1|^2}\leq13-2\av{a_1^2}\leq13 .
 \label{d8:cost}
\end{equation}

The same fluxes control both terms in \eqref{d8:trial}. Let $\sigma^2=\av{a_1^2}-\av{a_1}^2$ measure the massive part of $a_1$. In \eqref{d8:direct} write $U=F_0e^{A+5\phi/4}$ and $W=e^{-3A+\phi/4}\dd y\cdot\dd(3A-\phi/4)$. Adding $2\av{a_1}$ times the first line of \eqref{d8:direct} to the second isolates $a_1-\av{a_1}$ in the gradient term,
\begin{equation}
 2+4\av{a_1^2}-12\sigma^2
 =\av{(a_1-2\av{a_1})U}-2\av{(a_1-\av{a_1})W}.
 \label{d8:key}
\end{equation}
A constant $a_1$ would make the right-hand side at most $4|a_1|$ by \eqref{eq:budget}, yet $2+4a_1^2-4|a_1|\geq1$. To bound the massive part of $a_1$ we use $W^2\leq(1-a_1^2)|\dd(3A-\phi/4)|^2$. The first line of \eqref{d8:integratedGradient} and \eqref{d8:grad} give
\begin{equation}
 \av{W^2}\leq\tfrac{113}{3}-\av{|\dd a_1|^2}+12\av{a_1^2}+2\av{a_1U}.
 \label{d8:crossTerm}
\end{equation}
Substituting $(a_1U-2)^2=(a_1U+2)^2-8a_1U$ in \eqref{d8:gradientEstimate} and dropping the square gives $\av{|\dd a_1|^2}\leq13-2\av{a_1^2}+2\av{a_1U}$. Adding half of \eqref{d8:crossTerm} yields
\begin{equation}
 \tfrac32\av{|\dd a_1|^2}+\tfrac12\av{W^2}
 \leq\tfrac{191}{6}+4\av{a_1^2}+3\av{a_1U}.
 \label{d8:joint}
\end{equation}
Adding $27$ times \eqref{d8:key} to \eqref{d8:joint} and completing the square in $W$ gives
\begin{equation}
 \begin{aligned}
 &\tfrac32\av{|\dd a_1|^2}+\tfrac12\av{\big[W+54(a_1-\av{a_1})\big]^2}\\
 &\qquad\leq-\tfrac{133}{6}-104\av{a_1^2}+1782\sigma^2
       +\av{(30a_1-54\av{a_1})U}.
 \end{aligned}
 \label{d8:square}
\end{equation}
The factor $27$ leaves a negative constant even after bounding the flux term. Since $\av{U^2}\leq16$ and $\av{(30a_1-54\av{a_1})^2}=576\av{a_1^2}+324\sigma^2$, Cauchy--Schwarz bounds this term by $96\sqrt{\av{a_1^2}+9\sigma^2/16}$. Using $96\sqrt t-104t\leq288/13$ with $t=\av{a_1^2}+9\sigma^2/16$ gives
\begin{equation}
 \av{|\dd a_1|^2}\leq1227\big(\av{a_1^2}-\av{a_1}^2\big)-\tfrac1{117}.
 \label{d8:varianceBound}
\end{equation}
Since the kinetic energy is nonnegative, $\sigma^2>0$. The Rayleigh quotient \eqref{d8:trial} then gives $m_1^2L^2<1227$ independently of the jumps in $F_0$.

\subsection{KK gravitons on fibrations over Riemann surfaces}\label{app:BPTmodes}

The bulk graviton equation is the same for the three classes of O8--D8 solutions in Ref.~\cite{BPT}. The normal flux at the ends of the $z$ interval determines which modes survive. We take $\varphi\sim\varphi+2\pi$ with circle connection $\rho$ and denote the Gaussian curvature of $\Sigma_g$ by $\kappa$. For $\ell=\pm1$ and $z_1\geq0$ the metric and dilaton are
\begin{equation}
 \begin{aligned}
  p(z)&=\kappa(z^3-z_0^3)-3\ell z_1^2(z-z_0),\qquad
 p'=3(\kappa z^2-\ell z_1^2),\\
  \dd\bar s^2&=\frac{-p'}{9z^2}\left\{\dd s^2_{\Sigma_g}+\frac{3z}{p}\dd z^2
  +\frac{9z^3}{3p-zp'}\left[
   \frac{k\,\dd k^2}{1-k^3}+
   \frac{4p(1-k^3)(\dd\varphi+\rho)^2}{3[3p-zp'(1-k^3)]}
  \right]\right\},\\
  e^{4A+\phi}&=\frac{z[3p-zp'(1-k^3)]}{-kp'},\qquad
 e^{4\phi}=\frac{[3p-zp'(1-k^3)]^3}
 {F_0^4 z^3 k^5(-p')(3p-zp')^2} .
 \end{aligned}
 \label{bpt:metric}
\end{equation}
Using $\dd\varphi+\rho$ in the coframe cancels the factors of $3p-zp'$ and $3p-zp'(1-k^3)$ between the warp factor and the volume form,
\begin{equation}
 e^{8A}\vol_{\bar g}=\frac{2F_0^2}{27}(-z^2p')\,\dd z\, k\dd k\,\dd\varphi\,\vol_{\Sigma_g},
 \qquad 0\leq k\leq1 .
 \label{bpt:measure}
\end{equation}
On the physical intervals $p\geq0$ and $p'\leq0$. Modes depending only on $z,k$ do not probe the moduli of $\Sigma_g$. Their equation separates,
\begin{equation}
 -\D=-\frac{1}{-z^2p'}\,\partial_z(3z^3p\,\partial_z)
 +\left(1+\frac{3p}{-zp'}\right)\Op_k,\qquad
 \Op_k=-\frac1k\partial_k\big[(1-k^3)\partial_k\big] .
 \label{bpt:op}
\end{equation}
The Jacobi polynomials $Y_n=P_n^{(-1/3,0)}(1-2k^3)$ satisfy $\Op_kY_n=3n(3n+2)Y_n$. They are orthogonal with measure $k\dd k$ and have vanishing flux $(1-k^3)\partial_kY_n$ at both ends. The even extension sends $k^3$ to $|k|^3$. Acting on $z^{3n}$, the radial operator gives $[9n-9n(3n+2)p/(-zp')]z^{3n}$. This cancels the term proportional to $p/(-zp')$ in the angular contribution, leaving
\begin{equation}
 -\D(z^{3n}Y_n)=3n(3n+5)\,z^{3n}Y_n .
 \label{bpt:tower}
\end{equation}
The kinetic coefficients $3kz^3p$ and $(-z^2p'+3zp)(1-k^3)$ stay bounded at the corners. Orthogonality in $k$ diagonalises the action. Integrating by parts gives the boundary correction to the bulk value of $m^2L^2$ in the Rayleigh quotient,
\begin{equation}
 \frac{[9n z^{6n+2}p]_{z_{\rm min}}^{z_{\rm max}}}
 {\int_{z_{\rm min}}^{z_{\rm max}}(-p') z^{6n+2}\dd z} .
 \label{bpt:boundaryTerm}
\end{equation}
In class 1, $\ell=1$ and $z_0>0$, with $z_0\leq z_1$ for $\kappa=1$ and $z_1>0$ for $\kappa=0$. The flux vanishes at $0$ and $z_0$, even at the double root $\kappa=1$, $z_0=z_1$. In this limit the source at $(z_0,1)$ is unidentified~\cite{BPT}. We assume the boundary condition of Section~\ref{sec:BPT} there as well.

In class 3, $\kappa=\ell=-1$ and $0\leq z_1<z_0$. Only the lower end contributes, so the correction is nonpositive. For $z_1=0$ it vanishes and the $\psi_n$ are exact modes. In general we can choose a combination of $\psi_0,\ldots,\psi_n$ orthogonal to the first $n$ KK modes, including the massless graviton. Orthogonality in the action bounds its Rayleigh quotient by $3n(3n+5)$.

In class 2, $\kappa=\ell=1$ and $z_0<-2z_1<0$, so $p(z_1)=-(z_0-z_1)^2(z_0+2z_1)>0$ and the upper flux is nonzero for $n>0$.

We can still bound the gap when $\psi_n$ fails the flux condition. For a surface harmonic the measure cancels the pole in $9z^2/(-p')$. In classes 1 and 2 the integral over $[0,z_{\rm max}]$ in \eqref{eq:gap} gives
\begin{equation}
 m_1^2L^2\leq\lambda_1(\Sigma_g)\frac{9\int_0^{z_{\rm max}}z^4\dd z}
 {3\int_0^{z_{\rm max}} z^2(z_1^2-\kappa z^2)\dd z}
 =\frac{9z_{\rm max}^2\lambda_1(\Sigma_g)}{5z_1^2-3\kappa z_{\rm max}^2}.
 \label{bpt:surfaceBound}
\end{equation}
On the sphere $\lambda_1=2$ and $z_{\rm max}\leq z_1$, so the quotient is at most $9$ and equals $9$ in class 2. For $\kappa=-1$ the bound is $3\lambda_1(\Sigma_g)<11.517$ by \eqref{five:surfacebetter} rescaled to curvature $-1$. For $\kappa=0$ in class 1, $z_1>0$ and the tower \eqref{bpt:tower} survives for any surface moduli.

\subsubsection*{Fibrations over a hyperbolic surface}\label{app:surface}\label{app:IIAhigher}

Since $\AdS_5$ and $\Sigma_g$ share a warp factor, surface harmonics retain their masses. For the fibrations of Section~\ref{five:AFPTbase} take $y$ of \eqref{five:IIAscalars} as interval coordinate, $\theta,\varphi$ as sphere angles and $\rho$ as connection over $\Sigma_g$. Supersymmetry gives~\cite{AFPT}
\begin{equation}
 \begin{aligned}
  q_5&=\tfrac13 e^{-4A-\phi}\sqrt{\beta},\qquad
 \partial_y(q_5^2)=\tfrac29 F_0,\qquad
 \partial_y\beta=-12y e^{4A+\phi},\\
  \dd\bar s^2&=\dd s^2_{\Sigma_g}+\frac{e^{4A+\phi}}{\beta}\dd y^2+
 \frac{1-a_1^2}{9}\big[\dd\theta^2+\sin^2\theta(\dd\varphi+\rho)^2\big].
 \end{aligned}
 \label{afpt:data}
\end{equation}
Here $q_5=e^{A-3\phi/4}\sqrt{1-a_1^2}/3$ is the string-frame radius of the sphere times $e^{-\phi}$. Since $1-a_1^2=\beta e^{-10A-\phi/2}$, the radial measure is
\begin{equation}
 e^{8A}\frac{e^{2A+\phi/2}}{\sqrt\beta}\frac{1-a_1^2}{9}\dd y
     =\frac{\sqrt\beta}{9}\dd y .
 \label{afpt:radialMeasure}
\end{equation}
The other factors are the volume forms of $\Sigma_g$ and the unit sphere. A mode $f\circ\pi$ carries no azimuthal momentum, so the connection drops out of $\partial_i-\rho_i\partial_\varphi$. Since the radial measure is independent of position on $\Sigma_g$,
\begin{equation}
 |\dd(f\circ\pi)|_{\bar g}^2=|\dd f|_{\Sigma_g}^2\circ\pi,\qquad
 \D(f\circ\pi)=(\Delta_{\Sigma_g} f)\circ\pi .
 \label{afpt:pullback}
\end{equation}
Since $\partial_y(f\circ\pi)=0$, the normal flux vanishes even at D8 stacks. For an upper bound it suffices that a first harmonic is allowed in \eqref{eq:gap}. The radial integrals cancel, giving
\begin{equation}
 m_1^2L^2\leq \lambda_1(\Sigma_g)
 \leq \frac{8\pi\lfloor(g+3)/2\rfloor}{\mathrm{Area}(\Sigma_g)}
 =\frac{6\lfloor(g+3)/2\rfloor}{g-1}\leq12 .
 \label{five:surface}
\end{equation}
The second inequality follows from the Yang--Yau argument~\cite{YangYau} with the improvement of El Soufi and Ilias~\cite{ElSoufiIlias}. Take a conformal map to $S^2$ of degree at most $\lfloor(g+3)/2\rfloor$~\cite{Gonality}. Centre its three coordinate functions to have zero mean. By Gauss--Bonnet their squared norms sum to the area $4\pi(g-1)/3$, while their kinetic energies sum to $8\pi$ times the degree. This bounds the eigenvalue by $9$ for $g\geq3$. At genus two, $\lambda_1<3.8388976481$ at curvature $-1$~\cite{KMP}. Rescaling to curvature $-3$ triples the eigenvalues. Thus for all $g\geq2$,
\begin{equation}
 m_1^2L^2\leq\lambda_1(\Sigma_g)<11.5166929443 .
 \label{five:surfacebetter}
\end{equation}
For a finite quotient by orientation-preserving isometries of the base, the orbifold harmonics still lift. The bound of Ref.~\cite{KMP} gives $m_1^2L^2<3\cdot44.8883537$. Dirichlet conditions or localised kinetic terms can change these bounds.

\subsubsection*{Excitations along the fibre}

The twist preserves the angular momentum $j$. For $j\geq1$ the angular term $9j(j+1)/(1-a_1^2)\geq18$ already exceeds the first surface eigenvalue, and the kinetic term on $\Sigma_g$ is nonnegative. For $j=0$ the squared masses add since $-\D=-\Delta_{\Sigma_g}-\D_{\rm rad}$. It remains to bound the radial gap.

As in the $\AdS_7$ solutions of Ref.~\cite{CremonesiTomasiello}, choose $s\in[s_-,s_+]$ with $\dd y=3q_5\dd s$. Then $q_5$ is linear between D8 stacks and the warp factor and dilaton drop out of the radial kinetic term,
\begin{equation}
 \int\!\beta^{3/2}e^{-4A-\phi}|\partial_y f|^2\dd y
 =\int\!\beta|\partial_s f|^2\dd s .
 \label{afpt:radialEnergy}
\end{equation}
The radial measure becomes $3q_5\sqrt\beta\,\dd s$. For a spherical singlet with radial function $R$, the radial contribution to $m^2L^2$ is
\begin{equation}
 \frac{\int\beta |R'|^2\dd s}{\int 3q_5\sqrt\beta\,|R|^2\dd s} ,
 \label{afpt:radialQuotient}
\end{equation}
where primes denote $s$ derivatives. Using $3q_5 e^{4A+\phi}=\sqrt\beta$ in \eqref{afpt:data} gives
\begin{equation}
 \begin{aligned}
  (\sqrt\beta)'&=-6y,\qquad
 (\sqrt\beta)''=-18q_5,\qquad q_5'=\tfrac13 F_0,\\
  -\D_{\rm rad} f&=-\frac{1}{3q_5\sqrt\beta}(\beta f')' .
 \end{aligned}
 \label{afpt:radial}
\end{equation}
At a D8 stack $q_5$, $\sqrt\beta$, $y$ and $(\sqrt\beta)'$ are continuous, but the slope of $q_5$ can jump. Positive tension implies $[\beta(A'+\phi'/4)]\geq0$ by \eqref{eq:warptraces} with the orientation of \eqref{eq:jump}. Since $3q_5=e^{-4A-\phi}\sqrt\beta$, we have $[q_5']=-q_5[4A'+\phi']\leq0$ even for induced D6 charge. Thus $q_5$ is concave across the stacks.

To obtain the full spectrum for a single D6 stack we keep $j$ arbitrary at regular and D6 poles. At O6 ends we take $j=0$.
For a spherical harmonic of degree $j$ and azimuthal momentum $m_\varphi$, let $\lambda_{\Sigma,m_\varphi}$ denote an eigenvalue of the positive surface Laplacian with derivative $\nabla_i-i m_\varphi\rho_i$. By \eqref{afpt:data} and \eqref{afpt:radial},
\begin{equation}
 \frac9{1-a_1^2}=9+\frac{12y^2}{q_5\sqrt\beta},\qquad
 -\frac{\D_{\rm rad}\beta^{j/2}}{\beta^{j/2}}
    =6j-\frac{12j(j+1)y^2}{q_5\sqrt\beta}.
 \label{afpt:angularPotential}
\end{equation}
Multiplication by $\beta^{j/2}$ cancels the $y$-dependent angular potential against the radial kinetic term. Writing the radial mode as $\beta^{j/2}R(s)$ gives
\begin{equation}
 -\frac{(\beta^{j+1}R')'}{3q_5\beta^{j+1/2}}=
 \big[m^2 L^2-\lambda_{\Sigma,m_\varphi}-3j(3j+5)\big]R .
 \label{afpt:full}
\end{equation}
At regular or D6 poles the kinetic energy $\int\beta^{j+1}|R'|^2\dd s$ is minimised by constant $R$. The cutoff costs vanish since $\beta^{j+1}=O(d^{2j+2})$ with $d=|s-s_\pm|$. At D8 stacks $(\sqrt\beta)'=-6y$ keeps the flux continuous. At an O6 end $\sqrt\beta$ can be nonzero, but for $j=0$ a constant obeys the even boundary condition.

The first radial excitation is orthogonal to the constant. For real $R$ of zero mean with respect to $3q_5\beta^{j+1/2}\dd s$ let
\begin{equation}
 I(s)=\int_{s_-}^s3q_5\beta^{j+1/2}R\,\dd s,\qquad I(s_-)=I(s_+)=0 .
 \label{afpt:primitive}
\end{equation}
Integrating by parts and applying Cauchy--Schwarz gives
\begin{equation}
 \int 3q_5\beta^{j+1/2}R^2\dd s=-\int I R'\dd s
 \leq\left(\int\frac{I^2}{\beta^{j+1}}\dd s\right)^{1/2}
      \left(\int\beta^{j+1}|R'|^2\dd s\right)^{1/2}.
 \label{afpt:radialCauchy}
\end{equation}
To bound the first factor we complete the square with $H=\beta^{j+1}q_5^{(2j+2)/(2j+3)}$. The exponent of $q_5$ cancels the mixed term $(\sqrt\beta)'q_5'$. Using \eqref{afpt:radial} gives
\begin{equation}
 -\frac{\beta^{j+1}}H\left(\frac{H'}{3q_5\beta^{j+1/2}}\right)'
 =12(j+1)+\frac{2j+2}{2j+3}\frac{\sqrt\beta}{3q_5^2}
 \left(\frac{2j+4}{2j+3}\frac{(q_5')^2}{q_5}-q_5''\right) .
 \label{afpt:radialidentity}
\end{equation}
Since $q_5$ is concave, the last term is nonnegative even at the D8 delta functions. Expanding the square and integrating by parts gives
\begin{equation}
 \int\frac{|I'|^2}{3q_5\beta^{j+1/2}}\dd s
 \geq\int\frac{H^2}{3q_5\beta^{j+1/2}}\left|\left(\frac I H\right)'\right|^2\dd s
 +12(j+1)\int\frac{I^2}{\beta^{j+1}}\dd s .
 \label{afpt:weightedInequality}
\end{equation}
At a regular pole both $q_5$ and $\sqrt\beta$ vanish linearly in $d$. Only $\sqrt\beta$ vanishes at a D6 pole and only $q_5$ at an O6 end ($j=0$). For bounded $R$, $I=O(d\,q_5\beta^{j+1/2})$ and $H'/H=O(1/d)$, so the surface term $I^2H'/(3q_5\beta^{j+1/2}H)$ vanishes. The left-hand side is the squared norm of $R$. Thus
\begin{equation}
 \int\beta^{j+1}|R'|^2\dd s\geq12(j+1)\int3q_5\beta^{j+1/2}|R|^2\dd s .
 \label{afpt:excitation}
\end{equation}
For $R$ of finite norm and kinetic energy we truncate at $\pm M$, subtract the mean and take $M\to\infty$.
For $j=0$ the radial gap is at least $12$ in $m^2L^2$. Below $12$ the spin-two spectrum consists precisely of the allowed surface harmonics \eqref{afpt:pullback} with unchanged multiplicities. Thus \eqref{afpt:gap} follows from \eqref{five:surfacebetter} whenever a first harmonic survives. At fixed $j$ the first radial spacing in $m^2L^2$ is at least $12(j+1)$, attained by $R=y$ for $F_0=0$ and constant $q_5$.

For a single D6 stack and a smooth pole~\cite{AFPT}, $\beta=8(y-y_0)(y+2y_0)^2/F_0$ with $F_0>0$ and simple root $y_0<0$. The double root of $\beta$ is the D6 pole. Setting $t=(2+y/y_0)/3$ puts this pole at $t=0$ and the smooth pole at $t=1$. Since $\sqrt\beta\propto t\sqrt{1-t}$ and $\bar g^{tt}=\beta e^{-4A-\phi}/(9y_0^2)=4t(1-t)$, a mode constant on the surface and the sphere obeys
\begin{equation}
 \begin{aligned}
  -\D_{\rm rad}f&=-4\left[t(1-t)\partial_t^2 f+
                   \left(2-\tfrac72 t\right)\partial_t f\right],\\
  f_n&=P_n^{(1,1/2)}(1-2t),\qquad m^2L^2=2n(2n+5),\qquad n=0,1,\ldots .
 \end{aligned}
 \label{afpt:singletSpectrum}
\end{equation}
The polynomials are complete with weight $t\sqrt{1-t}$. Ref.~\cite{PT} found the same Jacobi equation for the singlets of the corresponding $\AdS_7$ solution, with a different mass normalisation. Here the first radial excitation has $m^2L^2=14$, above the first surface eigenvalue for any complex structure of $\Sigma_g$.

For general $j$ the prefactor is $\beta^{j/2}\propto t^j(1-t)^{j/2}$. The Jacobi equation \eqref{afpt:full} has weight $t^{2j+1}(1-t)^{j+1/2}$ and eigenvalues $4n(n+3j+5/2)$. The radial modes and KK masses are
\begin{equation}
 \begin{aligned}
  f_{nj}(t)&=t^j(1-t)^{j/2}P_n^{(2j+1,j+1/2)}(1-2t),\\
  m^2 L^2&=\lambda_{\Sigma,m_\varphi}+(2n+3j)(2n+3j+5),
 \qquad n,j\geq0,\quad |m_\varphi|\leq j .
 \end{aligned}
 \label{afpt:whole}
\end{equation}
At fixed $j$ the radial spacings in $m^2L^2$ are independent of the flux integers. The complex structure enters through $\lambda_{\Sigma,m_\varphi}$.

\section{The first massive graviton on the disc}\label{app:disc}

The two shrinking circles quantise the momenta. For $\ell=1$ we determine the gap by comparing the charged modes with the radial and angular excitations. Let $z$ and $\phi$ be the azimuthal angles on the disc and the $S^4$, respectively. For the fluxes of Section~\ref{sec:disc} and $\kappa=1$ the solution of Ref.~\cite{BBMN} reads
\begin{equation}
 \begin{aligned}
  m_{\rm B}^2\dd s_{11}^2&=\frac{2B(wH)^{1/3}}{\sqrt{1-w^2}}
 (\dd s^2_{\AdS_5,1}+\dd\bar s^2),\\
  \dd\bar s^2&=\frac{\dd w^2}{2wh(1-w^2)^{3/2}}+
 \frac{h}{B}\left(\frac1\ell+\frac K N\right)^2\dd z^2
 +\frac{\sqrt{1-w^2}}{2B}\bigg[\frac{\dd\mu^2}{w(1-\mu^2)}\\
  &\quad+\frac{1-\mu^2}{w H}
 \left(\dd\phi+\left(\frac1\ell+\frac K N\right)(2w^2-1)\dd z\right)^2
 +\frac{w\mu^2}{H}\dd s^2_{S^2}\bigg],
 \end{aligned}
 \label{disc:g}
\end{equation}
\begin{equation}
 H=\mu^2+w^2(1-\mu^2),\quad h=B-2w\sqrt{1-w^2},\quad
 B=\sqrt{1-\left(\frac{N}{N+K\ell}\right)^2}.
 \label{disc:flux}
\end{equation}
Here $m_{\rm B}$ sets the overall scale, $0\leq\mu\leq1$ and $0\leq w\leq w_1$. The first zero of $h$ occurs at $w_1^2=K\ell/[2(N+K\ell)]$. At $w=w_1$ the one-form in \eqref{disc:g} becomes $\dd\phi-\dd z/\ell$, so the circle generated by $\partial_\phi+\ell\partial_z$ shrinks at the disc centre. The $\phi$-circle shrinks at $\mu=1$.

Both $\phi$ and $z$ have period $2\pi$~\cite{BBMN}. Thus $e^{i(s\phi+nz)}$ carries integer momenta $s$ and $s+\ell n$ around the shrinking circles. In the Toda angles $\beta=z-\frac{N\ell}{N+K\ell}\phi$ and $\chi_{\rm T}=\phi-\beta$ the same shifts generate the lattice
\begin{equation}
 2\pi\left(1+\frac{N\ell}{N+K\ell},-\frac{N\ell}{N+K\ell}\right),
 \qquad 2\pi(-1,1).
 \label{disc:angularLattice}
\end{equation}
This differs from the statement below Eq.~(B.2) of Ref.~\cite{BBMN} that all four angles have period $2\pi$. Unit determinant preserves the area of a period cell. Independent $2\pi$ shifts of $\chi_{\rm T}$ and $\beta$ require integer matrix entries as well. At fixed $\beta$ we have $\partial_{\chi_{\rm T}}=\partial_\phi+\frac{N\ell}{N+K\ell}\partial_z$. Thus integer $s,n$ can give fractional momentum $q$ along $\chi_{\rm T}$.

\subsection{Charged KK gravitons}\label{app:disccharged}

The change of radial coordinate $t=\frac{w}{w_1}\sqrt{(1-w_1^2)/(1-w^2)}$ separates the angular part of the measure. We have $0\leq t\leq1$ and
\begin{equation}
 \begin{aligned}
  \bar g^{tt}&=2t\,p(t),\qquad p(t)=2(1-t)[1-w_1^2(1+t)],\\
  e^{9A}\vol_{\bar g}
 &=\frac{4K^2\ell}{m_{\rm B}^9 N(N+K\ell)}
 t\,\dd t\,\dd z\,\underbrace{\mu^2\dd\mu\,\dd\phi\,\vol_{S^2}}_{\vol_{S^4}} .
 \end{aligned}
 \label{disc:measure}
\end{equation}
Cutting off the mode on $\varepsilon<t<2\varepsilon$ costs $O(\varepsilon)$ in kinetic energy uniformly in $\mu$, even at $\mu=0$. Since $e^A$ is bounded, \eqref{eq:cap} ensures that the universal mode survives the M5 source. More generally, $(t\mu)^jY_j(S^2)$ with $-\Delta_{S^2}Y_j=j(j+1)Y_j$ solves \eqref{eq:wave} with $m^2L^2=4j(j+2)$, including the triplet at 12~\cite{GM1}.

At fixed momenta $(s,n)$ along $(\phi,z)$ we expand in round $S^4$ harmonics of degree $k=|s|+j,|s|+j+2,\ldots$ with $S^2$ angular momentum $j$. On the smooth cover, regularity requires zeros of order at least $|s|$ and $|s+\ell n|$ in the distances to the respective shrinking circles for nonzero momenta. The phase is $s\phi+nz=q\chi_{\rm T}+(n+q)\beta$. For the radial profile $R(t)$, inverting \eqref{disc:g} and using $B/h=1+2t/p$ gives
\begin{equation}
 (\Op_0+V)R=m^2L^2 R,\qquad \Op_0 R=-\frac2t(t^2pR')',
 \label{disc:rad}
\end{equation}
\begin{equation}
 V=4w_1^2t[k(k+3)-s^2]+\frac{4(1-w_1^2)}{t}j(j+1)
 +q^2+\frac{2t}{p}(2s w_1^2 t-q)^2,
 \label{disc:angle}
\end{equation}
\begin{equation}
 q=s+\frac{nN\ell}{N+K\ell}=2sw_1^2+(s+\ell n)(1-2w_1^2).
 \label{disc:complete}
\end{equation}
The fibration mixes the two momenta through $4w_1^2tw^2s^2+(B/h)(q-2w^2s)^2$, which gives the last two terms of $V$.

For $s,s+\ell n\geq0$ the lowest $S^4$ harmonic has $k=s$ and $j=0$. To cancel the pole at $t=1$ in \eqref{disc:angle} we take $pR'/R=2s w_1^2t-q$. Then \eqref{disc:rad} gives $\Op_0R/R=4q-12sw_1^2t-2t(2sw_1^2t-q)^2/p$. The $t$ dependence cancels against $V$ and \eqref{disc:complete} gives
\begin{equation}
 m^2L^2=q(q+4),\qquad \Delta=4+q,\qquad
 q=\frac{(s+\ell n)N+sK\ell}{N+K\ell} ,
 \label{disc:charged}
\end{equation}
The local mass formula agrees with Ref.~\cite{GM1}. The periods \eqref{disc:angularLattice} fix the lightest charge. For $\ell=1$ and $K=9N$, the orbit of $\partial_{\chi_{\rm T}}$ closes after $20\pi$. Independent $2\pi$ periods for the Toda angles would project out the lightest mode, with phase $e^{iz}$, $q=1/10$, $m^2L^2=0.41$ and $\Delta=4.1$.

\begin{figure}[tbp]
 \centering
 \begin{tikzpicture}[x=1.55cm,y=1.18cm,font=\scriptsize,line cap=round]
  \colorlet{first}{blue!62!black}
  \colorlet{second}{red!75!black}
  \colorlet{third}{teal!85!black}
  \draw[black!60] (0,2.6)--(0,0)--(3.85,0);
  \node[above] at (1.9,2.63) {$R_n(t)$};
  \node[left] at (0,0) {$0$};
  \foreach \x in {0,.5,1}
   \draw ({3.8*\x},0)--++(0,-.06) node[below] {$\x$};
  \foreach \y in {.5,1}
   \draw (0,{2.5*\y})--++(-.06,0) node[left] {$\y$};
  \foreach \n/\k/\col in {1/29/first,1/9/second,3/9/third}
   \draw[\col,thick] plot[domain=0:1,samples=46]
    ({3.8*(1-\x*\x)},{2.5*(\x*sqrt((2+\k)/(2+\k*\x*\x)))^\n});
  \foreach \n/\k/\col/\y in {1/29/first/1.2,1/9/second/.83,3/9/third/.46}{
   \draw[\col,thick] (.25,\y)--(.64,\y);
   \node[right] at (.66,\y) {$(\n,\k)$};}
  \node at (1.9,-.64) {$t$};
 \end{tikzpicture}
 \caption{Radial functions $R_n(t)$ in \eqref{disc:mode} for $\ell=1$. Each curve is labelled by $(|n|,K/N)$. The M5-branes lie at $t=0$ and the centre of the disc is at $t=1$.}
 \label{fig:discprofiles}
\end{figure}
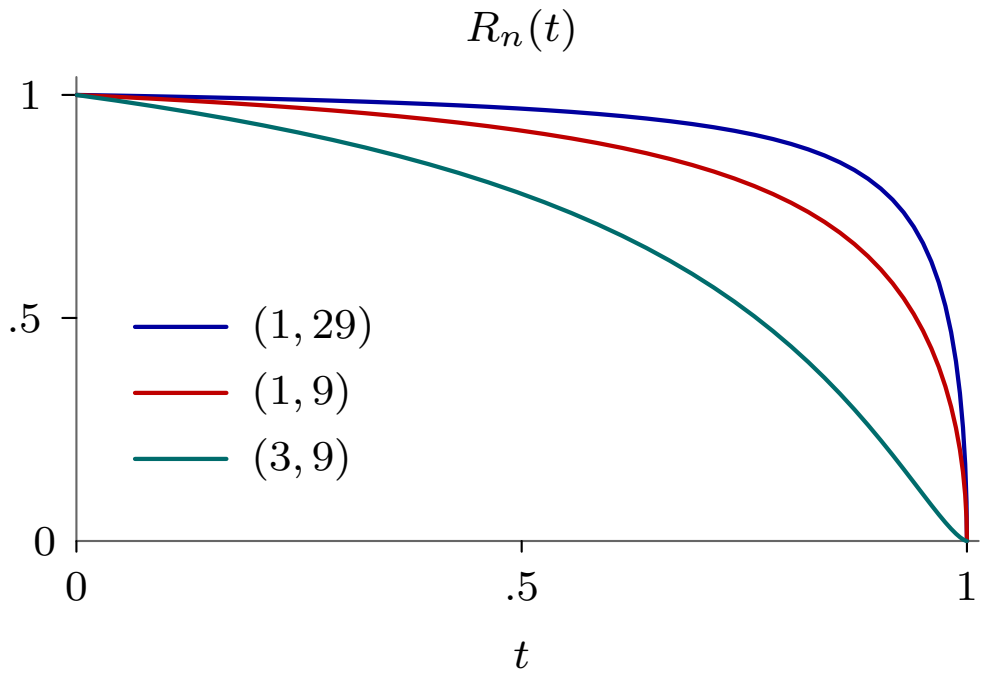

Integrating the first-order equation for $R$ and restoring the angular dependence gives
\begin{equation}
 \psi_{s,n}=(1-\mu^2)^{s/2}(1-t)^{(s+\ell n)/2}
 \left(1-\frac{K\ell}{2N+K\ell}\,t\right)^{(s-\ell n)/2}e^{i(s\phi+nz)},
 \label{disc:profile}
\end{equation}
\begin{equation}
 \psi_{0,n}=R_n(t)e^{inz},\qquad
 R_n(t)=\left(\frac{1-t}{1-\frac{K\ell}{2N+K\ell}\,t}\right)^{|n|\ell/2}.
 \label{disc:mode}
\end{equation}
We include the complex conjugates. Near $t=1$ use $\rho^2=1-t$, $\theta=z/\ell$ and $\widetilde\phi=\phi-z/\ell$ on the cover. The factor $(\rho e^{i\theta})^{s+\ell n}(\sqrt{1-\mu^2}\,e^{i\widetilde\phi})^s$ is smooth even at $\mu=1$ and invariant under $(\theta,\widetilde\phi)\mapsto(\theta+2\pi/\ell,\widetilde\phi-2\pi/\ell)$. The mode stays bounded at $t=0$. Figure~\ref{fig:discprofiles} shows $R_n(t)$ for $s=0$ at two flux ratios.

For $f$ smooth and positive in the interior, integration by parts gives
\begin{equation}
 \int_0^1 t\left[R^*(\Op_0+V)R-\frac{(\Op_0+V)f}{f}|R|^2\right]\dd t
 =2\int_0^1 t^2p f^2|(R/f)'|^2\dd t .
 \label{disc:ground}
\end{equation}
The right-hand side is nonnegative, so a lower bound on $(\Op_0+V)f/f$ also bounds $m^2L^2$ from below. Only $R$ has to obey the boundary conditions. To see this, start with compactly supported $R$ and use \eqref{disc:measure} at $t=0$ and the logarithmic cutoff of Section~\ref{sec:spin} at $t=1$. For $f$ in \eqref{disc:profile} equality requires $R\propto f$. Increasing $k$ or $j$ at fixed $s,n$ raises $V$.

\subsection{The KK gap and the orbifold order}\label{app:discfirst}

For $\ell=1$ we can excite either shrinking circle independently. In terms of the nonnegative momenta $s+n$ and $s$, \eqref{disc:charged} gives
\begin{equation}
 \Delta=4+(s+n)\frac{N}{N+K}+s\frac{K}{N+K},
 \qquad s+n,s=0,1,\ldots .
 \label{disc:weights}
\end{equation}
The constant has $s=n=0$. The choices $(s,n)=(0,p)$ and $(p,-p)$ give the towers \eqref{disc:towers}. Interchanging $s+n$ and $s$ exchanges $N$ and $K$ in the spectrum without requiring an isometry. Up to conjugation, the candidates for the gap are $(0,1)$ for $K>N$ and $(1,-1)$ for $K<N$.

We first exclude lighter radial excitations. Dropping the nonnegative angular potential leaves the radial kinetic energy,
\begin{equation}
 2\int_0^1t^2p|R'|^2\dd t
 =4\int_0^1 t^2\big[(1-2w_1^2)(1-t)+w_1^2(1-t)^2\big]|R'|^2\dd t .
 \label{disc:lower}
\end{equation}
With measure $t\dd t$ the first term has Jacobi eigenfunctions $P_h^{(0,1)}(2t-1)$ and eigenvalues $4(1-2w_1^2)h(h+2)$, $h=0,1,\ldots$. At fixed fluxes $1-2w_1^2>0$. Bounded energy therefore suppresses the high harmonics uniformly, so a normalised sequence has a convergent subsequence in $L^2(t\dd t)$. Since $V\geq12w_1^2tk+q^2$, unbounded $k$ would force the norm to concentrate at $t=0$, contradicting convergence. Bounded $k,q$ also bound $|n|$. The spectrum is thus discrete.

For large $K\ell/N$ the first term gives a weak bound. To use the second we follow Appendix~\ref{app:IIAhigher}. For $\int_0^1tR\dd t=0$ set $F(t)=\int_0^t sR(s)\dd s$. Completing the square with $h_0=t^2\sqrt{1-t}$ gives
\begin{equation}
 \int_0^1 t|R|^2\dd t=\int_0^1\frac{|F'|^2}t\dd t
 \geq-\int_0^1\frac{(h_0'/t)'}{h_0}|F|^2\dd t
 =\int_0^1\frac{6-5t}{4t^2(1-t)^2}|F|^2\dd t .
 \label{disc:radialInequality}
\end{equation}
For smooth bounded $R$ we have $F=O(t^2)$ and $O(1-t)$ at the two ends. Cauchy--Schwarz applied to $\int t|R|^2=-\int F^*R'$ gives $\int t|R|^2\leq4\int t^2(1-t)^2|R'|^2$. The estimate extends to finite energy by approximation. Including the Jacobi gap gives
\begin{equation}
 m^2L^2\geq12(1-2w_1^2)+w_1^2=\frac{12N+K\ell/2}{N+K\ell}>\frac12 .
 \label{disc:radgap}
\end{equation}
Two radial modes below this bound in the same angular sector would admit a linear combination of zero mean, contradicting \eqref{disc:radgap} since $V\geq0$.

For the higher angular modes with $k\geq2$ the bound $V\geq24w_1^2t$ weakens near the M5-branes, where localisation increases the radial kinetic energy. Taking $f=1-2w_1^2t$ in \eqref{disc:ground} gives
\begin{equation}
 \frac{(\Op_0+24w_1^2t)f}{f}
 =16w_1^2(1-w_1^2)+\frac{16w_1^4t(2-2w_1^2-t)}{1-2w_1^2t}
 \geq16w_1^2(1-w_1^2).
 \label{disc:angularComparison}
\end{equation}
For $k=j=1$ the sphere alone gives $m^2L^2\geq8(1-w_1^2)>4$. Up to conjugation only $k=1$, $j=0$, $s=1$ and $1+\ell n<0$ remain. The two momenta now have opposite signs. Using $|1+\ell n|\geq1$ in \eqref{disc:complete} and expanding the square about $1-2w_1^2$ gives
\begin{equation}
 (2w_1^2t-q)^2\geq(1-2w_1^2)^2-4w_1^2(1-2w_1^2)(1-t).
 \label{disc:mixedEstimate}
\end{equation}
For $f=\sqrt{1-t}$ this cancels the pole in $\Op_0f/f=4-4w_1^2-7w_1^2t-(1-2w_1^2)t/(1-t)$, giving
\begin{equation}
 \frac{(\Op_0+V)f}{f}\geq4-4w_1^2+q^2+
 \frac{5w_1^4t(1-t)}{1-w_1^2(1+t)}\geq4-4w_1^2+q^2 .
 \label{disc:mixed}
\end{equation}

For $\ell=1$ let $q$ be the smaller of $2w_1^2$ and $1-2w_1^2$ in \eqref{disc:weights}. Radial excitations, modes with $k\geq2$ and modes with opposite momenta have lower bounds $12q$, $4q(2-q)$ and $2+2q$ respectively. All three exceed $q(q+4)$ for $0<q\leq1/2$, proving \eqref{disc:ellone}. By \eqref{disc:ground} only the lightest mode and its conjugate saturate the bound. At $K=N$ both $(0,1)$ and $(1,-1)$ do so, giving multiplicity four.

\subsubsection*{Higher orbifold orders}\label{app:discorder}

For $\ell>1$ the momenta differ by a multiple of $\ell$. As $K/N\to\infty$ at fixed $\ell$, the radial ground states with $k=j=s=0$ and fixed $n\ne0$ become light since $q=nN\ell/(N+K\ell)\to0$. Higher harmonics with $s=0$ need not become light. The $j=1$ triplet stays at $m^2L^2=12$.

For $1/\ell+K/N\geq2$ we have $2w_1^2\geq1/2$. All $k\geq1$ modes satisfy $m^2L^2>2$ by the preceding bounds and $q\geq2w_1^2$ for $s=1$ in \eqref{disc:profile}. Thus \eqref{disc:radgap} leaves only the massive modes \eqref{disc:mode} below $1/2$, with
$0<n<(1/\ell+K/N)(\sqrt{9/2}-2)$ and their conjugates. In particular, for $1/\ell+K/N\geq9$ the pair $(s,n)=(0,\pm1)$ gives the first massive gravitons and
\begin{equation}
 m_1^2L^2=\frac{N\ell}{N+K\ell}\left(4+\frac{N\ell}{N+K\ell}\right),
 \qquad \Delta_1=4+\frac{N\ell}{N+K\ell} .
 \label{disc:exact}
\end{equation}
At fixed $n,\ell$ and large $K/N$, $m^2L^2=4|n|N/K+O((N/K)^2)$ and $\Delta\to4$. The number below $0<\Lambda<1/2$ grows as $2(1/\ell+K/N)(\sqrt{4+\Lambda}-2)+O(1)$.

For $1/\ell+K/N\geq2$, \eqref{disc:exact} gives the gap provided the proposed $m_1^2L^2$ does not exceed the radial bound \eqref{disc:radgap}. The candidate is at most $9/4$, so only \eqref{disc:mixed} remains to be checked. For $2w_1^2\leq7/8$ the latter is at least $9/4$. Otherwise \eqref{disc:radgap} is below two. Since the candidate is bounded by $9N\ell/[2(N+K\ell)]$, this criterion holds throughout the range for $\ell=2,3$, i.e.\ $K/N\geq3/2,5/3$, respectively.

For $K\ell\ll N$ the coefficient of $s$ in \eqref{disc:charged} becomes small. Setting $s+\ell n=0$ gives
\begin{equation}
 (s,n)=(\ell p,-p),\qquad q=\frac{pK\ell^2}{N+K\ell},\qquad p=1,2,\ldots .
 \label{disc:otheredge}
\end{equation}
For fixed $\ell$ each level of this tower has $\Delta\to4$ as $K/N\to0$.

If $\ell$ also grows, the minimum nonzero $s$ in this tower grows with it. Consider instead $SO(3)\times U(1)$ invariant $S^4$ harmonics with $k=0,2,4,\ldots$, $j=n=0$ and constant radial profile. The first nonconstant harmonic is proportional to $\mu^2-3/5$. Both terms in the action are diagonal in $k$. Averaging $4w_1^2t$ in \eqref{disc:angle} with weight $t$ and using the first $i$ nonconstant harmonics gives
\begin{equation}
 m_i^2L^2\leq\frac43\frac{K\ell}{N+K\ell}\,2i(2i+3),\qquad i=1,2,\ldots .
 \label{disc:opposite}
\end{equation}
At $i=1$ the tower \eqref{disc:otheredge} improves this bound if $4\ell+\ell^2K\ell/(N+K\ell)<40/3$, i.e.\ for $\ell=1,2$ and for $\ell=3$ when $K\ell/(N+K\ell)<4/27$. For varying $\ell$ the tower becomes light only if $K\ell^2/(N+K\ell)\to0$. The bound \eqref{disc:opposite} tends to zero whenever $K\ell/N\to0$.

\section{KK gravitons in type IIB and bounds on higher modes}\label{app:IIB}

\subsection{The spinor bilinears and the warp factor}\label{app:traces}

The bilinears $S$ and $K$ can carry R-charge even though each is neutral under the composite $\mathrm U(1)$. The graviton mass follows from $\dd S$ and the divergence of $K$.

With the conventions of Section~\ref{five:susywarped} and Appendix~\ref{app:conventions}, set $s_1=1$, $s_2=-1$ and $J=3-I$. Separating $\epsilon_{\rm AdS}$ and its charge conjugate in \eqref{conv:IIB} gives the internal and external gravitino equations~\cite{IIBGMSW,IIBCouzens},
\begin{equation}
 \begin{aligned}
  D_a\chi_I&=-\frac i4(s_I c e^{-4A}-2/L)\gamma_a\chi_I
 -\frac18 e^{-2A}G_{I,abc}\gamma^{bc}\chi_J ,\\
  \mathcal G_I\chi_J&=\big[48\gamma^a\partial_a A-12i(s_I c e^{-4A}-4/L)\big]\chi_I .
 \end{aligned}
 \label{iib:kse}
\end{equation}
Here $D_a=\bar\nabla_a-is_I Q_a/2$ on $\chi_I$, with $Q=-\dd(\mathrm{Re}\,\tau)/(2\,\mathrm{Im}\,\tau)$ and $\mathcal G_I=e^{-2A}G_{I,abc}\gamma^{abc}$ for $G_1=G$, $G_2=G^*$. The dilatino equations are
\begin{equation}
 \mathcal G_1\chi_1=-12i\,\frac{\gamma^a\partial_a\tau}{\mathrm{Im}\,\tau}\chi_2,\qquad
 \mathcal G_2\chi_2=12i\,\frac{\gamma^a\partial_a\tau^*}{\mathrm{Im}\,\tau}\chi_1 .
 \label{iib:dilatino}
\end{equation}
The flux terms cancel in $\dd\sum_I|\chi_I|^2$, allowing the normalisation of Section~\ref{five:susywarped}. Let $48E_I$ denote the right-hand side of the external equation minus its left-hand side. Using $\mathcal G_I^\dagger=-\mathcal G_J$ and the dilatino equations gives
\begin{equation}
 \begin{aligned}
  \chi_2^\dagger E_1-(\chi_1^\dagger E_2)^*&=2i\chi_2^\dagger\chi_1/L,\\
  \mathrm{Im}\big[\chi_1^\dagger E_1+(\chi_2^\dagger E_2)^*\big]
 &=\frac{|\chi_1|^2-|\chi_2|^2}{L}-\tfrac12 c e^{-4A}.
 \end{aligned}
 \label{iib:spinorContractions}
\end{equation}
The R-symmetry vector is $K_5^a=\tfrac12\sum_{I=1}^2\chi_I^\dagger\gamma^a\chi_I$~\cite{IIBGMSW}. The real part of $\sum_I\chi_I^\dagger E_I$ gives $K_5^a\partial_a A=0$. In $\bar\nabla_{(a}K_{5b)}$ the $\gamma_{abc}$ terms cancel between spinors and the remaining flux contractions are antisymmetric. Hence $K_5$ is Killing.

The five-form cancels in $\dd S$. Using $\{\gamma_a,\mathcal G_I\}=6e^{-2A}G_{I,abc}\gamma^{bc}$ and the antisymmetry of $B$ in \eqref{iib:kse} gives
\begin{equation}
 \begin{aligned}
  \partial_a S&=-\frac iL K_a+\frac1{24}
 \big[B(\chi_1,\gamma_a\mathcal G_2\chi_1)-B(\chi_2,\gamma_a\mathcal G_1\chi_2)\big]\\
  &=-4S\partial_a A+\frac{3i}{L}K_a .
 \end{aligned}
 \label{iib:scalarDerivative}
\end{equation}
Defining $\Psi=e^{4A}S$, we obtain from \eqref{iib:spinorContractions} and \eqref{iib:scalarDerivative}
\begin{equation}
 \dd\Psi=\dd(e^{4A}S)=\frac{3i}{L}e^{4A}K,\qquad
 \chi_2^\dagger\chi_1=0,\qquad
 \frac{|\chi_1|^2-|\chi_2|^2}{2}=\frac{c L}{4}e^{-4A}.
 \label{five:spinbil}
\end{equation}
The complex bilinear pairing $B$ allows $\chi_2^\dagger\chi_1=0$ and $S\ne0$ simultaneously. The identities also hold at zeros of either spinor and for $c=0$.

To compute the divergence of $K$, take the gamma trace of the first equation in \eqref{iib:kse} and eliminate $-\mathcal G_I\chi_J/8$ with the second,
\begin{equation}
 \gamma^a D_a\chi_I=\left(-6\gamma^a\partial_a A-\frac{7i}{2L}
  +\frac i4 s_I c e^{-4A}\right)\chi_I .
 \label{five:tracedKSE}
\end{equation}
Inserting \eqref{five:tracedKSE} in the divergence of $K$ cancels the composite connections and the terms in $c$. Using $\gamma_a^T B=B\gamma_a$ and $B(\chi_1,\chi_2)=-S$ gives
\begin{equation}
 \bar\nabla^a K_a=-12\,\dd A\cdot K+\frac{7i}{L}S,\qquad
 \bar\nabla^a(e^{12A}K_a)=\frac{7i}{L}e^{12A}S .
 \label{iib:divergenceK}
\end{equation}
The factor $e^{12A}$ is precisely the graviton measure $e^{8A}$ times the $e^{4A}$ in $\dd\Psi$. Thus $\D\Psi=(3i/L)e^{-8A}\bar\nabla^a(e^{12A}K_a)=-21\Psi/L^2$ by \eqref{eq:wave}.

The equation for $\Psi^n$ involves $K_aK^a$ without conjugation. The kinetic energy involves $K_a^*K^a$. To obtain both we expand in the six matrices $B,B\gamma_a$, an orthogonal basis of antisymmetric $4\times4$ matrices with squared norm four under $\tr(M^\dagger N)$,
\begin{equation}
 2(\chi_1\chi_2^T B-\chi_2\chi_1^T B)=S\mathbf 1-K_a\gamma^a .
 \label{iib:spinorWedge}
\end{equation}
Acting on either spinor gives $K_a\gamma^a\chi_I=-S\chi_I$, hence $K_5^aK_a=-S$. Squaring the Clifford action and taking the Hermitian norm of the matrix identity give, respectively,
\begin{equation}
 K_aK^a=S^2,\qquad
 K_a K^{*a}=2|\chi_1|^2|\chi_2|^2-|S|^2 .
 \label{five:fierz}
\end{equation}
The second identity uses $\chi_2^\dagger\chi_1=0$. The first fixes the cross term in the graviton equation, $L^2\dd\Psi\cdot\dd\Psi=-9e^{8A}K_aK^a=-9\Psi^2$, proving \eqref{five:susymode}.

If $S\equiv0$ then $K=0$ by \eqref{five:spinbil}. Thus \eqref{five:fierz} forces one spinor to vanish at each point. Their squared norms sum to two, so on connected $X$ the same spinor vanishes everywhere. The last identity in \eqref{five:spinbil} fixes $A$ to be constant.

Conversely, let $A$ be constant. We maximise $f=|\Psi|^2$, which is neutral even though $\Psi$ carries R-charge. Cauchy--Schwarz gives $f\leq e^{8A}|\chi_1|^2|\chi_2|^2=e^{8A}-c^2L^2/16$. The product rule with \eqref{five:fierz} and \eqref{five:susymode} gives
\begin{equation}
 \begin{aligned}
  L^2|\dd\Psi|^2&=9\big[2(e^{8A}-c^2L^2/16)-f\big],\\
  L^2\D f&=36(e^{8A}-c^2L^2/16)-60f,\\
  L^2|\dd f|^2&=36f(e^{8A}-c^2L^2/16-f).
 \end{aligned}
 \label{five:neutralids}
\end{equation}
At a positive maximum $f=e^{8A}-c^2L^2/16$ and $L^2\bar\Delta f=-24f$. Differentiating the last identity in \eqref{five:neutralids} twice at this point gives
\begin{equation}
 2L^2(\bar\nabla^2 f)^2=-36f\,\bar\nabla^2 f ,
 \label{iib:hessian}
\end{equation}
with one Hessian index raised. Each eigenvalue of $L^2\bar\nabla^2 f$ is zero or $-18f$. Their sum cannot equal $-24f$ for $f>0$. Thus on a smooth compact space without boundary $S\equiv0$ if and only if $A$ is constant.

\subsection{The R-charge bound and its saturation}\label{app:charge}

We isolate the kinetic energy along $K_5$ by completing a square. The antisymmetric part of $\gamma_a\gamma_b$ gives the two-form~\cite{IIBGMSW}
\begin{equation}
 iU_{ab}=\tfrac12\sum_{I=1}^2\chi_I^\dagger\gamma_{ab}\chi_I .
 \label{iib:twoForm}
\end{equation}
Since $K_5$ is Killing and preserves $A$, take $\mathcal L_{K_5}\psi=-iq\psi/L$. The term linear in $q$ comes from the weighted divergence of $U$. For $K_{4a}=\frac12\sum_I s_I\chi_I^\dagger\gamma_a\chi_I$, the anticommutator used for $\dd S$ and the algebraic equation in \eqref{iib:kse} give
\begin{equation}
 \begin{aligned}
  X_b&=\sum_I e^{-2A}\chi_I^\dagger G_{I,bcd}\gamma^{cd}\chi_J
 =\tfrac16\sum_I\big(\chi_I^\dagger\gamma_b\mathcal G_I\chi_J-\mathrm{c.c.}\big)\\
  &=i\left(-32\partial^a A\,U_{ab}-8ce^{-4A}K_{4b}+\frac{32}{L}K_{5b}\right).
 \end{aligned}
 \label{iib:threeFormContraction}
\end{equation}
Differentiating $iU$ with \eqref{iib:kse} and using $G_{I,acd}[\gamma^{cd},\gamma_{ab}]=4G_{I,bcd}\gamma^{cd}$ gives
\begin{equation}
 i\bar\nabla^a U_{ab}=2ic e^{-4A}K_{4b}-\frac{4i}{L}K_{5b}+\tfrac14 X_b .
 \label{iib:divergenceU}
\end{equation}
The five-form terms proportional to $K_4$ cancel. The warp derivative supplies the weight in the graviton measure,
\begin{equation}
 \bar\nabla^a\!\left(e^{8A}U_{ab}\right)=\frac4L e^{8A} K_{5b} .
 \label{iib:div}
\end{equation}

Shifting $\gamma^a\partial_a\psi$ by $iq\psi/L$ isolates the charge. The cross term with $K_5^a\partial_a\psi$ contributes $-2q^2|\psi|^2/L^2$, leaving
\begin{equation}
 \tfrac12\sum_I\big|\big(\gamma^a\partial_a\psi+iq\psi/L\big)\chi_I\big|^2
 =|\dd\psi|^2-\frac{q^2}{L^2}|\psi|^2+iU^{ab}\partial_a\psi^*\partial_b\psi .
 \label{iib:square}
\end{equation}
Integrate the last term in \eqref{iib:square} by parts. Antisymmetry removes the second derivatives of $\psi$. With the measure of Section~\ref{sec:spin} and \eqref{iib:div} this gives
\begin{equation}
 i\av{U^{ab}\partial_a\psi^*\partial_b\psi}
 =-\frac{4i}{L}\av{\psi^* K_5^a\partial_a\psi}
 =-\frac{4q}{L^2}\av{|\psi|^2} .
 \label{iib:chargeIntegral}
\end{equation}
For an eigenmode, integration by parts in \eqref{eq:wave} gives $\av{|\dd\psi|^2}=m^2\av{|\psi|^2}$ when the surface terms vanish. Hence
\begin{equation}
 \frac{L^2}{2}\sum_{I=1}^2\av{\big|\big(\gamma^a\partial_a\psi+iq\psi/L\big)\chi_I\big|^2}
 =\big[m^2L^2-q(q+4)\big]\av{|\psi|^2}.
 \label{iib:positive}
\end{equation}
Complex conjugation sends $q\to-q$ at fixed mass. Applying \eqref{iib:positive} to $\psi$ and its conjugate gives
\begin{equation}
 m^2L^2\geq |q|(|q|+4),\qquad \Delta\geq4+\tfrac32|R| ,
 \label{iib:lower}
\end{equation}
where $|q|=3|R|/2$ for a supercharge of unit R-charge. This extends the fixed-charge bound for Sasaki--Einstein spaces in eq.~(4.8) of Ref.~\cite{EST} to nonconstant warping.

The inequality $L^2\av{|\dd\psi|^2}\geq |q|(|q|+4)\av{|\psi|^2}$ holds for any admissible $\psi$ of definite charge. At a defect we first integrate the $U$ term by parts on functions of compact support. Since $U$ and $K_5$ are bounded in an orthonormal frame, we can remove the cutoffs of Section~\ref{sec:spin} if the norm and kinetic energy converge. Only then do we fix the charge.

Since $K_5^aK_a=-S$ and $\dd\Psi=3i e^{4A}K/L$, we have $\mathcal L_{K_5}\Psi=-3i\Psi/L$. Hence $\Psi^n$ saturates \eqref{iib:lower} at $q=3n$. The dual operators carry $|R|=2n$.

Suppose $\Psi\not\equiv0$ and $\psi$ saturates \eqref{iib:lower} at $q>0$. Each square in \eqref{iib:positive} vanishes, so $\gamma^a\partial_a\psi$ acts as $-iq\psi/L$ on the plane spanned by $\chi_1,\chi_2$. Wherever $\Psi\ne0$ the pairing $B$ is nondegenerate on this plane. The Clifford matrix is self-adjoint with respect to $B$ and preserves the $B$-orthogonal complement. Its restriction to this two-dimensional complement must be scalar. Tracelessness fixes the eigenvalue to $+iq\psi/L$.

For $\Psi$ at $q=3$ the squares vanish pointwise by $K_a\gamma^a\chi_I=-S\chi_I$. Comparing the two Clifford matrices on both planes and using linear independence of the $\gamma^a$ gives
\begin{equation}
 3\Psi\,\dd\psi=q\psi\,\dd\Psi,\qquad
 \psi=\mathrm{const.}\,\Psi^{q/3}\quad\text{locally}.
 \label{iib:saturation}
\end{equation}
At fixed charge, saturating modes are proportional on an open set and hence on the connected regular region by unique continuation~\cite{Aronszajn}. Each allowed $\Psi^n$ is unique up to normalisation at its mass and charge. Appendix~\ref{app:mix} discusses uniqueness of the spinor pair on a smooth compact cover.

At a transverse zero the phase of $\Psi$ winds once, so single-valuedness of $\psi$ requires $q/3\in\mathbb Z$. On a smooth compact space without boundary $\Psi$ must have a zero since a positive minimum of $f$ would give $L^2\bar\Delta f=-24f<0$ by \eqref{five:neutralids}. For $c=0$ every zero is transverse. Indeed, $\dd\Psi\cdot\dd\Psi=0$ and $L^2|\dd\Psi|^2=18e^{8A}>0$ there, so the real and imaginary gradients are orthogonal with equal nonzero length. For global $\Psi$ and $c=0$ the positive charges saturating the bound are therefore $q=3n$, each with multiplicity one over $\mathbb C$. Higher-order zeros can allow single-valued roots.

\subsection{Examples of the tower and boundary conditions at defects}\label{app:iibchecks}\label{app:fivebrane}

The Pilch--Warner solution is dual to the four-dimensional $\mathcal N=1$ Leigh--Strassler fixed point. With no radial excitation and constant $\mathrm{SU}(2)$ harmonic ($s=t=0$), the modes of Ref.~\cite{IIBBMR} are $w^{n_R}$ with $w=\sin\theta\,e^{-i\varphi}$, $|R|=n_R\in\mathbb Z_{\geq0}$ and $m^2L^2=3n_R(3n_R+8)/4$. Even $n_R$ reproduce \eqref{five:susytower}. At $|R|=2$ uniqueness gives $\Psi\propto w^2$ up to conjugation. The single-valued root $w$ thus saturates \eqref{iib:lower} with $m^2L^2=33/4$ and $\Delta=11/2$.

Consider the real $\beta$-deformation of $\mathcal N=4$ super Yang--Mills~\cite{LM}. Set $L=1$, $z_i=\mu_i e^{i\varphi_i}$ and $\sum_i\mu_i^2=1$. Only the angular part of $\bar g$ depends on $\widehat\gamma$,
\begin{equation}
 \bar g_{\varphi_i\varphi_j}=
 \frac{\mu_i^2\delta_{ij}+\widehat\gamma^2\mu_1^2\mu_2^2\mu_3^2}
 {1+\widehat\gamma^2\sum_{k<l}\mu_k^2\mu_l^2} .
 \label{iib:deformedMetric}
\end{equation}
Since $e^{8A}$ is proportional to the denominator, the determinant and inverse metric give
\begin{equation}
 e^{8A}\sqrt{\det \bar g_{\varphi\varphi}}\propto\mu_1\mu_2\mu_3,\qquad
 \sum_{i,j}\bar g^{\varphi_i\varphi_j}=\sum_i\mu_i^{-2}.
 \label{iib:deformedMeasure}
\end{equation}
For equal angular momenta the deformation drops out of the weighted Laplacian. The round-sphere harmonics $(z_1z_2z_3)^n$ of degree $3n$ thus give the smooth modes \eqref{five:susytower} for all real $\widehat\gamma$.

\subsubsection*{Boundary conditions at defects}

For bounded $e^{8A}$ the inequality $|\Psi|^2\leq e^{8A}-c^2L^2/16$ bounds each $\Psi^n$ (Appendix~\ref{app:traces}). To check \eqref{eq:cap} take finitely many codimension-two defects with $\bar g$ bounded above and below by positive multiples of
\begin{equation}
 g_\parallel+r^{-2\alpha}|\log r|^b(\dd r^2+r^2\dd\theta^2),\qquad
 \alpha<1,\quad b\in\mathbb R ,
 \label{iib:defectMetric}
\end{equation}
where $g_\parallel$ is smooth along each defect. The volume is finite and the transverse conformal factor cancels in the radial kinetic term. A cutoff $\vartheta$ linear in $\log r$ from $\varepsilon^2$ to $\varepsilon$ costs at most a constant times $\int r|\vartheta'|^2\dd r=O(1/|\log\varepsilon|)$. Products of cutoffs suffice at transverse intersections for uniform estimates. Thus \eqref{eq:cap} applies to each surviving $\Psi^n$, even at conical seven-planes with logarithmic corrections.

A five-brane throat can support normalisable gravitons yet exclude nonzero five-form flux. For $\bar g\sim g_\parallel+H_5(\dd r^2+r^2\dd\Omega_3^2)$ and $e^{8A}\sim H_5^{-1}\sim r^2$ the radial measure and cutoff energy scale as $r\,\dd r$ and $r^3|\vartheta'|^2\dd r$. Thus \eqref{eq:cap} holds, but $e^{8A}\geq c^2L^2/16$ forces $c=0$ throughout the connected bulk. At $L=1$, \eqref{five:neutralids} gives
\begin{equation}
 0\leq f\leq e^{8A},\qquad \D f=36e^{8A}-60f,\qquad
 |\dd f|^2=36f(e^{8A}-f).
 \label{iib:cyl}
\end{equation}
Suppose the throat is asymptotically cylindrical. For $-\log r=T+s$ assume $\bar g\to Q_5\,\dd s^2+g_N$ and $e^{2T+8A}\to C e^{-2s}$ in $C^2_{\rm loc}$ as $T\to\infty$, with $Q_5,C>0$ constant and $N$ compact without boundary. Interior elliptic estimates yield a subsequence with $e^{2T}f/C\to e^{-2s}u$ in $C^1_{\rm loc}$. Then
\begin{equation}
 Q_5^{-1}(u_{ss}-6u_s)+\Delta_N u+(60+8/Q_5)u=36,\qquad 0\leq u\leq1 .
 \label{iib:throatEquation}
\end{equation}
For each harmonic on $N$ the characteristic roots sum to six. Only zero can be purely imaginary, so boundedness for all $s\in\mathbb R$ forces $u_s=0$. Then \eqref{iib:cyl} gives
\begin{equation}
 \Delta_N u=36-(60+8/Q_5)u,\qquad
 |\dd_Nu|^2=36u-(36+4/Q_5)u^2 .
 \label{iib:throatIdentities}
\end{equation}
At the positive maximum $u=9Q_5/(9Q_5+1)$. Differentiating the second identity twice gives Hessian eigenvalues zero or $-18$. The trace would then require rank $2(6Q_5+1)/(9Q_5+1)$, strictly between $4/3$ and 2. This excludes only the stated product limit.

\subsection{Sasaki--Einstein spaces and seven-branes}\label{app:sasaki}

For constant warping the five-form alone supports the AdS curvature. In the external Einstein equation the warp derivatives combine into $\bar\Delta A+8|\dd A|^2=e^{-8A}\bar\Delta e^{8A}/8$. The five-form and three-form multiply the unwarped AdS metric by $-c^2e^{-8A}/4$ and $-e^{-4A}|G|_{\bar g}^2/8$ respectively, with $|G|_{\bar g}^2=G_{abc}G^{*abc}/3!$. Hence
\begin{equation}
 -\bar\Delta e^{8A}=\frac{32}{L^2}e^{8A}-2c^2-e^{4A}|G|_{\bar g}^2 .
 \label{iib:ext}
\end{equation}
When $S\equiv0$, $A$ is constant and $|c|=4e^{4A}/L$ by \eqref{five:spinbil}. The first two terms in \eqref{iib:ext} cancel, forcing $G=0$. The axio-dilaton now obeys the harmonic map equation, while the internal Einstein equation gives
\begin{equation}
 \Ric_{\bar g}=\frac4{L^2}\bar g+
 \frac{\mathrm{Re}(\dd\tau\otimes\dd\tau^*)}{2(\mathrm{Im}\,\tau)^2}
 \ \geq\ \frac4{L^2}\bar g .
 \label{iib:internalRicci}
\end{equation}
The positive internal Ricci tensor and negative target curvature contribute with the same sign to the Bochner formula,
\begin{equation}
 \tfrac12\bar\Delta|\dd\tau|^2\geq
 |\bar\nabla\dd\tau|^2+\frac4{L^2}|\dd\tau|^2 .
 \label{iib:bochner}
\end{equation}
The Poincar\'e metric on the upper half-plane makes these norms invariant under duality transformations on overlaps. Integrating on a smooth compact space without boundary forces $\dd\tau=0$.

For $\dd\tau=0$ the composite connection is locally pure gauge. In a gauge with $Q=0$, \eqref{iib:kse} fixes $s_I c e^{-4A}=4/L$ for the surviving spinor and gives $\bar\nabla_a\chi_I=-i\gamma_a\chi_I/(2L)$. At $L=1$ this spinor lifts to a parallel spinor on the cone, so $X$ is Sasaki--Einstein. The contact form $\eta$ on the link is global even when the holomorphic volume form acquires a phase~\cite{IIBGMSW,Sparks}.

Set $L=1$ and let $V$ be a Killing vector preserving $\eta$ and independent of the Reeb vector. The two commute, so $\eta(V)$ is neutral. The transverse metric $g_T$ is K\"ahler--Einstein with $\Ric_T=6g_T$ and K\"ahler form $\dd\eta/2$~\cite{Sparks}. Since $\dd(\eta(V))=-\iota_V\dd\eta$, the complex structure rotates the gradient of $\eta(V)/2$ into the transverse Killing vector $V_T$ up to sign. A constant $\eta(V)$ would give $V_T=0$, contrary to our choice of $V$.

Commuting derivatives on the gradient and using $\nabla_T^2 V_T=-\Ric_T(V_T)$ gives $\dd\big(\Delta_T\eta(V)+12\eta(V)\big)=0$. The factor of $12$ is twice the transverse Einstein constant, as in eqs.~(3.17)--(3.19) of Ref.~\cite{HMP}. The Reeb orbits are geodesics, hence $\Delta_T\eta(V)=\bar\Delta\eta(V)$. Averaging fixes the constant to $12\av{\eta(V)}$ and gives \eqref{se:potential}.
For irregular Reeb flow the closure in the compact isometry group is a torus of dimension at least two. By continuity it preserves $\eta$, so a second generator $V$ always exists.

\subsubsection*{Closed Reeb orbits}\label{app:cone}

If the Reeb orbits close, there need not be a second continuous isometry. A homogeneous holomorphic function $P$ gives a KK graviton only if it is single-valued. If $P$ picks up a phase around a closed curve, we can still use $|P|^2$ as a neutral trial function. We need an upper bound on the degree and a lower bound on the massive part of $|P|^2$.

For the Brieskorn--Pham cones of Section~3.1 of Ref.~\cite{Collins}, the lowest positive holomorphic degree is at most $198$, with equality for $z_0^{13}+z_1^{11}+z_2^3+z_3^2=0$. The corresponding $\Delta=202$ only refers to the lightest graviton in the holomorphic sector. We now construct $|P|^2$ with $k\leq198$ whenever the Reeb orbits close.

Set $L=1$ and let $Z$ be the effective Reeb quotient. Along a branch divisor $D_i$ the orbit closes after a fraction $1/r_i$ of the usual period. The local quotient $z=w^{r_i}$ shifts the canonical class to $K_Z+B$ with $B=\sum_i(1-1/r_i)D_i$~\cite{Sparks,Kollar}. This projective surface pair is Kawamata log terminal with standard coefficients and $-(K_Z+B)$ ample. Boundedness of complements~\cite{Shokurov,Birkar} gives an effective rational divisor $\Theta$ and a bounded positive integer $n$ with
\begin{equation}
 \Theta\geq B,\qquad n(K_Z+\Theta)\sim0
 \label{five:compl}
\end{equation}
in integral linear equivalence. For an explicit bound take a general member $H$ of the base point free system $|-m(K_Z+B)|$ for sufficiently divisible $m$. By Bertini, $(Z,B+H/m)$ is log canonical and $K_Z+B+H/m\sim_{\mathbb Q}0$. This gives an $\mathbb R$-complement. By Theorem~1.1 of Ref.~\cite{Loginov} the smallest complement index satisfies $n\leq66$.

Equation~\eqref{five:compl} gives an anticanonical tensor of order $n$ with divisor $n\Theta$. In the $w$ chart the Jacobian lowers its order by $n(r_i-1)$. It stays regular since $r_i n\,\mathrm{ord}_{D_i}\Theta-n(r_i-1)\geq0$. Hartogs' theorem on the local covers extends it across isolated points, giving a nonzero section $\sigma$ of the $n$-th power of the orbifold anticanonical bundle $K_{\rm orb}^{-1}$. Positivity of $c_1(K_{\rm orb}^{-1})$ forces $\sigma$ to vanish somewhere.

To obtain a scalar from $\sigma$, take a local unit parallel $(3,0)$-form $\Omega$ on the punctured cone. For $E=(r\partial_r-i\eta^a\partial_a)/2$ the form $E^a\Omega_{abc}$ is horizontal and nowhere zero. Contracting its $n$-th tensor power with the pullback of $\sigma$ gives a local holomorphic function $P$. The pullback of $\sigma$ has degree zero, while $\mathcal L_{r\partial_r}\Omega=3\Omega$. Thus $P$ has degree $3n$ and \eqref{iib:coneLaplacian} gives
\begin{equation}
 P=r^k\psi,\qquad k=3n,\qquad -\bar\Delta\psi=k(k+4)\psi .
 \label{five:SEmode}
\end{equation}
Powers of a global $P$ give a KK tower. For $k=3$ we recover the masses in \eqref{five:susytower}. Suppose $\Omega$ is twisted only by the $\mathrm{SL}(2,\mathbb Z)$ stabiliser of constant $\tau$. This group is finite cyclic as a discrete subgroup of a conjugate of $\mathrm{SO}(2)$. The integral trace $2\cos\theta$ of its generator allows orders $1,2,3,4,6$. The spinor has composite charge $\pm1/2$ and the spin lift sign cancels in the bilinear~\cite{IIBGMSW,Ftheory}. Thus the phase of $\Omega$ has order $p\leq6$ and $P^{pj}$ gives $m^2L^2=jpk(jpk+4)$ for all $j\geq1$.

\subsubsection*{Subtraction of the zero mode}

On connected overlaps the local unit parallel forms $\Omega$ differ by constant phases. Hence $f=|P|^2$ and $g=|\dd_C P|^2$ are global on the link $r=1$ for any twist. The radial and Reeb derivatives each contribute $k^2 f$ to $g$, leaving $h=g-2k^2 f$ in the horizontal directions. Homogeneity, $\Delta_C |P|^2=2g$ and $\dd_C P\cdot\dd_C P=0$ give
\begin{equation}
 -\bar\Delta f=8kf-2h,\qquad |\dd f|^2=2fh,\qquad
 \av{|\dd f|^2}=4k\av{f^2}.
 \label{se:f}
\end{equation}
The last equality follows by integration and fixes the kinetic energy of $f$. To use \eqref{eq:gap} we must subtract the massless contribution $|\av{f}|^2$ from $\av{f^2}$.

Since the cone is Ricci flat and $g$ has degree $2k-2$, Bochner's formula gives $-\bar\Delta g=(4k^2-4)g-2|\nabla_C^2P|^2$. Homogeneity and holomorphicity fix the radial and Reeb rows of the Hessian to $(k-1)\dd_C P$ and $i(k-1)\dd_C P$. The horizontal entries of these columns contribute another $2(k-1)^2h$. Writing $B_H$ for the horizontal block gives
\begin{equation}
 \begin{aligned}
  |\nabla_C^2 P|^2&=2(k-1)^2(g+h)+|B_H|^2,\\
  -\bar\Delta h&=(16k-12)h-16k^2 f-2|B_H|^2 .
 \end{aligned}
 \label{se:h}
\end{equation}
For horizontal indices $\partial_a(h+2kf)=2\mathrm{Re}[(B_H)_{ab}\nabla^b P^*]$. The one-form in brackets has type $(1,0)$, so its real part carries half the squared norm. Reeb invariance gives $|\dd(h+2kf)|^2\leq2h|B_H|^2$.

Multiplying \eqref{se:h} by $h$, integrating and using this inequality eliminates the horizontal Hessian,
\begin{equation}
 \av{|\dd h|^2+|\dd(h+2kf)|^2-(16k-12)h^2+16k^2fh}\leq0 .
 \label{se:integratedHessian}
\end{equation}
Substitute $2h=(8k+\bar\Delta)f$ and expand in the KK basis of Section~\ref{sec:spin}. Subtracting $48k(k-1)(\av{|\dd f|^2}-4k\av{f^2})=0$ by \eqref{se:f} removes the massless graviton. Multiplying by two gives, in AdS units,
\begin{equation}
 \sum_{j\geq1}m_j^2\big[m_j^4+(6-28k)m_j^2+120k^2\big]
 |\av{\psi_j^*f}|^2\leq0 .
 \label{se:spectralInequality}
\end{equation}
Since $\av{|\dd f|^2}=4k\av{f^2}>0$, $f$ excites massive neutral gravitons. By \eqref{eq:spectraltest} at least one has $m^2L^2$ at or below the larger root. This root increases with $k$ for $k\geq3$, so
\begin{equation}
 m_1^2L^2\leq14k-3+\sqrt{76k^2-84k+9}<4491
 \quad\text{for } k=3n\leq198 .
 \label{se:bound}
\end{equation}
At $k=198$ the upper bound is $2769+\sqrt{2962881}\simeq4490.30$. For irregular Reeb flow, \eqref{se:potential} already gives $m_1^2L^2\leq12$.

\subsubsection*{Seven-branes and a varying axio-dilaton}\label{app:sevenIIB}\label{sec:sevenbranes}

In the presence of seven-branes, integrating \eqref{iib:bochner} can give a boundary term. The axio-dilaton $\tau$ can then vary even for $S\equiv0$. In F-theory $\tau$ is the complex structure of the elliptic fibre, which degenerates at the seven-branes~\cite{VafaFtheory,SenFtheory}. Away from them the cone is K\"ahler and the link Sasakian, with $\dd\eta=2J_T$ and transverse Ricci form $6J_T-\dd Q$~\cite{Ftheory}. Here $Q$ is the duality connection of Appendix~\ref{app:traces}.

KK momentum along the Reeb circle now labels sections of a line bundle. Suppose this circle has period $2\pi\ell$ in AdS units and acts regularly away from the discriminant on a smooth projective surface $B$. There we take the punctured K\"ahler cone to be $M^{-1}$ minus its zero section, with $M$ ample on $B$. Let $\mathcal L_D$ be the Weierstrass line bundle and $D$ one twelfth of the discriminant divisor, so $\mathcal O_B(12D)\simeq\mathcal L_D^{12}$. We assume
\begin{equation}
 3\ell\in\mathbb Z_{>0},\qquad M^{3\ell}\simeq K_B^{-1}\otimes\mathcal L_D^{-1}.
 \label{seven:twist}
\end{equation}
For the prescribed extensions $[J_T]/(\pi\ell)=c_1(M)$ and $[-\dd Q]/(2\pi)=c_1(\mathcal L_D)$ imply equality of Chern classes alone. We also require $(B,D)$ to be Kawamata log terminal, as for simple normal crossings with discriminant multiplicities below twelve.

Each independent section of $M^n$ gives a candidate graviton at the same Reeb momentum. For $n\geq0$, \eqref{seven:twist} makes $n c_1(M)-(K_B+D)\equiv(n+3\ell)c_1(M)$ ample. Kawamata--Viehweg vanishing~\cite{KM} gives $H^i(B,M^n)=0$ for $i>0$, hence $\chi(\mathcal O_B)=1$ at $n=0$. Riemann--Roch gives $h^0(B,M^n)=1+\frac12 n c_1(M)\cdot(n c_1(M)-K_B)$. Substituting for $K_B$ yields
\begin{equation}
 h^0(B,M^n)=1+\tfrac12\left[n(n+3\ell)c_1(M)^2+nD\cdot c_1(M)\right] .
 \label{seven:count}
\end{equation}
Nonzero sections exist already at $n=1$. Pairing a section with the $n$-th power of the fibre coordinate gives a holomorphic function of winding $n$ per Reeb period and radial degree $n/\ell$. If regular local frames of $M$ and its dual have bounded norms near the discriminant, the modes stay bounded on the link. Finite warped volume and \eqref{eq:cap} then allow the extension of Section~\ref{sec:spin}.

If all sections survive the projections, the Reeb momentum $n/\ell$ fixes the mass by \eqref{iib:coneLaplacian},
\begin{equation}
 m^2 L^2=\frac{n}{\ell}\left(\frac{n}{\ell}+4\right),\quad n=1,2,\ldots,\qquad
 m_1^2L^2\leq\frac1\ell\left(\frac1\ell+4\right)\leq21 .
 \label{seven:tower}
\end{equation}
The last inequality uses $3\ell\in\mathbb Z_{>0}$. Independent sections give independent complex modes, so the multiplicity is at least $h^0(B,M^n)$ and grows at least quadratically in $n$ by \eqref{seven:count}. For $n=3\ell,6\ell,\ldots$ we recover the masses \eqref{five:susytower} even though $\Psi\equiv0$.

\subsection{Higher KK modes in type II and M-theory}\label{sec:levels}

To bound $m_j$ it suffices to find $j+1$ independent profiles. These need not be eigenfunctions. Some nonzero linear combination is orthogonal to the massless graviton and the first $j-1$ massive modes. If every superposition has Rayleigh quotient at most $C^2(j+1)^2$ in AdS units, \eqref{levels:bound} follows. The same argument bounds the threshold of a continuum.

For warped type IIB with $\Psi\not\equiv0$ we have the tower \eqref{five:susytower}. For the O8--D8 solutions of Section~\ref{sec:BPT} we use Jacobi polynomials in classes 1 and 3 and spherical harmonics in class 2.

On smooth Sasaki--Einstein spaces, Section~\ref{five:se} and Ref.~\cite{ZY} give $\mathrm{diam}(X)\geq\pi/m_1>\pi/\sqrt{4491}$ at $L=1$. Place $j+1$ disjoint balls of radius $\mathrm{diam}(X)/(3(j+1))$ along a geodesic realising the diameter. Extend their Dirichlet ground states by zero. Their eigenvalues are bounded above by those for Euclidean balls of the same radius~\cite{Cheng}.

In type IIA and M-theory, powers of $y$ need not be KK modes. We use the bilinear to localise trial functions in disjoint regions of $X$. Take $v_y=-e^{-3A+\phi/4}\dd y$ as in Section~\ref{five:susyA}, setting $a_1=-\sin\zeta$ and $\phi=F_0=0$ in M-theory. From \eqref{five:Ay} in IIA, or \eqref{m:bil} and \eqref{m:eigen} in M-theory,
\begin{equation}
 \begin{aligned}
  |v_y|^2+a_1^2&=1,\qquad \dd a_1=2v_y-a_1\,\dd(3A-\phi/4),\\
  -e^{-(D-2)A}\bar\nabla_a\!\left(e^{(D-2)A}(v_y)^a\right)
 &=6a_1+F_0e^{A+5\phi/4}+v_y\cdot\dd(3A-\phi/4).
 \end{aligned}
 \label{d8:weak}
\end{equation}
For the type IIA solutions of Section~\ref{sec:D8} we impose \eqref{eq:budget} and the D6 and D8 matching conditions. Then
\begin{equation}
 \norm{F_0e^{A+5\phi/4}}\leq4,\qquad
 \norm{\dd(3A-\phi/4)}^2\leq40,\qquad \norm{\dd a_1}^2\leq44 ,
 \label{levels:cost}
\end{equation}
where $44$ suffices although \eqref{d8:cost} gives $13$. In M-theory the four-form bounds $\dd A$. Taking the real part of \eqref{m:algebraic} multiplied by $\chi^\dagger\gamma_a$ removes the three-index term. With $\gamma_{abcde}=-i\epsilon_{abcdef}\gamma^f\gamma_*$ we find
\begin{equation}
 V_a=i\chi^\dagger\gamma_a\gamma_*\chi,\qquad
 V^b(*_{\bar g}G_4)_{ba}=-6e^{3A}\partial_a A,\qquad |V|\leq1 .
 \label{m:fluxcontraction}
\end{equation}
To bound $|V|$, contract $i\gamma_a\gamma_*$ with a unit vector. The resulting matrix is Hermitian and squares to one. The external Einstein equation gives $6\D A=-24+e^{-6A}|G_4|_{\bar g}^2\geq-24+36|\dd A|^2$. For ends with bounded $e^A$ obeying \eqref{eq:cap}, integration against $\vartheta_j^2$ gives $36\norm{\vartheta_j\dd A}^2\leq24+12\norm{\vartheta_j\dd A}\norm{\dd\vartheta_j}$. Removing the cutoff yields $9\norm{\dd A}^2\leq6$, hence \eqref{levels:cost} by \eqref{d8:weak}.

Disjoint profiles have no cross terms in the action. Their superposition therefore has a Rayleigh quotient equal to a weighted average of their quotients. We find $j+1$ such profiles using $a_1$ or, if $a_1$ varies too little, $3A-\phi/4$.

For $t=\av{a_1^2}$, integrating \eqref{d8:weak} against $a_1$ and using Cauchy--Schwarz gives $8t\leq 2+4\sqrt t+2\sqrt{40(1-t)}$, hence $1-t>1/100$. Contracting $\dd a_1$ with $v_y$ gives
\begin{equation}
 \av{v_y\cdot\dd a_1}+\av{a_1v_y\cdot\dd(3A-\phi/4)}=2(1-t).
 \label{levels:split}
\end{equation}
At least one term exceeds $1/100$. Choose $(z,W)=(a_1,v_y)$ or $(3A-\phi/4,a_1v_y)$ to maximise $\av{W\cdot\dd z}$. In either case \eqref{d8:weak} and \eqref{levels:cost} give $\av{|\operatorname{div}_\mu W|}\leq24$ with respect to $\dd\mu$. For smooth bounded $H(z)$, integration by parts gives
\begin{equation}
 \av{H'(z) W\cdot\dd z}=-\av{H(z)\operatorname{div}_\mu W}.
 \label{levels:push}
\end{equation}
The surface terms vanish by \eqref{eq:cap} and continuity of the D8 normal flux. For $H(z)=\int_{-\infty}^z H'(s)\dd s$ with $H'$ of compact support, interchanging integrals gives, on any interval $I$,
\begin{equation}
 \int_{z\in I} W\cdot\dd z\,\dd\mu=\int_I\rho(s)\dd s,\qquad
 \rho(s)=-\int_{z>s}\operatorname{div}_\mu W\,\dd\mu .
 \label{levels:density}
\end{equation}
At a regular value $s$, $\rho(s)$ is the weighted flux of $W$ across $z=s$ towards increasing $z$. It cannot concentrate on arbitrarily short intervals since $|\rho|\leq24$ and $\int|\rho|\dd s\geq\av{W\cdot\dd z}>1/100$.

Split a finite interval with $\int|\rho|\dd s=D_0\geq1/400$ into $N=2(j+1)$ intervals $I$ of equal $|\rho|\dd s$ measure. By \eqref{levels:cost} at least $j+1$ satisfy $\int_{z\in I}|\dd z|^2\dd\mu\leq88/N$. In each such $I$ choose a subinterval $J\subset I$ containing half the $|\rho|\dd s$ measure, with a quarter on either side. Then
\begin{equation}
 \frac{D_0}{2N}=\int_J|\rho|\dd s\leq\int_{z\in J}|W\cdot\dd z|\dd\mu
 \leq\left(\frac{88}{N}\mu\{z\in J\}\right)^{1/2}.
 \label{levels:intervalMeasure}
\end{equation}
We used \eqref{levels:density} weighted by $\mathrm{sign}(\rho)$ and $|W|\leq1$. Each end interval has length at least $D_0/(96N)$. Set the profile to one on $J$ and let it fall linearly to zero at both ends of $I$. Its squared norm is $\gtrsim 1/N$ and kinetic energy $\lesssim N$, giving a Rayleigh quotient $\lesssim N^2$ independently of the fluxes. These profiles obey the conditions of Section~\ref{sec:spin}.

If $a_1$ is odd and $z=a_1$, use the half-line carrying at least half the $|\rho|\dd s$ measure. Even reflection preserves the quotients. Gradients vanish almost everywhere on shared level sets, eliminating cross terms. This proves \eqref{levels:bound}.

\section{Spin-two modes on finite quotients}\label{app:quotmodes}

A quotient can project out a light graviton but keep the square or modulus squared of its internal profile. We subtract the massless component to bound the gap. Unless stated otherwise we assume a smooth compact connected cover without boundary, with supersymmetry required only on the cover.

\subsection{O8-planes and sign projections}\label{app:odd}\label{app:sign}

Negative O8 tension can spoil the flux bounds of Section~\ref{sec:D8}. We retain the bilinear equations and junction conditions on the cover and assume uniform bounds $\norm{F_0e^{A+5\phi/4}}\leq M$ and $\norm{\dd(3A-\phi/4)}^2\leq C$. Then \eqref{d8:weak} gives $\norm{\dd a_1}^2\leq4+C$ without the positivity assumption in \eqref{d8:cost}. For $t=\av{a_1^2}$, \eqref{d8:key} gives
\begin{equation}
 12\big(\av{a_1^2}-\av{a_1}^2\big)+2\sqrt{C\big(\av{a_1^2}-\av{a_1}^2\big)}\geq2+4t-M\sqrt t\geq2-M^2/16 .
 \label{d8:oddVariance}
\end{equation}
For invariant $a_1$, \eqref{eq:gap} bounds the gap if $M^2\leq32-\delta$ with fixed $\delta>0$. For unmagnetised O8-planes of finite tension and all other tensions positive, \eqref{eq:warptraces} gives $\av{F_0^2e^{2A+5\phi/2}}\leq16+\av{e^{2A}\sum_{\rm O8}|\tau_i|}$. Since $8-p_i=0$ the O8 term drops out of the second flux bound, so Appendix~\ref{app:d8var} still gives $C=(M/2+5)^2-9$. Thus $\av{e^{2A}\sum_{\rm O8}|\tau_i|}\leq16-\delta$ suffices when the integrated equations hold.

If $a_1$ is odd we use $a_1^2$ whenever admissible. Its massive part has squared norm $s^2=\av{a_1^4}-\av{a_1^2}^2$. To bound $t$ and $s$ from below we integrate \eqref{d8:weak} against $a_1$ and $a_1^3-2ta_1$, respectively,
\begin{equation}
 2\leq8t+(M+2\sqrt C)\sqrt t,\qquad
 (2-M^2/16)t\leq12s^2+(M+2\sqrt C)s .
 \label{d8:odd}
\end{equation}
The left-hand side of the second inequality is initially $2t+4t^2-12s^2$. Using $|a_1v_y|\leq1/2$ to bound the gradient and flux terms gives
\begin{equation}
 4\av{a_1(a_1^2-t)v_y\cdot\dd(3A-\phi/4)}\leq2s\sqrt C,\qquad
 M\norm{a_1(2t-a_1^2)}\leq M(t^{3/2}+s).
 \label{d8:oddEstimates}
\end{equation}
Using $4t-M\sqrt t\geq-M^2/16$ gives \eqref{d8:odd}. Hence $M^2\leq32-\delta$ keeps $t$ and $s$ away from zero. Since $\norm{\dd(a_1^2)}^2\leq4(4+C)$, \eqref{eq:gap} bounds the gap. We do not assume that a strongly coupled O8-plane has finite tension.

In M-theory and massless type IIA, suppose the projection removes $y$ at $m^2L^2=12$ but keeps $f=y^2$. The product rule relates $\D f$ to $e^{6A}$, so the warp gradient constrains the massive components of $f$. At $L=1$, integrating the external Einstein equation against $e^{12A}$ and using \eqref{m:fluxcontraction} gives
\begin{equation}
 2\av{|\dd e^{6A}|^2}=24\av{e^{12A}}-\av{e^{6A}|G_4|_{\bar g}^2}
 \leq24\av{e^{12A}}-\av{|\dd e^{6A}|^2}.
 \label{m:warpEnergy}
\end{equation}
Thus $\av{|\dd e^{6A}|^2}\leq8\av{e^{12A}}$. In massless IIA the circle reduction of Section~\ref{sec:Mmode} replaces $e^{6A}$ throughout by $e^{6A-\phi/2}$. In eleven dimensions \eqref{m:bil} and \eqref{m:eigen} imply
$2e^{6A}=(32+\D)f$ and $|\dd f|^2=4f(e^{6A}-4f)$. Integration by parts gives $\av{|\dd f|^2}=16\av{f^2}>0$. Substituting $2e^{6A}=(32+\D)f$ in the gradient bound and expanding in KK modes on the quotient with coefficients $f_j$ yields
\begin{equation}
 0\geq\sum_j(m_j^2-8)(m_j^2-32)^2|f_j|^2
 =\sum_jm_j^2(m_j^4-72m_j^2+1024)|f_j|^2 ,
 \label{m:quotientPolynomial}
\end{equation}
where subtracting $512\sum_j(m_j^2-16)|f_j|^2=0$ removes the massless graviton. The larger root gives $m_1^2L^2\leq36+4\sqrt{17}$ by \eqref{eq:spectraltest}.

\subsection{Phase projections in type IIB}\label{app:phase}

If a finite group acts freely and rotates $\Psi\not\equiv0$ by a phase, the smallest positive $n$ for which $\Psi^n$ is invariant can grow with the group order. The neutral profile $f=|\Psi|^2$ is invariant under this action. More generally, whenever $f$ descends to the quotient, we find
\begin{equation}
 m_1^2L^2\leq52+\tfrac85\sqrt{505}<88 .
 \label{five:neutralgap}
\end{equation}
To isolate the massive part of $f$ set $w=e^{8A}-c^2L^2/16\geq f$. In the inner product for $\dd\mu$, integrating \eqref{five:neutralids} by parts gives $(f,w)=4(f,f)/3$ and $(f,-L^2\D f)=12(f,f)$.

As in Appendix~\ref{app:traces}, take $s_I c=|c|$, $J=3-I$ and $t=|c|Le^{-4A}/4$. By \eqref{five:spinbil}, $|\chi_I|^2=1+t$ and $|\chi_J|^2=1-t$. The ten $\gamma^{abc}$ with $a<b<c$ are orthogonal under the trace with squared norm four. For $t<1$, keeping only the contribution of the unit spinor $\chi_J/\sqrt{1-t}$ in the trace gives, by \eqref{iib:kse},
\begin{equation}
 144e^{-4A}|G|_{\bar g}^2
 =\tr(\mathcal{G}_I^\dagger\mathcal{G}_I)\geq\frac{|\mathcal{G}_I\chi_J|^2}{1-t}
 =48^2\left[\frac{1-t^2}{L^2}+\frac{1+t}{1-t}|\dd A|^2\right].
 \label{iib:onecolumn}
\end{equation}
Hermiticity removes the cross term. Substituting $w=e^{8A}(1-t^2)$ in \eqref{iib:ext} and using $1-t^2+(1+t)^2/4\geq1$ for $0\leq t\leq1$ gives
\begin{equation}
 -L^2\D w=32w-L^2 e^{4A}|G|_{\bar g}^2-L^2e^{-8A}|\dd w|^2
 \leq16w-L^2\frac{|\dd w|^2}{w}.
 \label{iib:warpbound}
\end{equation}
Set the ratio to zero at $w=0$. Since $w-f\geq0$, we can integrate against this difference to relate the warp gradient to the KK components of $f$,
\begin{equation}
 (w-f,(-L^2\D-16)w)\leq-L^2\av{(w-f)|\dd w|^2/w}\equiv-\mathcal J .
 \label{five:neutraltest}
\end{equation}
The equation for $f$ fixes the KK coefficients of $w$. With $f_j=\av{\psi_j^*f}$ and $\lambda_j=m_j^2L^2$, substituting $36w=(60+L^2\D)f$ gives
\begin{equation}
 \begin{aligned}
  -1296\mathcal J&\geq\sum_j(\lambda_j-24)(\lambda_j-16)(\lambda_j-60)|f_j|^2\\
  &=\sum_j\lambda_j(\lambda_j^2-100\lambda_j+864)|f_j|^2,
 \end{aligned}
 \label{five:neutralpoly}
\end{equation}
where $\sum_j(\lambda_j-12)|f_j|^2=0$ removes the massless mode. Let $x$ be the mean of $\lambda_j$ with weights $\lambda_j|f_j|^2/[12(f,f)]$. Only massive modes contribute. By \eqref{five:neutralids} and Cauchy--Schwarz,
\begin{equation}
 (60-x)^2(f,f)^2/9=|(f,-L^2\D w)|^2\leq36(f,w)\mathcal J=48(f,f)\mathcal J .
 \label{iib:neutralCauchy}
\end{equation}
The mean square is at least $x^2$. Hence \eqref{five:neutralpoly} gives $x^2-100x+864+(x-60)^2/4\leq0$. Since $m_1^2L^2\leq x$, the larger root yields \eqref{five:neutralgap}.

At defects with bounded $e^{8A}$ satisfying \eqref{eq:cap}, $f$ has finite kinetic energy by \eqref{five:neutralids}. Integrating \eqref{iib:warpbound} against $\vartheta_j^2w$ gives $L^2\norm{\vartheta_j\dd w}^2\leq32\av{w^2}+4L^2\norm{w\dd\vartheta_j}^2$. Thus $w$ also has finite kinetic energy. Testing against $\vartheta_j^2(w-f)$ then removes the cutoff term and gives \eqref{five:neutraltest}. As in Section~\ref{sec:spin}, the sums include any continuum and bound its threshold if it lies below the discrete massive modes.

\subsection{Quotients acting on the Killing spinors}\label{app:mix}\label{app:Mmix}

In type IIB, suppose there are two independent spinor pairs for the same $\AdS_5$ Killing spinor equation. Orthonormalise them using half the sum of their Hermitian products, constant by polarisation. Polarising \eqref{five:spinbil} gives $\chi_{I,i}^\dagger\chi_{I,j}=(1+t)\delta_{ij}$ and $\chi_{J,i}^\dagger\chi_{J,j}=(1-t)\delta_{ij}$ for $i,j=1,2$. At $t<1$ the two orthonormal spinors $\chi_{J,i}/\sqrt{1-t}$ double the lower bound on the three-form energy in \eqref{iib:onecolumn}. Hence
\begin{equation}
 L^2e^{4A}|G|_{\bar g}^2\geq32w,\qquad
 -L^2\bar\Delta e^{8A}=32w-L^2e^{4A}|G|_{\bar g}^2\leq0 ,
 \label{five:allquot}
\end{equation}
also at $t=1$ since $w=0$. Compactness forces constant $A$, hence $S\equiv0$ by Appendix~\ref{app:traces}. For nonconstant warping the pair is unique up to complex rescaling. A complex linear group action can only change its phase, so \eqref{five:neutralgap} holds even if no spinor survives. For earlier rigidity results with specific symmetry ans\"atze see Ref.~\cite{DHokerRigidity}.

In M-theory, two Killing spinors give a singlet and a triplet of graviton profiles. If the singlet vanishes, invariant products of the triplet still bound the KK gap.

Let a finite group act freely on $X$ and preserve a complex two-dimensional space of internal Killing spinors, acting complex linearly up to a common phase. For a fixed $\AdS_5$ Killing spinor equation, \eqref{m:internal} and \eqref{m:algebraic} are complex linear with constant spinor norms. In an orthonormal basis $\chi^{(1)},\chi^{(2)}$ the bilinear \eqref{m:bil} for $\chi=u_1\chi^{(1)}+u_2\chi^{(2)}$ reads
\begin{equation}
 y(u)=u^\dagger(y_0{\bf1}+y_a\sigma_a)u=y_0+n_a y_a,\qquad
 n_a=u^\dagger\sigma_a u,\qquad u^\dagger u=1 .
 \label{m:polarisation}
\end{equation}
Here $\sigma_a$ are the Pauli matrices and $n$ ranges over the unit sphere. Unitary conjugation removes the common phase, fixes $y_0$ and rotates the triplet. At $L=1$, comparing coefficients in \eqref{m:eigen} and $|\dd y(u)|^2+4y(u)^2=e^{6A}$ gives $\dd y_0\cdot\dd y_a=-4y_0y_a$ and
\begin{equation}
 \begin{aligned}
  \D y_0&=-12y_0,\qquad \D y_a=-12y_a,\\
  \dd y_a\cdot\dd y_b&=-4y_a y_b+\gamma\delta_{ab},\qquad
 \gamma=e^{6A}-4y_0^2-|\dd y_0|^2 .
 \end{aligned}
 \label{m:triplet}
\end{equation}
A nonzero singlet $y_0$ gives $m_1^2L^2\leq12$. Otherwise $\gamma=e^{6A}>0$. Traceless products remove the warp factor multiplying $\delta_{ab}$ in \eqref{m:triplet}. For $Y_j=H_{a_1\ldots a_j}y_{a_1}\cdots y_{a_j}$ with $H$ symmetric and traceless, the product rule gives $-\D Y_j=[12j+4j(j-1)]Y_j=4j(j+2)Y_j$.

These modes are nontrivial. Wherever $r^2=\sum_a y_a^2>0$, the gradients of $y_a/r$ have scalar products $e^{6A}(\delta_{ab}-y_a y_b/r^2)/r^2$. The map to the sphere has rank two, so its image contains an open set on which no nonzero harmonic can vanish identically.

Every finite rotation group preserves a degree-six harmonic. For cyclic and dihedral groups the axisymmetric harmonic is even under axis reversal. Averaging the character $\sin(13\theta/2)/\sin(\theta/2)$, with rotation angle $\theta$ and value 13 at the identity, gives $2,1,1$ invariants for the tetrahedral, octahedral and icosahedral groups respectively. Hence $m_1^2L^2\leq192$. For cyclic groups the axis already gives 12 and for dihedral groups its traceless square gives 32.

\end{document}